\documentclass[aps, prd, twocolumn, longbibliography, nofootinbib, floatfix]{revtex4-2}

\makeatletter

\usepackage{amsmath,amsfonts,amssymb}
\usepackage{mathrsfs,bbm}
\usepackage{slashed}
\usepackage{mathtools}
\allowdisplaybreaks
\usepackage{orcidlink}
\usepackage{cleveref}
\usepackage{hyperref} 
\usepackage[normalem]{ulem} 
\usepackage{xcolor}

\def\p{\partial}

\def\non{\nonumber}

\def\ul{\underline}

\begin{document}

\title{Summation-by-Parts Scheme for a Conservation Law: Tests on Spherical and Static Backgrounds}

\author{Shalabh Gautam$^{1,2}$\orcidlink{0000-0003-2230-3988}}
\author{Anuraag Reddy$^{3}$\orcidlink{0009-0008-6390-0678}}

\affiliation{${}^1$Beijing Institute of Mathematical Sciences and Applications (BIMSA), No. 544, Hefangkou Village, Huaibei Town, Huairou District, Beijing 101408, China \\
${}^2$  Yau Mathematical Sciences Center~(YMSC), Jingzhai, Tsinghua University, Haidian District, Beijing 100084, China
 \\
${}^3$ Institute for Theoretical Physics (TPI), Friedrich Schiller University Jena, Fröbelstieg 1, 07743 Jena, Germany
}


\date{\today}

\begin{abstract}

We present a general integration-by-parts~(IBP) scheme for a given conservation law on a general spacetime metric, which will serve as the foundation for constructing a summation-by-parts~(SBP) scheme for a spatial discretization. This~IBP scheme is valid for any spatial dimension, spacetime foliation, provided that the slices are spatial, and a conserved current exists. Next, we apply this~IBP scheme to a class of spherically symmetric and static backgrounds to derive our~SBP scheme. We not only detail how to construct the~SBP operators but also identify the variables on which they should act. Before concluding, we propose how the covariant artificial dissipation operators described in our previous works apply on curved manifolds. We perform our numerical tests on a class of nonlinear wave equations in the Schwarzschild background and obtain promising results. This work is our first attempt towards formulating the~SBP scheme on curved manifolds, with the ultimate goal of applying it to the Einstein Field Equations on hyperboloidal slices.
\end{abstract}

\maketitle

\section{Introduction}\label{sec:Intro}

In our previous works~\cite{GauRedKum26, Gau26}, we derived a full~$3$-dimensional~($3$D) summation-by-parts~(SBP) scheme on Minkowski background and applied it on its hyperboloidal foliation. It was a generalization of the previous and contemporary works in spherical symmetry~\cite{GauVanHil21, GunGarGar10, VreSch26}. In compactified spherical polar coordinates, we proposed methods to address coordinate singularities at the origin and on the~$z$-axis, and obtained geometric ways to introduce first-order reduction~(FOR) constraint damping terms to retain hyperbolicity of the underlying system, and then artificial dissipation to remove unwanted high-frequency numerical noise. We finally tested this scheme by comparing the discrete and continuum energies, studying pointwise and norm convergences, behavior of the solutions at~$\mathscr{I}^+$ for some interesting cases, and also obtained a stable evolution of the massive fields despite singularity at~$\mathscr{I}^+$. Extension of this scheme to a general~$d+2$-dimensional spacetimes, consisting of a~$d$-dimensional sphere along with a radial and a time coordinates, follows similarly.

This paper extends the previously established SBP framework to a class of spherically symmetric and static backgrounds. But before delving into this extension, the paper transforms a given conservation law defined on a general spacetime metric into an integration-by-parts (IBP) scheme. This scheme, after introducing a suitable spatial discretization, will serve as the foundation for deriving the associated SBP scheme. Importantly, the IBP scheme is independent of spacetime geometry and its symmetries, the choice of spacetime foliation (as long as the slices are spacelike), spatial dimensions, and the specifics of the conserved current. As a result, it can also be applied to dynamic backgrounds and any specific matter distribution, making it relevant for use in numerical relativity (NR). The examination of nonconservative systems will be addressed in future work.

The~IBP scheme will provide us with all the necessary expressions to derive our~SBP scheme for any foliation consisting of spacelike hypersurfaces. We will then focus on the standard Cauchy and hyperboloidal foliations of spherically symmetric and static spacetimes. However, we perform all our numerical tests on a Schwarzschild background. Other backgrounds in this class-- such as Reissner-Nordstr\"om-- can also be studied similarly. Extensions to axisymmetry and full~$3$D will be addressed in future work. All these works will finally enable us to perform hyperboloidal evolutions from the Einstein Field Equations~(EFEs) in their hyperbolic formulation.

Using hyperboloidal foliation to perform fully nonlinear evolutions with the~EFEs has been a long-standing problem in~NR. This approach was first proposed by Friedrich~\cite{Fri81, Fri81a, Fri83} and then further analysed by Andersson et. al.~\cite{AndChrFri92, AndChr93, AndChr94} to incorporate future null infinity in the computational domain with a well-posed formalism. As described by Penrose~\cite{Pen63}, future null infinity, denoted as~$\mathscr{I}^+$, is the asymptotic boundary in the exterior of a given spacetime where all future-directed null geodesics meet in their infinite future.

Alternative formulations for including~$\mathscr{I}^+$ in the computational domain include Cauchy-Characteristic Extraction~(CCE) \cite{BisGomLeh96, BisGomLeh97, MoxSchTeu21}, and Cauchy-Characteristic Matching~(CCM)~\cite{Win12, MaMoxSch23, MaSchMox24}, which have their own strengths and weaknesses, addressed in~\cite{GiaHilZil20, GiaBisHil22, GiaBisHil23}.

There are also numerous formulations of the~EFEs on hyperboloidal slices, such as the conformal~EFEs~(cEFEs), where all spacetime coordinates are compactified. This approach has been studied numerically by H{\"u}bner~\cite{Hub94, Hub99, Hub99a, Hub01} and Frauendiener~\cite{Fra97, Fra97a, Fra98, FraSteThw25}. Another method for handling~$\mathscr{I}^+$ is known as scri-fixing, or $\mathscr{I}^+$-fixing, proposed by Zengino{\u{g}}lu~\cite{ZenHus06, Zen07a, Zen07, Zen08}. In this approach, $\mathscr{I}^+$ is mapped to a constant compactified radial coordinate keeping time uncompactified, which has been useful in numerous works~\cite{ZenKid10, Zen11, ZenGal12, YanZimZen13, Rin25, Zen24, Zen26, DemZen26, ZenBerNut26, ZenNutBer26, DaiZenBer26, HeZhoZen26}.

The scri-fixing approach has been used to study both constrained~\cite{MonRin08, Rin09, Rin10, RinMon13, Rin14, BaaRin16, MalRin18} and free~\cite{VanHusHil14, VanHus14, Van15, VanHus16, VanHus17, Van23, Van23a, VanVal24, AlvVan25, AlvVan25a, Van26} evolution schemes of conformally rescaled~EFEs. Another approach, which does not use this conformal rescaling, is dual foliation~\cite{Hil15, HilHarBug16}, which has been applied to a formulation of the~EFEs~\cite{GasHil19, GasGauHil20, DuaFenGas21, DuaFenGas22, DuaFenGas22a, PetGauRai23, PetGauVan24} in generalized harmonic gauge~(GHG)~\cite{Fri85, Gar02}. The construction of initial data~(ID) in these slices has been explored in~\cite{NakNakRac17, CsuRac19, CsuRac23, CsuRac25}.

Although the~IBP scheme in its final form does not adhere to any formulation, we derive our~SBP scheme on hyperboloidal slices using the dual foliation formalism. In this approach, all the variables will be defined with respect to the standard Cauchy slices, defined in sec.~\ref{sec:Metric}, and then the coordinates will be transformed to the hyperboloidal ones, described in sec.~\ref{sec:Hyp_slices}. Additionally, we will develop this scheme for the conserved current associated with the nonlinear wave equation~(NLWE)~\eqref{eq:Wave_Eq}.

Throughout this paper, we will represent all tensor quantities of rank~$1$ or higher using boldface letters, while their components will be denoted by the same letters in italics with indices. We will use Greek letters~$\mu, \nu, \ldots$ to represent spacetime indices~$(0,1,2,3)$, and the latter half of lowercase Latin letters~$i, j, k, \ldots$ to represent the spatial indices~$(1,2,3)$ associated with the coordinates adapted to our choice of foliation. We will refer to these as the `\emph{adapted coordinates}', which we will denote as~$x^\mu = (t, x^1, x^2, x^3)$. In a subsequent part of the paper, these coordinates will become hyperboloidal,~$x^\mu = (t, r, \theta, \phi)$.

For example, the components of a~$4$-vector~$\mathbf{A}$ will be denoted as~$A^\mu$, and the components of a rank-$(^2_0)$ tensor~$\mathbf{T}$ will be denoted as~$T^{\mu\nu}$. In this case, we will have $A^\mu = \{ A^0, A^i \}$, among others. When a specific choice of coordinate basis is not used, we will denote general abstract indices using the first half of the lowercase Latin letters~$a,b,c, \ldots$.

We will adopt the convention~$(-,+,+,+)$ for our metric signature. The coordinates not adapted to the chosen foliation will be denoted with uppercase primed indices. For example, we will use~$X^{\mu'} = (T, R, \theta, \psi)$, to represent a standard basis for the background metrics. In all cases, indices associated with the angular basis will be represented by uppercase Latin indices, such as~$\{A', B', \ldots \}$, or~$\{A, B, \ldots\}$, depending on whether they relate to the coordinates~$X^{\mu'}$ or~$x^\mu$, respectively.

The remainder of this paper is organized as follows. In sec.~\ref{sec:IBP_scheme}, we derive a general~IBP scheme for a given conserved charge, with a vanishing total divergence, on a general spacetime metric, spatial dimension, and choice of foliation consisting of spacelike slices. We will then focus on the spherically symmetric and static case in sec.~\ref{sec:WEs_Sph_symm_Stat}, applying these results to a class of NLWEs. Next, in sec.~\ref{sec:Discretization}, we will discretize these results and then implement them numerically for the specific case of Schwarzschild in sec.~\ref{sec:Numerics}. Finally, we will conclude with a brief summary of our findings and a discussion of future outlook in sec.~\ref{sec:Conclusions}.

\section{The general~IBP scheme}\label{sec:IBP_scheme}

In this section, we develop a general integration-by-parts (IBP) framework for a given conservation law on a general spacetime background. This framework is applicable to a general spatial dimension, spacetime metric, and choice of foliation, provided that the slices are spatial. This groundwork will serve as the foundation for deriving the corresponding summation-by-parts (SBP) schemes in a specific discretization.

\subsection{Geometric Set up}

Consider a~$4$ dimensional spacetime manifold~$\mathcal{M}$ with a metric~$\mathbf{g}$. We introduce a~$3+1$ foliation of~$\mathcal{M}$, consisting of~$3$-dimensional spacelike hypersurfaces~$\Sigma_t$. These hypersurfaces are defined as the level sets of a scalar function~$t$, for every~$t$, such that~$\nabla_a t \, \nabla^a t < 0$ holds throughout~$\mathcal{M}$. Here,~$\nabla_a$ denotes the Levi-Civita connection, which satisfies two important properties: metric compatibility,~$\nabla_a g_{bc} = 0$, and the torsion-free condition,~$\nabla_{[a} \nabla_{b]} \psi = 0$, for any scalar field~$\psi$. In this context, the brackets~$[\cdot]$ indicate the antisymmetric part of the indices enclosed within them. The lapse function~$\alpha$, the future directed unit normal~$n^a$ to~$\Sigma_t$, the shift vector~$\beta^a$ and the spatial metric~$\gamma_{ab}$ are then defined as follows:
\begin{align}
& \alpha \equiv -(\nabla_a t \, \nabla^a t)^{-1} \, , \quad n_a \equiv - \alpha \nabla_a t \, , \quad t^a \equiv \alpha n^a + \beta^a \, , \non \\
& \textrm{and} \quad \gamma_{ab} \equiv g_{ab} + n_a n_b \, .
\end{align}
Here,~$t^a$ is dual to~$\nabla_a t$, and is defined as the congruence of constant spatial coordinates. In a coordinate basis adapted to the foliation~$\{ \Sigma_t \}$, the basis vectors satisfy~$e^a_{(0)} = t^a$ and~$e^a_{(i)} \nabla_a t =0$, for~$i = 1, 2, 3$, throughout~$\mathcal{M}$, and the vectors~$n^a$ and their duals are expressed as
\begin{align}\label{eq:Unit_Vectors}
n_\mu = (-\alpha,0,0,0) \quad \textrm{and} \quad n^\mu = (\alpha^{-1}, - \alpha^{-1} \beta^i) \, ,
\end{align}
respectively, while the metric and its inverse are given by
\begin{align}\label{eq:Metric}
g_{\mu\nu} = \left( \begin{array}{cc}
-\alpha^2 + \beta_k \beta^k & \beta_j \\
\beta_i & \gamma_{ij}
\end{array} \right) \, ,
\end{align}
and
\begin{align}\label{eq:Inv_Metric}
g^{\mu\nu} = \left( \begin{array}{cc}
-\alpha^{-2} & \alpha^{-2} \, \beta^j \\
\alpha^{-2} \, \beta^i & \gamma^{ij} - \alpha^{-2} \, \beta^i \, \beta^j
\end{array} \right) \, ,
\end{align}
respectively.

\subsection{$\mathbf{3+1}$ split of a Conservation Law}

Consider a region~$\mathcal{R} \subset \mathcal{M}$ surrounded by the initial-time slice~$\Sigma_0$ and final-time slice~$\Sigma_t$, whose boundaries are connected by the outer and inner hypersurfaces~$\Sigma_{B_o}$ and~$\Sigma_{B_e}$, respectively. For any vector field $\mathcal{J}^\mu$ within $\mathcal{R}$, Stokes' theorem relates its volume integral over~$\mathcal{R}$ to its surface integral over these hypersurfaces as
\begin{align}\label{eq:Stokes_Thm}
\int_\mathcal{R} \nabla_a \mathcal{J}^a = & \int_{\Sigma_0} n_a \mathcal{J}^a + \int_{\Sigma_t} n_a \mathcal{J}^a + \int_{B_e} s_a \mathcal{J}^a \non \\
& + \int_{B_o} s_a \mathcal{J}^a \, .
\end{align}
As stated above, here,~$n_a$ represent the future-directed unit normals to the spatial hypersurfaces~$\Sigma_0$ and~$\Sigma_t$, and~$s_a$ denote the outward-pointing unit normals to the boundaries~$\Sigma_{B_e}$ and~$\Sigma_{B_o}$. Whenever any of these boundaries forms a null hypersurface, the unit normal for that surface will be replaced by an appropriate null vector. We will denote the outward and inward pointing null vectors by~$\xi^a$ or~$\ul{\xi}^a$, respectively.

If~$\mathcal{J}^a$ is, additionally, a conserved current satisfying
\begin{align}\label{eq:Conservation_Law}
\nabla_a \mathcal{J}^a = 0 \quad \textrm{in} \quad \mathcal{R} \, ,
\end{align}
then eq.~\eqref{eq:Stokes_Thm} gives
\begin{align}\label{eq:Conservation}
\int_{\Sigma_0} n_a \mathcal{J}^a = - \int_{\Sigma_t} n_a \mathcal{J}^a - \int_{B_e} s_a \mathcal{J}^a - \int_{B_o} s_a \mathcal{J}^a \, .
\end{align}
The Hamiltonian and Momentum densities associated with this~$4$-current can now be defined as
\begin{align}
\mathcal{H} \equiv n_a \, \mathcal{J}^a \, , \quad \textrm{and} \quad \mathcal{J}_\perp^a \equiv \gamma^a {}_b \, \mathcal{J}^b \, ,
\end{align}
and eq.~\eqref{eq:Conservation} ensures that the total energy, defined as the integral of~$\mathcal{H}$ over~$\Sigma_t$
\begin{align}
E(t) \equiv \int_{\Sigma_t} \mathcal{H} \equiv \int_{\Sigma_t} \mathcal{H} \sqrt{\gamma} \, d^3 x \, ,
\end{align}
remains conserved upto the flux through the boundaries. Here,~$\gamma \equiv \det (\gamma_{ij})$ and $d^3 x \equiv dx^1 \, dx^2 \, dx^3$. The time rate of change of this energy is then given by
\begin{align}\label{eq:Edot}
\dot{E}(t) = & \int_{\Sigma_t} \frac{\p (\sqrt{\gamma} \, \mathcal{H})}{\p t} \, d^3 x + \int_{t, B_o} \mathcal{H} \, \frac{d x^i}{dt} dS_i \non \\
& - \int_{t, B_e} \mathcal{H} \, \frac{d x^i}{dt} dS_i \, ,
\end{align}
where the lase two terms arise solely from the moving boundaries, and~$dS_i$ are the area elements on the boundaries~$B_o \, \cap \, \Sigma_t$ and~$B_e \, \cap \, \Sigma_t$ of~$\Sigma_t$.

Since~$E$ is conserved, the first term on the right can be rewritten as a surface integral over the boundaries of~$\Sigma_t$. To derive this surface integral, we observe that the integrand includes the time derivative of~$\mathcal{H}$, indicating that we can apply the conservation law~\eqref{eq:Conservation_Law} once again to replace it with a total spatial divergence on~$\Sigma_t$. The conservation law~\eqref{eq:Conservation_Law}, expressed in terms of the adapted coordinates, is given by
\begin{align}\label{eq:Continuity_Equation}
& \frac{1}{\sqrt{-g}} \p_\mu (\sqrt{-g} \, \mathcal{J}^\mu) = 0 \, ,  \quad \textrm{or,} \quad \frac{1}{\alpha \sqrt{\gamma}} \p_\mu (\alpha \sqrt{\gamma} \, \mathcal{J}^\mu) = 0 \, , \non \\
& \textrm{or,} \quad  \frac{1}{\alpha \sqrt{\gamma}} \p_t (\alpha \sqrt{\gamma} \, \mathcal{J}^t) +  \frac{1}{\alpha \sqrt{\gamma}} \p_i (\alpha \sqrt{\gamma} \, \mathcal{J}^i) = 0 \, ,
\end{align}
where, we used the identity~$\sqrt{-g} = \alpha \sqrt{\gamma}$.

Expressing the $4$-current~$\mathcal{J}^\mu$ in terms of its spatial and normal components
\begin{align}
\hspace*{-0.8em} \mathcal{J}^\mu = \delta^\mu{}_\nu \, \mathcal{J}^\nu = (- n^\mu n_\nu + \gamma^\mu{}_\nu) \, \mathcal{J}^\nu \equiv - n^\mu \, \mathcal{H} + \mathcal{J}_\perp^\mu \, ,
\end{align}
and, working in the \textit{adapted coordinates}, giving~\eqref{eq:Unit_Vectors}, the Hamiltonian and the spatial current densities are represented as
\begin{align}
& \mathcal{H} = n_\mu \, \mathcal{J}^\mu = -\alpha \, \mathcal{J}^t \, , \non \\
\textrm{and} \quad & \mathcal{J}^i = - n^i \, \mathcal{H} + \mathcal{J}_\perp^i = \alpha^{-1} \, \beta^i \, \mathcal{H} + \mathcal{J}_\perp^i \, .
\end{align}
The conservation law~\eqref{eq:Conservation_Law} can now be expressed as
\begin{align}
\hspace*{-0.8em} - \frac{1}{\alpha \sqrt{\gamma}} \p_t (\sqrt{\gamma} \, \mathcal{H}) +  \frac{1}{\alpha \sqrt{\gamma}} \p_i \left[ \sqrt{\gamma} \, (\beta^i \, \mathcal{H} + \alpha \, \mathcal{J}_\perp^i) \right] = 0 \, .
\end{align}
Multiplying throughout by~$\alpha$, and introducing the total spatial divergence
\begin{align}\label{eq:Spatial_Div}
D_i F^i \equiv (\sqrt{\gamma})^{-1} \, \p_i (\sqrt{\gamma} \, F^i)
\end{align}
of a spatial vector~$\mathbf{F}$ on~$\Sigma_t$, we get
\begin{align}\label{eq:Conservation_Law_on_Sigma_t}
- \frac{1}{\sqrt{\gamma}} \, \p_t (\sqrt{\gamma} \, \mathcal{H}) + D_i (\beta^i \, \mathcal{H} + \alpha \, \mathcal{J}_\perp^i) = 0 \, .
\end{align}
We see that the \textit{flux vector} here
\begin{align}\label{eq:Flux}
F^a \equiv \beta^a \, \mathcal{H} + \alpha \, \mathcal{J}_\perp^a
\end{align}
is completely spatial. Integrating~\eqref{eq:Conservation_Law_on_Sigma_t} over~$\Sigma_t$, and applying Gauss's divergence theorem, we find that the total energy variation with time in eq.~\eqref{eq:Edot} is expressed entirely in terms of the boundary terms
\begin{align}\label{eq:Edot_Surface}
\dot{E}(t) = & \int_{t, B_o} (\beta^i \mathcal{H} + \alpha \, \mathcal{J}_\perp^i) \, dS_i - \int_{t, B_e} (\beta^i \mathcal{H} + \alpha \, \mathcal{J}_\perp^i) \, dS_i \non \\
& + \int_{t, B_o} \mathcal{H} \, \frac{d x^i}{dt} dS_i - \int_{t, B_e} \mathcal{H} \, \frac{d x^i}{dt} dS_i \non \\
= & \left( \int_{t, B_o} - \int_{t, B_e} \right) \alpha \left( \mathcal{J}^i - \mathcal{J}^t \, \frac{d x^i}{dt} \right) \, dS_i \, .
\end{align}

\subsection{The Resulting SBP Scheme}

Any resulting~SBP scheme will now consist of discretizing the total spatial divergence such that the relation
\begin{align}\label{eq:Partial_E}
\int_{\Sigma_t} \frac{\p (\sqrt{\gamma} \, \mathcal{H})}{\p t} \, d^3 x = & \int_{\Sigma_t} \frac{1}{\alpha} D_i \left( \alpha \, \mathcal{J}^i \right) \alpha \sqrt{\gamma} \, d^3 x \non \\
= & \left( \int_{t, r_o} - \int_{t, r_e} \right) \alpha \, \mathcal{J}^i \, dS_i \, .
\end{align}
holds even at the discrete level. Throughout this derivation, we did not assume any specific form or symmetry of the metric~$\mathbf{g}$. Therefore, all these results hold even in dynamic backgrounds. They are also independent of any choice of spatial slices~$\Sigma_t$ and spatial dimensions. The conclusions rely solely on a conserved current~$\mathcal{J}^a$,  without delving into the specifics of how this~$\mathcal{J}^a$ is obtained. Additionally,~$\mathcal{J}^a$ can represent any type of physical system, including fields, fluids, etc.

To fully understand the broader discretization program, we must begin with simpler systems. While the simplest case—linear wave equations~(LWEs) with linear potential terms in a Minkowski background—has been solved in previous works, we will focus here on the second simplest case: NLWEs on spherically symmetric and static backgrounds. In subsequent works, we will gradually remove more background symmetries and investigate more complex systems, ultimately aiming to approach the Einstein Field Equations (EFEs) in their hyperbolic formulations, both in vacuum and sourced by matter distributions.

\section{Wave Equations on Spherically Symmetric and Static Backgrounds}
\label{sec:WEs_Sph_symm_Stat}

In this section, we increase the complexity by eliminating all spatial translation symmetries in the metric and introducing a simple nonlinear term into the wave equations described in eq.~\eqref{eq:Wave_Eq}. This framework will be used to study linear perturbations of Schwarzschild and related backgrounds in the future works.

In this section, we will construct a continuum setup by expressing the metric in spherical polar coordinates. Assuming asymptotic flatness, we will then create their Cauchy and hyperboloidal foliations. Following this, we will perform a natural first-order reduction (FOR) of the scalar field that satisfies the wave equation outlined in eq.~\eqref{eq:Wave_Eq}. These equations will be adapted to hyperboloidal slices, regularized at~$\mathscr{I}^+$, and incorporate regular divergence operators, which will be essential for deriving the SBP scheme in the subsequent section.

\subsection{Metric Tensor}\label{sec:Metric}

In terms of the standard spherical polar coordinates
\begin{align}\label{eq:Std_Sph_Pol_Coords}
X^{\mu'} = (T,R,\theta,\phi) \, , \, \textrm{ with } & T \in (-\infty,\infty) \, , \, R \in [0,\infty) \, , \non \\
& \theta \in [0,\pi] \, , \, \phi \in [0, 2\pi) \, ,
\end{align}
the general spherically symmetric and static metric can be expressed in terms of the null vectors~\cite{GasHil19, GasGauHil20, DuaFenGas21, DuaFenGas22, DuaFenGas22a, PetGauVan24}
\begin{align}\label{eq:Null_Vectors}
& \xi^{\mu'} = (1, C_+^R, 0, 0) \, , \quad \ul{\xi}^{\mu'} =  (1, C_-^R, 0, 0) \, ,
\end{align}
and their duals
\begin{align}
& \eta_{\mu'} = (- C_+^R, 1, 0, 0) \, , \quad \ul{\eta}_{\mu'} = (C_-^R, -1, 0, 0) \, ,
\end{align}
with the normalization
\begin{align}
\xi^{\mu'} \eta_{\mu'} = \ul{\xi}^{\mu'} \ul{\eta}_{\mu'} = 0 \, , \: \xi^{\mu'} \ul{\eta}_{\mu'} = \ul{\xi}^{\mu'} \eta_{\mu'} = C_-^R - C_+^R \, ,
\end{align}
along with the metric on the~$2$-sphere
\begin{align}
\slashed{g}_{AB} = 
\left( \begin{array}{cc}
R^2 & 0 \\
0 & R^2 \, \sin^2 \theta
\end{array} \right) \, .
\end{align}
This leads to the following inverse metric
\begin{align}\label{eq:Inv_Metric_Sph_Symm_Stat}
g^{\mu' \nu'} = &\ - \frac{2}{(C_+^R - C_-^R)} \, \xi^{(\mu'} \, \xi^{\nu')} + \slashed{g}^{\mu' \nu'} \non \\
= &\ \left( \begin{array}{cccc}
- \frac{2}{C_+^R - C_-^R} & \frac{(C_+^R + C_-^R)}{C_+^R - C_-^R} & 0 & 0 \\
\frac{(C_+^R + C_-^R)}{C_+^R - C_-^R} & - \frac{2 \, C_+^R \, C_-^R}{C_+^R - C_-^R} & 0 & 0 \\
0 & 0 & \frac{1}{R^2} & 0 \\
0 & 0 & 0 & \frac{1}{R^2 \, \sin^2 \theta}
\end{array} \right) \, ,
\end{align}
where the parentheses denote the symmetric part of the enclosed indices. The spacetime metric can then be represented as
\begin{align}\label{eq:Metric_Sph_Symm_Stat}
g_{\mu' \nu'} = 
\left( \begin{array}{cccc}
\frac{2 \, C_+^R \, C_-^R}{C_+^R - C_-^R} & \frac{(C_+^R + C_-^R)}{C_+^R - C_-^R} & 0 & 0 \\
\frac{(C_+^R + C_-^R)}{C_+^R - C_-^R} & \frac{2}{C_+^R - C_-^R} & 0 & 0 \\
0 & 0 & R^2 & 0 \\
0 & 0 & 0 & R^2 \, \sin^2 \theta
\end{array} \right) \, ,
\end{align}
with the determinant~$g = \det g_{\mu'\nu'} = - R^4 \sin^2\theta$. Spherical symmetry and staticity is implied by demanding
\begin{align}\label{eq:Sph_Symm_Stat}
C_\pm^R = C_\pm^R (R) \, .
\end{align}
 One example is the Schwarzschild metric
\begin{align}\label{eq:Metric_Schwarzschild}
(g_{schw})_{\mu' \nu'} =
\left( \begin{array}{cccc}
- \left( 1 - \frac{2M}{R} \right) & 0 & 0 & 0 \\
0 & \frac{1}{\left( 1 - \frac{2M}{R} \right)} & 0 & 0 \\
0 & 0 & R^2 & 0 \\
0 & 0 & 0 & R^2 \, \sin^2 \theta
\end{array} \right) \, .
\end{align}
in which case,~$C_+^R = - C_-^R = 1 - 2M/R$. Introducing the height function
\begin{align}
H_H(R) = 2 M \log |2M - R| \, ,
\end{align}
one can derive horizon penetrating coordinates, corresponding to
\begin{align}\label{eq:SSKS}
C_+^R = (R-2M)/(R+2M) \, , \quad \textrm{and} \quad C_-^R = -1 \, .
\end{align}
Another example is the Reissner-Nordstr\"om metric, characterized by $C_+^R = - C_-^R = 1 - 2M/R + Q^2/R^2$. In general, whenever there is a black hole, we will choose a gauge in which
\begin{align}\label{eq:Horizon_Parameters}
C_-^R = -1 \, , \quad \textrm{and,} \quad C_+^R = (C_-^R)' = 0
\end{align}
at the horizon, keeping~$(C_+^R)'$ as the only free parameter there.
 We will also restrict ourselves to asymptotic flatness, where
\begin{align}\label{eq:Asymptotic_flat}
C_\pm^R = \pm 1 + O \left( \frac{1}{R} \right) \, .
\end{align}

One can now foliate this spacetime using the slices~$\Sigma_T$, which are the level sets of~$T$. The associated lapse~$A$, the shift vector~$B^{\mu'}$, the unit normal~$N^{\mu'}$ and the spatial metric~$\gamma_{\mu'\nu'}^{(N)}$ in these coordinates are given by
\begin{align}\label{eq:Gauge_Cauchy}
& A = \sqrt{\frac{C_+^R - C_-^R}{2}} \, , \quad B^{\mu'} = \left\lbrace 0 , - \frac{C_+^R + C_-^R}{2}, 0, 0 \right\rbrace \, , \non \\
& N_{\mu'} = \left\lbrace -A, 0, 0, 0 \right\rbrace \, , \quad N^{\mu'} = \left\lbrace \frac{1}{A}, \frac{B^R}{A}, 0, 0 \right\rbrace \, , \non \\
& \gamma_{\mu'\nu'}^{(N)} = g_{\mu'\nu'} + N_{\mu'} N_{\nu'} \, , \quad \gamma^{(N)} = \det \gamma_{i'j'}^{(N)} \, ,
\end{align}
and all other quantities, such as the extrinsic curvature~$K^{(N)}_{\mu'\nu'}$, can be calculated using the standard definitions. The superscript~${}^R$ in all the terms above denotes the radial component.

We also foliate the spatial slices~$\Sigma_T$ in terms of the level sets of~$R$, which we denote as~$\Sigma_{T,R}$. The corresponding spatial lapse~$L$, shift vector~$L^{\mu'}$, unit normal~$S^{\mu'}$, and the metric on the~$2$-sphere~$q^{(N,S)}_{\mu'\nu'}$ are given as
\begin{align}\label{eq:2+1+1_Cauchy}
& L = \sqrt{\frac{2}{C_+^R - C_-^R}} = \frac{1}{A} \, , \quad L^{\mu'} = \{ 0 , 0, 0, 0 \} \, , \non \\
& S_{\mu'} = \left\lbrace \frac{B^R}{A}, \frac{1}{A}, 0, 0 \right\rbrace \, , \quad S^{\mu'} = \left\lbrace 0, A, 0, 0 \right\rbrace \, , \non \\
& q_{\mu'\nu'}^{(N,S)} = \gamma_{\mu'\nu'}^{(N)} - S_{\mu'} S_{\nu'} \, , \quad q^{(N,S)} = \det q_{A'B'}^{(N,S)} \, .
\end{align}
For the class of metrics~\eqref{eq:Metric_Sph_Symm_Stat},
\begin{align}
q_{\mu'\nu'}^{(N,S)} = \textrm{diag}(0, 0, R^2 , R^2 \sin^2 \theta) \, , 
\end{align}
and so~$q^{(N,S)} \equiv \det q_{\mu'\nu'}^{(N,S)} = R^4 \sin^2\theta$. The associated extrinsic curvature~$K^{(N,S)}_{\mu'\nu'}$ of the~$2$-sphere can be calculated using the standard definition
\begin{align}
K^{(N,S)}_{ab} & \equiv - (q^{(N,S)})_a^c \, (q^{(N,S)})_b^d \, D_c \, S_d \non \\
& =  - (q^{(N,S)})_a^c \, (q^{(N,S)})_b^d \, \nabla_c \, S_d \, .
\end{align}

In abstract notation, we decomposed the~$4$-metric~$\mathbf{g}$ in terms of the unit vectors~$\mathbf{N}$ and~$\mathbf{S}$, and the metric~$\mathbf{q^{(N,S)}}$ as
\begin{align}
& \mathbf{g}^{-1} = - \mathbf{N} \otimes \mathbf{N} + \mathbf{S} \otimes \mathbf{S} + \mathbf{q^{(N,S)}}^{-1} \, , \non \\
\textrm{or,} \quad & \mathbf{g} = - \ul{\mathbf{N}} \otimes \ul{\mathbf{N}} + \ul{\mathbf{S}} \otimes \ul{\mathbf{S}} + \mathbf{q^{(N,S)}} \, ,
\end{align}
where~$\mathbf{N} = N^a$,~$\mathbf{S} = S^a$, and~$\ul{\mathbf{N}}$ and~$\ul{\mathbf{S}}$ are their respective duals.

\subsection{Hyperboloidal Slices}\label{sec:Hyp_slices}

The most general method for constructing hyperboloidal slices involves defining a hyperboloidal time~$t$ in terms of the physical time~$T$ and a height function~$H(R)$, such that the level sets of~$t$ asymptote to outgoing null hypersurfaces towards~$\mathscr{I}^+$~\cite{BeiMur98, MalMur03, Zen07},
\begin{align}\label{eq:Hyp_time}
t = T - H(R) : \quad &\ \nabla_a t \, \nabla^a t < 0 \textrm{ everywhere, and } \non \\
& \xi^\mu \, \nabla_\mu t \rightarrow 0 \textrm{ as } R \rightarrow \infty \, .
\end{align}
This gives the necessary condition on the height function
\begin{align}\label{eq:Height_function}
C_+^R \, H' \rightarrow 1 \, \textrm{ as } \, R \rightarrow \infty \, .
\end{align}

In our construction, we introduce a compactified radial coordinate~$r$ on these slices and choose the height function in a way that the outgoing coordinate lightspeed is preserved under the coordinate transformation
\begin{align}\label{eq:Hyp_Coords}
& t = T - H(R) \, , \quad \textrm{and} \quad r  = r(R) \, ,  \non \\
\textrm{with } & t \in (-\infty, \infty) \, , \textrm{ and } r \in [0, r_\mathscr{I}] \, .
\end{align}
The metric in this new coordinate basis, which we denote as~$x^\mu = (t,r,\theta,\phi)$, looks
\begin{align}\label{eq:hyp_Metric_Sph_Symm_Stat}
g_{\mu \nu} = 
\left( \begin{array}{cccc}
\frac{2 \, c_+^r \, c_-^r}{c_+^r - c_-^r} & \frac{(c_+^r + c_-^r)}{c_+^r - c_-^r} & 0 & 0 \\
\frac{(c_+^r + c_-^r)}{c_+^r - c_-^r} & \frac{2}{c_+^r - c_-^r} & 0 & 0 \\
0 & 0 & R^2 & 0 \\
0 & 0 & 0 & R^2 \, \sin^2 \theta
\end{array} \right) \, ,
\end{align}
with
\begin{align}
c_\pm^r = \frac{C_\pm^R}{(1 - C_\pm^R \, H') R'} \, .
\end{align}

Taking~$c_+^R = 1$ introduces the issue of needing to impose boundary conditions at the horizon, if it exists. We, therefore, choose~$H'$ such that it gives~$c_+^r = C_+^R$ everywhere. This leads to the following expressions:
\begin{align}\label{eq:Height_prime}
H' = \frac{R'-1}{C_+^R \, R'} \, , \quad \textrm{and,} \quad c_-^r = \frac{C_+^R \, C_-^R}{(C_+^R - C_-^R) R' + C_-^R} \, .
\end{align}
This choice ensures that the outgoing coordinate ligthspeed vanishes at the horizon, where~$C_+^R$ vanishes in our gauge, and the incoming coordinate lightspeed vanishes as~$R \rightarrow \infty$, as~$R' \rightarrow \infty$ there. Consequently, we do not need to impose any boundary conditions in both of these regions.

We adopt a radial compactification such that~$r$ transitions monotonically from~$0$ to a finite positive value~$r_\mathscr{I}$ as~$R$ goes from~$0$ to~$\infty$. Additionally,~$H'$ to be defined at the horizon, which is a point corresponding to~$C_+^R = 0$, requires~$R' = 1$ there. We define the position of the horizon as the greatest radial value~$R = R_h$ where~$C_+^R = 0$, and construct our hyperboloidal slices to coincide with the Cauchy slices for~$R \leq R_h$, and then make a smooth transition at~$R = R_h$ such that they reach~$\mathscr{I}^+$ at~$r = r_\mathscr{I}$. This requires
\begin{align}\label{eq:R_r_Horizon}
R'(R_h) = 1 \, , \textrm{ and,} \quad R^{(k)} (R_h) = 0 \quad \forall \, k \geq 2 \, .
\end{align}
We take~$R_h = 0$ only when there is no horizon and the centre is regular. For a singular centre and no horizon case, we take~$R_h$ to be the excision radius.

One closed-form expression for such a compactification is
\begin{align}\label{eq:Compactification}
\hspace*{-1.0em} & R(r) \equiv \left \lbrace
\begin{array}{cc}
r, & \textrm{ for } r \in [0,R_h] \\
R_h + s \, \Omega(s)^{- \frac{1}{n-1}}, & \textrm{for } r \in (R_h, r_\mathscr{I}] \, , \\
 & \textrm{ and } 1 < n \leq 2 \, ,
\end{array}
\right. \non \\
& \textrm{where} \quad s \equiv r - r_h \, , \quad r_h = R_h \, , \quad s_\mathscr{I} \equiv r_\mathscr{I} - r_h \, ,
\end{align}
with~$\Omega$ satisfying
\begin{align}\label{eq:Omega_Horizon}
& \Omega(0) = 1 \, , \, \Omega^{(k)}(0) = 0 \, , \forall \, k > 0 \, , \non \\
& \Omega(s) > 0 \, , \textrm{ and } \Omega'(s) \leq 0 \, , \textrm{ for } 0 \leq s < s_\mathscr{I} \, , \non \\
& \Omega(s_\mathscr{I}) = 0 \, , \textrm{ and } \Omega'(s_\mathscr{I}) < 0 \, .
\end{align}
One choice of~$\Omega(s)$ satisfying all these properties is
\begin{equation}\label{eq:Omega}
\hspace*{-0.7em} \Omega(s) = 1 - \frac{1}{2}\frac{s^2}{s_{\mathscr{I}}^2}\biggl[\tanh \biggl\{\tan \left(\pi\left(\frac{s}{s_{\mathscr{I}}} - \frac{1}{2}\right)\right)\biggl\} \, + \, 1 \biggl] \, ,
\end{equation}
cf~\cite{GauVanHil21, GauRedKum26, Gau26}. For all our purposes, we will take~$s_\mathscr{I} = 1$, giving $r_\mathscr{I} = r_h + 1$, and~$n = 2$, giving~$R' \sim 2 \, R^2$ for large~$R$. 

Additionally,~$n$ here is the compactification parameter which controls the asymptotic behaviour of the compactification, $R' \sim 2 \, R^n/ (n-1)$ for large~$R$~\cite{CalGunHil06}, and thereby, of the slices, as the height function, defined in~\eqref{eq:Height_prime}, also depends on~$R'$. This choice of~$R(r)$ ensure that~$H'$, given in~\eqref{eq:Height_prime}, satisfies the necessary condition~\eqref{eq:Height_function}. In fact, it gives an even stronger condition
\begin{align}\label{eq:Hprime_Compact}
\xi^\mu \, \nabla_\mu t =  1 - C_+^R \, H' = O \left( \frac{1}{R'} \right) = O \left( \Omega^{\frac{n}{n-1}} \right) \, ,
\end{align}
which becomes~$O(\Omega^2)$, or~$O(1/R^2))$, for the conformal case~$n=2$.

The standard lapse~$\alpha$, shift~$\beta^\mu$, unit normal~$n^\mu$ and the spatial metric~$\gamma_{\mu\nu}^{(n)}$ associated with the slices~$\Sigma_t$, the level-sets of~$t$, in these coordinates are
\begin{align}
& \hspace*{-1.0em} \alpha = R' \sqrt{\frac{ C_+^R (C_+^R - C_-^R)}{2 \, ((C_+^R - C_-^R) R' + C_-^R)}} \, , \non \\
& \hspace*{-1.0em} \beta^\mu = \left\lbrace 0 , - \frac{1}{2} C_+^R \left( \frac{(C_+^R - C_-^R) R' + 2 \, C_-^R}{(C_+^R - C_-^R) R' + C_-^R} \right) , 0 , 0 \right\rbrace \, , \non \\
& n_\mu = \left\lbrace -\alpha, 0, 0, 0 \right\rbrace \, , \quad n^\mu = \left\lbrace \frac{1}{\alpha}, \frac{\beta^r}{\alpha}, 0, 0 \right\rbrace \, , \non \\
& \gamma_{\mu\nu}^{(n)} = g_{\mu\nu} + n_\mu n_\nu \, , \quad \gamma^{(n)} = \det \gamma_{ij}^{(n)} \, .
\end{align}
All remaining quantities, such as the extrinsic curvature~$K^{(n)}_{\mu\nu}$, can be calculated using the standard definitions.

Here again, we foliate each~$\Sigma_t$ by the level sets of~$r$, and denote the resulting slices by~$\Sigma_{t,r}$. The spatial lapse~$l$, shift vector~$l^\mu$, unit normal~$s^\mu$ and the metric on the~$2$-sphere~$q^{(n,s)}_{\mu\nu}$ are then expressed as
\begin{align}
& l = \sqrt{\frac{2 \, ((C_+^R - C_-^R) R' + C_-^R)}{C_+^R (C_+^R - C_-^R)}} = \frac{R'}{\alpha} \, , \quad l^\mu = \{ 0 , 0, 0, 0 \} \, , \non \\
& s_\mu = \left\lbrace \frac{R' \beta^r}{\alpha}, \frac{R'}{\alpha}, 0, 0 \right\rbrace \, , \quad s^\mu = \left\lbrace 0, \frac{\alpha}{R'}, 0, 0 \right\rbrace \, , \non \\
& q_{\mu\nu}^{(n,s)} = \gamma_{\mu\nu}^{(n)} - s_\mu s_\nu \, , \quad q^{(n,s)} = \det q_{AB}^{(n,s)} \, ,
\end{align}
which gives,
\begin{align}
q_{\mu\nu}^{(n,s)} = \textrm{diag}(0, 0, R^2 , R^2 \sin^2 \theta) \, , 
\end{align}
with~$q^{(n,s)} \equiv \det q_{\mu\nu}^{(n,s)} = R^4 \sin^2\theta$. The associated extrinsic curvature~$K^{(n,s)}_{\mu\nu}$ on the~$2$-sphere can be calculated using the standard definition
\begin{align}
K^{(n,s)}_{ab} & \equiv - (q^{(n,s)})_a^c \, (q^{(n,s)})_b^d \: \nabla_c \, s_d \, .
\end{align}

In abstract notation, the~$4$-metric~$\mathbf{g}$ again decomposes in terms of the unit vectors~$\mathbf{n}$ and~$\mathbf{s}$, and the metric~$\mathbf{q^{(n,s)}}$ as
\begin{align}
& \mathbf{g}^{-1} = - \mathbf{n} \otimes \mathbf{n} + \mathbf{s} \otimes \mathbf{s} + \mathbf{q^{(n,s)}}^{-1} \, , \non \\
\textrm{or,} \quad & \mathbf{g} = - \ul{\mathbf{n}} \otimes \ul{\mathbf{n}} + \ul{\mathbf{s}} \otimes \ul{\mathbf{s}} + \mathbf{q^{(n,s)}} \, ,
\end{align}
where~$\mathbf{n} = n^a$,~$\mathbf{s} = s^a$, and~$\ul{\mathbf{n}}$ and~$\ul{\mathbf{s}}$ are their respective duals.

\subsection{(Non-)Linear Wave Equations}\label{sec:WEs}

We now consider a broader class of wave equations than those considered in our previous works~\cite{GauVanHil21, GauRedKum26, Gau26}, given by
\begin{align}\label{eq:Wave_Eq}
(\Box - F) \psi - \lambda \, \psi^3 = 0 \, ,
\end{align}
with,~$\psi = \psi(T,R,\theta,\phi)$,~$F = F(R,\theta,\phi)$,~$\lambda = \lambda(R,\theta,\phi)$, and $\Box \psi \equiv g^{ab} \, \nabla_a \nabla_b \psi$. The metric considered here,~\eqref{eq:Inv_Metric_Sph_Symm_Stat}-\eqref{eq:Sph_Symm_Stat}, is a more complex case than before. As we will see in sec.~\ref{sec:Cons_Energy_hyp_slices}, this system has a well-defined notion of conserved energy, which is positive definite whenever~$F \geq 0$ and~$\lambda \geq 0$, at all spacetime points.

This model system can be used to study linear perturbations of Schwarzschild and Reissner-Nordstr\"om black holes, and is our first attempt to incorporate nonlinear systems into our~SBP scheme. While we focus here on cubic nonlinearity, the general case of~$\psi^k$ for any integer~$k \geq 2$ can be addressed similarly.

Expanding it in the coordinate basis~\eqref{eq:Std_Sph_Pol_Coords}, this equation becomes
\begin{align}\label{eq:NLWE}
& - 2 \left( \frac{\p_T^2 + \left( C_+^R + C_-^R \right) \p_T \p_R + C_+^R \, C_-^R \, \p_R^2}{C_+^R - C_-^R} \right) \psi - F \, \psi \non \\
& - 2 \left( \frac{1}{R} \frac{C_+^R + C_-^R}{C_+^R - C_-^R} + \frac{C_+^R \, (C_-^R)' - C_-^R \, (C_+^R)'}{\left( C_+^R - C_-^R \right)^2} \right) \p_T \psi \non \\
& - 2 \left( \frac{2}{R} \frac{C_+^R \, C_-^R}{C_+^R - C_-^R} + \frac{(C_+^R)^2 \, (C_-^R)' - (C_-^R)^2 \, (C_+^R)'}{\left( C_+^R - C_-^R \right)^2} \right) \p_R \psi \non \\
& + \frac{1}{R^2 \sin \theta} \p_\theta \left( \sin\theta \, \p_\theta \psi \right) + \frac{1}{R^2 \sin^2 \theta} \p_\phi^2 \psi - \lambda \, \psi^3 = 0 \, .
\end{align}
which has coordinate singularities along the~$z$-axis, where $\sin\theta = 0$, and at the origin, where~$R = 0$. The formally singular behaviour on the~$z$-axis can be eliminated by rewriting this equation here as
\begin{align}\label{eq:NLWE_z-axis}
& - 2 \left( \frac{\p_T^2 + \left( C_+^R + C_-^R \right) \p_T \p_R + C_+^R \, C_-^R \, \p_R^2}{C_+^R - C_-^R} \right) \psi_{(m=0)} \non \\
& - 2 \left( \frac{1}{R} \frac{C_+^R + C_-^R}{C_+^R - C_-^R} + \frac{C_+^R \, (C_-^R)' - C_-^R \, (C_+^R)'}{\left( C_+^R - C_-^R \right)^2} \right) \p_T \psi_{(m=0)} \non \\
& \hspace*{-1.0em} - 2 \left( \frac{2}{R} \frac{C_+^R \, C_-^R}{C_+^R - C_-^R} + \frac{(C_+^R)^2 \, (C_-^R)' - (C_-^R)^2 \, (C_+^R)'}{\left( C_+^R - C_-^R \right)^2} \right) \p_R \psi_{(m=0)} \non \\
& + \frac{2}{R^2} \, \p_\theta^2 \psi_{(m=0)} - F_{(m=0)} \, \psi_{(m=0)} - \lambda_{(m=0)} \, \psi_{(m=0)}^3 = 0 \, ,
\end{align}
consisting only of the~$m=0$ mode.

For a regular center,~$C_+^R + C_-^R$ must be an odd function of~$R$, while~$C_+^R - C_-^R$ must be even, which implies that~$C_+^R + C_-^R = (C_+^R)' - (C_-^R)' = 0$ at~$R = 0$. Using this, and the parity conditions of the~$l=0$ mode of the solution, we can express these equations in following form at the origin
\begin{align}\label{eq:NLWE_Origin}
& - \left( \frac{\p_T^2 + 3 \,(C_+^R)' \, \p_T  - 3 \, (C_+^R)^2 \, \p_R^2}{C_+^R} \right) \psi_{(l=0)} \non \\
& - F_{(l=0)} \, \psi_{(l=0)} - \lambda_{(l=0)} \, \psi_{(l=0)}^3 = 0 \, .
\end{align}

For a singular centre, corresponding to~$R_h > 0$, like in a black hole, we will excise the region inside the horizon, choose a gauge corresponding to the conditions~\eqref{eq:Horizon_Parameters}, and then rewrite the equations on the horizon as
\begin{align}\label{eq:NLWE_Horizon}
& - 2 \left( \p_T^2 - \p_T \p_R + \left( (C_+^R)' - \frac{1}{R} \right) \p_T - (C_+^R)' \, \p_R \right) \psi \non \\
& + \frac{1}{R^2 \sin \theta} \p_\theta \left( \sin\theta \, \p_\theta \psi \right) + \frac{1}{R^2 \sin^2 \theta} \p_\phi^2 \psi - F \, \psi - \lambda \, \psi^3 = 0 \, ,
\end{align}
everywhere, and
\begin{align}\label{eq:NLWE_Horizon_z-axis}
& - 2 \left( \p_T^2 - \p_T \p_R + \left( (C_+^R)' - \frac{1}{R} \right) \p_T - (C_+^R)' \, \p_R \right) \psi_{(m=0)} \non \\
& + \frac{2}{R^2} \, \p_\theta^2 \psi_{(m=0)} - F_{(m=0)} \, \psi_{(m=0)} - \lambda_{(m=0)} \, \psi_{(m=0)}^3 = 0 \, ,
\end{align}
on the~$z$-axis.

Like in our previous work~\cite{GauRedKum26}, we define
\begin{align}\label{eq:m=0_mode}
\psi_{(m=0)}(T, R, \theta) \equiv \frac{1}{2\pi} \int_0^{2\pi} \psi(T, R, \theta, \phi) \, d\phi \, ,
\end{align}
and
\begin{align}\label{eq:l=0_mode}
\hspace*{-1.0em} \psi_{(l=0)}(T, R) \equiv \frac{1}{4\pi} \int_{\theta = 0}^{\pi} \int_{\phi = 0}^{2\pi} \psi(T, R, \theta, \phi) \, \sin\theta \, d\theta \, d\phi \, ,
\end{align}
and, give similar definitions for~$F_{(m=0)}$,~$F_{(l=0)}$, $\lambda_{(m=0)}$, and $\lambda_{(m=0)}$, provided~$F$ and~$\lambda$ are regular on the~$z$-axis and at the origin.

As observed in~\cite{GauRedKum26},~$\psi$ satisfies the following parity conditions on the~$z$-axis and at the origin
\begin{align}\label{eq:Parity}
& \psi(T, R, -\theta, \phi) = \left\{
\begin{array}{cc}
\psi(T, R, \theta, \phi + \pi) \, , & \textrm{for} \, 0 \leq \phi < \pi \\
\psi(T, R, \theta, \phi - \pi) \, , & \textrm{for} \, \pi \leq \phi < 2\pi \, ,
\end{array}
\right. \non \\
& \psi(T, R, \pi + \theta, \phi) = \left\{
\begin{array}{c}
\psi(T, R,\pi - \theta, \phi + \pi) \, , \\
\textrm{for} \, 0 \leq \phi < \pi \\
\psi(T, R,\pi - \theta, \phi - \pi) \, , \\
\textrm{for} \, \pi \leq \phi < 2\pi \, ,
\end{array}
\right. \non \\
& \psi(T,-R,\theta,\phi) = \left\{
\begin{array}{c}
\psi(T, R, \pi - \theta, \phi + \pi) \, , \\
\textrm{for} \, 0 \leq \phi < \pi \\
\psi(T, R, \pi - \theta, \phi - \pi) \, , \\
\textrm{for} \, \pi \leq \phi < 2\pi \, ,
\end{array}
\right.
\end{align}
and the following periodicity conditions along~$\hat{\phi}$
\begin{align}\label{eq:Parity_phi}
& \psi(T, R, \theta, - \phi) = \psi(T, R, \theta, 2\pi - \phi) \, , \non \\
& \psi(T, R, \theta, 2\pi + \phi) = \psi(T, R, \theta, \phi) \, .
\end{align}
The parity conditions of the~$m=0$ and~$l=0$ modes can now be deduced from the fact that they are independent of~$\phi$, and~$\theta$ and~$\phi$, respectively, and is given by
\begin{align}\label{eq:Parity_m=0_l=0}
& \psi_{(m=0)} (T, R, -\theta) = \psi_{(m=0)} (T, R, \theta) \, , \non \\
& \psi_{(m=0)} (T, R, \pi + \theta) =
\psi_{(m=0)} (T, R,\pi - \theta) \, , \non \\
& \psi_{(l=0)} (T,-R) = \psi_{(l=0)} (T, R) \, .
\end{align}
Similarly, for a regular centre, the parity conditions on $C_\pm^R$ at the origin are
\begin{align}\label{eq:Parity_Cpm_R}
\hspace*{-1.0em} C_\pm^R (-R) = - C_\mp^R (R) \, , \textrm{ and, } (C_\pm^R)' (-R) = (C_\mp^R)' (R) \, .
\end{align}

\subsection{First Order Reduction}\label{sec:FOR}

As noted in~\cite{GauRedKum26}, a natural and covariant first-order reduction~(FOR) of this system assigns a vectorial property to the resulting state vector and consists of regular variables is~$\psi_a \equiv \p_a \psi$. The resulting Cauchy~FOR variables are
\begin{align}\label{eq:FOR_TR_comps}
& \psi_T \equiv \p_{T} \psi \, , \; \psi_R \equiv \p_{R} \psi \, , \; \psi_{\theta} \equiv \p_{\theta} \psi \, , \; \psi_{\phi} \equiv \p_{\phi} \psi \, ,
\end{align}
and the associated~FOR constraints are~$\mathcal{C}_{i'} \equiv \psi_{i'} - \p_{i'} \psi = 0$, which, in our coordinate system, reduce to
\begin{align}
\hspace*{-0.7em} C_R \equiv \psi_R - \p_R \psi \, , \, C_\theta \equiv \psi_\theta - \p_\theta \psi \, , \, C_\phi \equiv \psi_\phi - \p_\phi \psi \, .
\end{align}
The corresponding dual components,~$\psi^a \equiv g^{ab} \, \p_b \psi$, are
\begin{align}\label{eq:FORu_TR_comps_TR_vars}
& \psi^T = - \frac{2 \, \psi_T + \left( C_+^R + C_-^R \right) \psi_R}{C_+^R - C_-^R} \, , \non \\
& \psi^R = - \frac{\left( C_+^R + C_-^R \right) \psi_T + 2 \, C_+^R \, C_-^R \, \psi_R}{C_+^R - C_-^R} \, , \non \\
& \psi^\theta = \frac{\psi_\theta}{R^2} \, , \quad \psi^\phi = \frac{\psi_\phi}{R^2 \, \sin^2 \theta} \, .
\end{align}
These components will be used later while introducing discretization.

This~FOR reduces the second-order partial differential equation~\eqref{eq:NLWE} to the following system of first-order partial differential equations
\begin{align}\label{eq:NLWE_FOR_Constraint_damping}
\p_T \psi = &\ \psi_T \, , \non \\
\p_T \psi_T = &\ - \left( C_+^R + C_-^R \right) \p_R \psi_T - C_+^R \, C_-^R \, \p_R \psi_R \non \\
& - \left( \frac{C_+^R + C_-^R}{R} + \frac{C_+^R \, (C_-^R)' - C_-^R \, (C_+^R)'}{C_+^R - C_-^R} \right) \psi_T \non \\
& - \left( \frac{2 \, C_+^R \, C_-^R}{R} + \frac{(C_+^R)^2 \, (C_-^R)' - (C_-^R)^2 \, (C_+^R)'}{C_+^R - C_-^R} \right) \psi_R \non \\
& + \frac{\left( C_+^R - C_-^R \right)}{2 \, R^2} \left( \frac{1}{\sin \theta} \p_\theta \left( \sin\theta \, \psi_\theta \right) + \frac{1}{\sin^2 \theta} \p_\phi \psi_\phi \right) \non \\
& - \frac{1}{2} \left( C_+^R - C_-^R \right) \left( F \, \psi + \lambda \, \psi^3 \right) \, , \non \\
\p_T \psi_R = &\ \p_R \psi_T + \zeta \, (\p_R \psi - \psi_R) \, , \non \\
\p_T \psi_\theta = &\ \p_\theta \psi_T + \zeta \, (\p_\theta \psi -  \psi_\theta) \, , \non \\
\p_T \psi_\phi = &\ \p_\phi \psi_T + \zeta \, (\p_\phi \psi -  \psi_\phi) \, .
\end{align}
It is important to note that we added the constraint damping terms to the spatial part of the system via vector addition, by multiplying them by the same constraint damping parameter~$\zeta$. These terms damp any~FOR constraint violations exponentially,~$C_{i'}(T) = C_{i'}(0) e^{-\zeta \, T}$. As we observed in~\cite{GauRedKum26}, and we will see again in sec., using the same~FOR constraint damping parameter~$\zeta$ for each~$C_{i'}$ ensures that the overall system remains symmetric hyperbolic.

The equations on the~$z$-axis and at the regular origin reduce to
\begin{align}\label{eq:NLWE_FOR_Constraint_damping_z-axis}
\p_T \psi = &\ \psi_T \, , \non \\
\p_T \psi_T = &\ - \left( C_+^R + C_-^R \right) \p_R \psi_{T (m=0)} - C_+^R \, C_-^R \, \p_R \psi_{R (m=0)} \non \\
& \hspace*{-1.0em} - \left( \frac{C_+^R + C_-^R}{R} + \frac{C_+^R \, (C_-^R)' - C_-^R \, (C_+^R)'}{\left( C_+^R - C_-^R \right)} \right) \psi_{T (m=0)} \non \\
& \hspace*{-3.0em} - \left( \frac{2 \, C_+^R \, C_-^R}{R} + \frac{(C_+^R)^2 \, (C_-^R)' - (C_-^R)^2 \, (C_+^R)'}{\left( C_+^R - C_-^R \right)} \right) \psi_{R (m=0)} \non \\
& + \left( C_+^R - C_-^R \right) \bigg( \frac{\p_\theta \psi_{\theta \, (m=0)}}{R^2} - \frac{1}{2} F_{(m=0)} \, \psi_{(m=0)} \non \\
& - \frac{1}{2} \lambda_{(m=0)} \, \psi_{(m=0)}^3 \bigg) \, , \non \\
\p_T \psi_R = &\ \p_R \psi_T + \zeta \, (\p_R \psi - \psi_R) \, , \non \\
\p_T \psi_\theta = &\ \p_\theta \psi_T + \zeta \, (\p_\theta \psi -  \psi_\theta) \, , \non \\
\p_T \psi_\phi = &\ 0 \, ,
\end{align}
and
\begin{align}\label{eq:NLWE_FOR_Constraint_damping_origin}
\p_T \psi = &\ \psi_T \, , \non \\
\p_T \psi_T = &\ 3 \left( C_+^R \right)^2 \p_R \psi_{R (l=0)} - 3 \left( C_+^R \right)' \psi_{T (l=0)} - C_+^R \, (F \, \psi \non \\
& + \lambda \, \psi^3) \, , \non \\
\p_T \psi_R = &\ \p_R \psi_T + \zeta \, (\p_R \psi - \psi_R) \, , \non \\
\p_T \psi_\theta = &\ 0 \, , \non \\
\p_T \psi_\phi = &\ 0 \, .
\end{align}
respectively, whereas on the horizon, they become
\begin{align}\label{eq:NLWE_FOR_Constraint_damping_Horizon}
\p_T \psi = &\ \psi_T \, , \non \\
\p_T \psi_T = &\ \p_R \psi_T + \left( \frac{1}{R} - (C_+^R)' \right) \psi_T + (C_+^R)' \, \psi_R \non \\
& + \frac{1}{2 R^2} \left( \frac{1}{\sin \theta} \p_\theta \left( \sin\theta \, \psi_\theta \right) + \frac{1}{\sin^2 \theta} \p_\phi \psi_\phi \right) \non \\
& - \frac{1}{2} \, F \, \psi - \frac{1}{2} \, \lambda \, \psi^3 \, , \non \\
\p_T \psi_R = &\ \p_R \psi_T + \zeta \, (\p_R \psi - \psi_R) \, , \non \\
\p_T \psi_\theta = &\ \p_\theta \psi_T + \zeta \, (\p_\theta \psi -  \psi_\theta) \, , \non \\
\p_T \psi_\phi = &\ \p_\phi \psi_T + \zeta \, (\p_\phi \psi -  \psi_\phi) \, .
\end{align}
everywhere, and
\begin{align}\label{eq:NLWE_FOR_Constraint_damping_Horizon_z-axis}
\p_T \psi = &\ \psi_T \, , \non \\
\p_T \psi_T = &\ \p_R \psi_T + \left( \frac{1}{R} - (C_+^R)' \right) \psi_T + (C_+^R)' \, \psi_R \non \\
& + \frac{\p_\theta \psi_{\theta \, (m=0)}}{R^2} - \frac{1}{2} \left( F \, \psi + \lambda \, \psi^3 \right) \, , \non \\
\p_T \psi_R = &\ \p_R \psi_T + \zeta \, (\p_R \psi - \psi_R) \, , \non \\
\p_T \psi_\theta = &\ \p_\theta \psi_T + \zeta \, (\p_\theta \psi -  \psi_\theta) \, , \non \\
\p_T \psi_\phi = &\ 0 \, .
\end{align}
on the~$z$-axis. Here again, we introduce the~$m = 0$ and $l = 0$ modes defined in~\eqref{eq:m=0_mode} and~\eqref{eq:l=0_mode}, respectively.

The~$R$- and~$\theta$-derivatives introduce a minus sign to the parity conditions of the corresponding~FOR variables
\begin{align}\label{eq:Parity_FOR_R_theta}
& \psi_\theta (T, R, -\theta, \phi) = \left\{
\begin{array}{cc}
- \psi_\theta (T, R, \theta, \phi + \pi) \, , & \textrm{for} \, 0 \leq \phi < \pi \\
- \psi_\theta (T, R, \theta, \phi - \pi) \, , & \textrm{for} \, \pi \leq \phi < 2\pi \, ,
\end{array}
\right. \non \\
& \psi_\theta (T, R, \pi + \theta, \phi) = \left\{
\begin{array}{c} 
- \psi_\theta (T, R,\pi - \theta, \phi + \pi) \, , \\
\textrm{for} \, 0 \leq \phi < \pi \\
- \psi_\theta (T, R,\pi - \theta, \phi - \pi) \, , \\
\textrm{for} \, \pi \leq \phi < 2\pi \, ,
\end{array}
\right. \non \\
& \psi_R (T,-R,\theta,\phi) = \left\{
\begin{array}{c}
- \psi_R (T, R, \pi - \theta, \phi + \pi) \, , \\
\textrm{for} \, 0 \leq \phi < \pi \\
- \psi_R (T, R, \pi - \theta, \phi - \pi) \, , \\
\textrm{for} \, \pi \leq \phi < 2\pi \, .
\end{array}
\right.
\end{align}
keeping them the same as before~\eqref{eq:Parity} for the remaining variables. The~$\phi$-derivative does not change any parity condition along~$\hat{\phi}$. 
The parity conditions of the corresponding~$m=0$ and~$l=0$ modes follow similarly,
\begin{align}\label{eq:Parity_FOR_R_theta_m=0_l=0}
& \psi_{\theta (m=0)} (T, R, -\theta) = - \psi_{\theta (m=0)} (T, R, \theta) \, , \non \\
& \psi_{\theta (m=0)} (T, R, \pi + \theta) = - \psi_{\theta (m=0)} (T, R,\pi - \theta) \, , \non \\
& \psi_{R (l=0)} (T,-R) = - \psi_{R (l=0)} (T, R) \, .
\end{align}

\subsection{Characteristic Variables}\label{sec:FOR_Characteristic}

Again from~\cite{GauRedKum26}, the resulting equations are fully regular at~$\mathscr{I}^+$ whenever expressed in terms of the characteristic~FOR variables, which are now defined as
\begin{align}\label{eq:FOR_xi_comps}
& \psi_\xi \equiv \xi^a \, \psi_a = \psi_T + C_+^R \, \psi_R \, , \;\; \psi_{\underline{\xi}} \equiv \ul{\xi}^a \, \psi_a = \psi_T + C_-^R \, \psi_R \, .
\end{align}
The dual components in terms of these variables now look like
\begin{align}\label{eq:FORu_TR_comps_null_vars}
& \psi^T = - \frac{\psi_\xi + \psi_{\ul \xi}}{C_+^R - C_-^R} \, , \quad \psi^R = - \frac{ C_-^R \, \psi_\xi + C_+^R \, \psi_{\ul \xi}}{C_+^R - C_-^R} \, ,
\end{align}
and the~FOR system reduces to
\begin{align}\label{eq:NLWE_Characteristic_FOR_Constraint_damping}
\p_T \psi = &\ - \frac{C_-^R \, \psi_\xi - C_+^R \, \psi_{\ul \xi}}{C_+^R - C_-^R} \, , \non \\
\p_T \psi_\xi = &\ - C_-^R \, \p_R \psi_\xi - \frac{\left( C_+^R \, (C_-^R)' - C_-^R \, (C_+^R)' \right) \, \psi_\xi}{C_+^R - C_-^R} \non \\
& + \frac{C_+^R - C_-^R}{2 R^2} \bigg( \frac{1}{\sin \theta} \p_\theta \left( \sin\theta \: \psi_\theta \right) + \frac{1}{\sin^2 \theta} \, \p_\phi \psi_\phi \bigg) \non \\
& - \frac{C_-^R \, \psi_\xi + C_+^R \, \psi_{\ul \xi}}{R} - \frac{1}{2} \left( C_+^R - C_-^R \right) \left( F \, \psi + \lambda \, \psi^3 \right) \non \\ 
& + \zeta \, C_+^R \left( \p_R \psi - \frac{\psi_\xi - \psi_{\ul \xi}}{C_+^R - C_-^R} \right) \, , \non \\
\p_T \psi_{\underline{\xi}} = &\ - C_+^R \, \p_R \psi_{\ul \xi} - \frac{\left( C_+^R \, (C_-^R)' - C_-^R \, (C_+^R)' \right) \, \psi_{\ul \xi}}{C_+^R - C_-^R} \non \\
& + \frac{C_+^R - C_-^R}{2 R^2} \bigg( \frac{1}{\sin \theta} \p_\theta \left( \sin\theta \: \psi_\theta \right) + \frac{1}{\sin^2 \theta} \, \p_\phi \psi_\phi \bigg) \non \\
& - \frac{C_-^R \, \psi_\xi + C_+^R \, \psi_{\ul \xi}}{R} - \frac{1}{2} \left( C_+^R - C_-^R \right) \left( F \, \psi + \lambda \, \psi^3 \right) \non \\
& + \zeta \, C_-^R \left( \p_R \psi - \frac{\psi_\xi - \psi_{\ul \xi}}{C_+^R - C_-^R} \right) \, , \non \\
\p_T \psi_\theta = &\ - \frac{C_-^R \, \p_\theta \psi_\xi - C_+^R \, \p_\theta \psi_{\ul \xi}}{C_+^R - C_-^R} + \zeta \, (\p_\theta \psi -  \psi_\theta) \, , \non \\
\p_T \psi_\phi = &\ - \frac{C_-^R \, \p_\phi \psi_\xi - C_+^R \, \p_\phi \psi_{\ul \xi}}{C_+^R - C_-^R} + \zeta \, (\p_\phi \psi -  \psi_\phi) \, ,
\end{align}
everywhere, and,
\begin{align}\label{eq:NLWE_Characteristic_FOR_Constraint_damping_z-axis}
\p_T \psi = &\ - \frac{C_-^R \, \psi_\xi - C_+^R \, \psi_{\ul \xi}}{C_+^R - C_-^R} \, , \non \\
\p_T \psi_\xi = &\ - C_-^R \, \p_R \psi_\xi - \frac{\left( C_+^R \, (C_-^R)' - C_-^R \, (C_+^R)' \right) \, \psi_\xi}{C_+^R - C_-^R} \non \\
& - \frac{C_-^R \, \psi_\xi + C_+^R \, \psi_{\ul \xi}}{R} + \frac{C_+^R - C_-^R}{R^2} \, \p_\theta \psi_{\theta (m=0)} \non \\
& - \frac{1}{2} \left( C_+^R - C_-^R \right) \left( F \, \psi + \lambda \, \psi^3 \right) \non \\
& + \zeta \, C_+^R \left( \p_R \psi - \frac{\psi_\xi - \psi_{\ul \xi}}{C_+^R - C_-^R} \right) \, , \non \\
\p_T \psi_{\underline{\xi}} = &\ - C_+^R \, \p_R \psi_{\ul \xi} - \frac{\left( C_+^R \, (C_-^R)' - C_-^R \, (C_+^R)' \right) \, \psi_{\ul \xi}}{C_+^R - C_-^R} \non \\
& - \frac{C_-^R \, \psi_\xi + C_+^R \, \psi_{\ul \xi}}{R} + \frac{C_+^R - C_-^R}{R^2} \, \p_\theta \psi_{\theta (m=0)} \non \\
& - \frac{1}{2} \left( C_+^R - C_-^R \right) \left( F \, \psi + \lambda \, \psi^3 \right) \non \\
& + \zeta \, C_-^R \left( \p_R \psi - \frac{\psi_\xi - \psi_{\ul \xi}}{C_+^R - C_-^R} \right) \, , \non \\
\p_T \psi_\theta = &\ - \frac{C_-^R \, \p_\theta \psi_\xi - C_+^R \, \p_\theta \psi_{\ul \xi}}{C_+^R - C_-^R} + \zeta \, (\p_\theta \psi -  \psi_\theta) \, , \non \\
\p_T \psi_\phi = &\ 0 \, ,
\end{align}
on the~$z$-axis. For a regular centre, it reduces to
\begin{align}\label{eq:NLWE_Characteristic_FOR_Constraint_damping_origin}
\p_T \psi = &\ \frac{\psi_\xi + \psi_{\ul \xi}}{2} \, , \non \\
\p_T \psi_\xi = &\ \frac{C_+^R}{2} \Big( 6 \, \p_R \psi_{\xi (l=0)} + \p_R \psi_\xi + \p_R \psi_{\ul \xi} \Big) \non \\
& - \frac{\left( C_+^R \right)'}{2} \left( 6 \, \psi_{\xi (l=0)} + \psi_\xi - \psi_{\ul \xi} \right) \non \\
& - C_+^R \left( F \, \psi + \lambda \, \psi^3 \right) + \zeta \left( C_+^R \, \p_R \psi - \frac{\psi_\xi - \psi_{\ul \xi}}{2} \right) \, , \non \\
\p_T \psi_{\underline{\xi}} = &\ 3 \, C_+^R \, \p_R \psi_{\xi (l=0)} - \frac{C_+^R}{2} \Big( \p_R \psi_\xi + \p_R \psi_{\ul \xi} \Big) \non \\
&  - \frac{\left( C_+^R \right)'}{2} \left( 6 \, \psi_{\xi (l=0)} + \psi_\xi - \psi_{\ul \xi} \right) \non \\
& - C_+^R \left( F \, \psi + \lambda \, \psi^3 \right) - \zeta \left( C_+^R \, \p_R \psi - \frac{\psi_\xi - \psi_{\ul \xi}}{2} \right) \, , \non \\
\p_T \psi_\theta = &\ 0 \, , \non \\
\p_T \psi_\phi = &\ 0 \, .
\end{align}
at the origin.

Under the conditions~\eqref{eq:Parity_Cpm_R}, for a regular centre, and \eqref{eq:Parity_FOR_R_theta}, the parity conditions of these characteristic variables reduce to
\begin{align}\label{eq:Parity_FOR_xi_R}
& \psi_\xi (T,-R,\theta,\phi) = \left\{
\begin{array}{c}
\psi_{\ul \xi} (T, R, \pi - \theta, \phi + \pi) \, , \\
\textrm{for} \, 0 \leq \phi < \pi \\
\psi_{\ul \xi} (T, R, \pi - \theta, \phi - \pi) \, , \\
\textrm{for} \, \pi \leq \phi < 2\pi \, ,
\end{array}
\right. \non \\
& \psi_{\ul \xi} (T,-R,\theta,\phi) = \left\{
\begin{array}{c}
\psi_\xi (T, R, \pi - \theta, \phi + \pi) \, , \\
\textrm{for} \, 0 \leq \phi < \pi \\
\psi_\xi (T, R, \pi - \theta, \phi - \pi) \, , \\
\textrm{for} \, \pi \leq \phi < 2\pi \, ,
\end{array}
\right.
\end{align}
and so, their~$l=0$ modes give
\begin{align}\label{eq:Parity_FOR_xi_R_m=0_l=0}
& \psi_{\xi (l=0)} (T,-R) = \psi_{\ul{\xi} (l=0)} (T,R) \, , \non \\
& \psi_{\ul{\xi} (l=0)} (T,-R) = \psi_{\xi (l=0)} (T,R) \, ,
\end{align}
and we obtain the following relations at the regular origin
\begin{align}
\psi_{\ul{\xi} (l=0)} = \psi_{\xi (l=0)} \, , \textrm{ and, } \p_R \psi_{\ul{\xi} (l=0)} = - \p_R \psi_{\xi (l=0)} \, .
\end{align}
These relations were used to derive the equations~\eqref{eq:NLWE_Characteristic_FOR_Constraint_damping_origin} at the origin.

On a horizon, these equations reduce to
\begin{align}\label{eq:NLWE_Characteristic_FOR_Constraint_damping_Horizon}
\p_T \psi = &\ \psi_\xi \, , \non \\
\p_T \psi_\xi = &\ \p_R \psi_\xi + \left( \frac{1}{R} - (C_+^R)' \right) \psi_\xi - \frac{1}{2} \left( F \, \psi + \lambda \, \psi^3 \right) \non \\
& + \frac{1}{2 R^2} \left( \frac{1}{\sin \theta} \p_\theta \left( \sin\theta \: \psi_\theta \right) + \frac{1}{\sin^2 \theta} \, \p_\phi \psi_\phi \right) \, , \non \\
\p_T \psi_{\underline{\xi}} = &\ - (C_+^R)' \, \psi_{\ul \xi} + \frac{\psi_\xi}{R} - \frac{1}{2} \, F \, \psi - \zeta \left( \p_R \psi - \psi_\xi + \psi_{\ul \xi} \right) \non \\
& + \frac{1}{2 R^2} \left( \frac{1}{\sin \theta} \p_\theta \left( \sin\theta \: \psi_\theta \right) + \frac{1}{\sin^2 \theta} \, \p_\phi \psi_\phi \right) \, , \non \\
\p_T \psi_\theta = &\ \p_\theta \psi_\xi + \zeta \, (\p_\theta \psi -  \psi_\theta) \, , \non \\
\p_T \psi_\phi = &\ \p_\phi \psi_\xi + \zeta \, (\p_\phi \psi -  \psi_\phi) \, ,
\end{align}
everywhere, and,
\begin{align}\label{eq:NLWE_Characteristic_FOR_Constraint_damping_Horizon_z-axis}
\p_T \psi = &\ \psi_\xi \, , \non \\
\p_T \psi_\xi = &\ \p_R \psi_\xi + \left( \frac{1}{R} - (C_+^R)' \right) \psi_\xi + \frac{\p_\theta \psi_{\theta \, (m=0)}}{R^2} \non \\
& - \frac{1}{2} \left( F \, \psi + \lambda \, \psi^3 \right) \, , \non \\
\p_T \psi_{\underline{\xi}} = &\ - (C_+^R)' \, \psi_{\ul \xi} + \frac{\psi_\xi}{R} - \frac{1}{2} \left( F \, \psi + \lambda \, \psi^3 \right) + \frac{\p_\theta \psi_{\theta \, (m=0)}}{R^2} \non \\
& - \zeta \left( \p_R \psi - \psi_\xi + \psi_{\ul \xi} \right) \, , \non \\
\p_T \psi_\theta = &\ \p_\theta \psi_\xi + \zeta \, (\p_\theta \psi -  \psi_\theta) \, , \non \\
\p_T \psi_\phi = &\ 0 \, ,
\end{align}
on the~$z$-axis. Notice that we deliberately did not use the subscript~$(m=0)$ in most of the terms in~\eqref{eq:NLWE_FOR_Constraint_damping_Horizon_z-axis} and~\eqref{eq:NLWE_Characteristic_FOR_Constraint_damping_Horizon_z-axis}, as all the~$m \neq 0$ components anyway vanish in those terms on the~$z$-axis.

\subsection{Introducing Hyperboloidal Coordinates}\label{sec:NLWE_Hyp_Slices}

We now introduce the hyperboloidal coordinates~\eqref{eq:Hyp_Coords} with the height function satisfying~\eqref{eq:Height_prime} using the dual foliation formalism described in~\cite{Hil15, HilHarBug16}, which has been applied in several works~\cite{GasGauHil20, GauVanHil21, PetGauRai23, PetGauVan24, PetHil25, GauRedKum26, Gau26}. These coordinates coincide with standard Cauchy coordinates~$(t,r) = (T,R)$ for~$0 \leq R \leq R_h$, ensuring that the governing equations remain unchanged in this region. For~$R \geq R_h$, the time and radial derivatives transform as
\begin{align}
\p_T = \p_t \, , \quad \textrm{and} \quad \p_R = - \frac{(R'-1) \, \p_t}{C_+^R \, R'} + \frac{\p_r}{R'} \, .
\end{align}
Taking the additional transformations
\begin{align}
C_\pm^R (R) = C_\pm^R(r) \, , \quad \textrm{and,} \quad \p_R \, C_\pm^R(R) = \frac{\p_r \, C_\pm^R(r)}{R'} \, , 
\end{align}
gives the following~FOR systems
\begin{align}\label{eq:hyp_NLWE_FOR_null}
\p_t \psi = &\ - \frac{C_-^R \, \psi_\xi - C_+^R \, \psi_{\ul \xi}}{C_+^R - C_-^R} \, , \non \\
\p_t \psi_\xi = &\ \frac{C_+^R}{(C_+^R - C_-^R) R' + C_-^R} \bigg[ - C_-^R \, \p_r \psi_\xi - \frac{R'}{R} (C_-^R \, \psi_\xi \non \\
& + C_+^R \, \psi_{\ul \xi}) - \frac{\left( C_+^R \, (C_-^R)' - C_-^R \, (C_+^R)' \right) \, \psi_\xi}{C_+^R - C_-^R} \non \\
& + \frac{(C_+^R - C_-^R) R'}{2 R^2} \bigg( \frac{1}{\sin \theta} \p_\theta \left( \sin\theta \: \psi_\theta \right) \non \\ 
& + \frac{1}{\sin^2 \theta} \, \p_\phi \psi_\phi \bigg) - \frac{1}{2} \left( C_+^R - C_-^R \right) R' \, (F \, \psi \non \\
& + \lambda \, \psi^3 ) + \zeta \, C_+^R \bigg( \p_r \psi - \frac{((C_+^R - C_-^R)R' + C_-^R) \,\psi_\xi}{C_+^R \, (C_+^R - C_-^R)} \non \\
& + \frac{\psi_{\ul \xi}}{C_+^R - C_-^R} \bigg) \bigg] \, , \non \\
\p_t \psi_{\underline{\xi}} = &\ - C_+^R \, \p_r \psi_{\ul \xi} - \frac{\left( C_+^R \, (C_-^R)' - C_-^R \, (C_+^R)' \right) \, \psi_{\ul \xi}}{C_+^R - C_-^R} \non \\
& - \frac{R'}{R} (C_-^R \, \psi_\xi + C_+^R \, \psi_{\ul \xi}) - \frac{1}{2} \left( C_+^R - C_-^R \right) R' \, ( F \, \psi \non \\
& + \lambda \, \psi^3 ) + \frac{(C_+^R - C_-^R) R'}{2 R^2} \bigg( \frac{1}{\sin \theta} \p_\theta \left( \sin\theta \: \psi_\theta \right) \non \\ 
& + \frac{1}{\sin^2 \theta} \, \p_\phi \psi_\phi \bigg) + \zeta \, C_-^R \bigg( \p_r \psi + \frac{\psi_{\ul \xi}}{C_+^R - C_-^R} \non \\ 
& - \frac{((C_+^R - C_-^R)R' + C_-^R) \,\psi_\xi}{C_+^R \, (C_+^R - C_-^R)} \bigg) \, , \non \\
\p_t \psi_\theta = &\ - \frac{C_-^R \, \p_\theta \psi_\xi - C_+^R \, \p_\theta \psi_{\ul \xi}}{C_+^R - C_-^R} + \zeta \, (\p_\theta \psi -  \psi_\theta) \, , \non \\
\p_t \psi_\phi = &\ - \frac{C_-^R \, \p_\phi \psi_\xi - C_+^R \, \p_\phi \psi_{\ul \xi}}{C_+^R - C_-^R} + \zeta \, (\p_\phi \psi -  \psi_\phi) \, .
\end{align}
The equations on the~$z$-axis can be derived similarly, and the equations at the horizon, or at the origin, remain the same as before.

\subsection{Regularisation at~$\mathscr{I}^+$}\label{sec:Reg_at_scri}

As pointed out before eq.~\eqref{eq:Hprime_Compact},~$R' \sim 2 \, R^n/ (n-1)$ for large~$R$, with~$1 < n \leq 2$. This behaviour makes several terms in eq.~\eqref{eq:hyp_NLWE_FOR_null} to appear singular at~$\mathscr{I}^+$. However, these terms are only formally singular as the respective fields decay appropriately towards~$\mathscr{I}^+$, resulting in the overall expressions~$O(1)$ throughout. We, therefore, rescale all these variables accordingly to ensure that the overall equations remain regular everywhere. Specifically, we define the following rescaled variables
\begin{align}\label{eq:Rescaled_FOR_null_comps}
& \tilde{\psi} \equiv \chi \, \psi \, , \quad \tilde{\psi}_\xi \equiv \chi_\xi \, \psi_\xi \, , \quad \tilde{\psi}_{\ul \xi} \equiv \chi_{\ul \xi} \, \psi_{\ul \xi} \, , \non \\
& \tilde{\psi}_\theta \equiv \chi \, \psi_\theta \, , \quad \tilde{\psi}_\phi \equiv \chi \, \psi_\phi \, , \non \\
\textrm{with} \quad & \chi_\xi = \chi^2 \quad \textrm{and} \quad \chi_{\ul \xi} = \chi \quad \textrm{for} \quad r > 0 \, ,
\end{align}
where~$\chi \sim R$ for large~$R$ and approaches~$1$ at shorter distances.
Like before~\cite{GauRedKum26, Gau26}, we define the following parity conditions for the rescaling factors
\begin{align}\label{eq:Parity_Chi}
\chi(-r) = \chi(r) \, , \, \chi_\xi(-r) = \chi_{\ul \xi} (r) \, , \, \chi_{\ul \xi}(-r) = \chi_\xi (r) \, ,
\end{align}
to keep the parity conditions of the rescaled variables the same as the unrescaled variables. The choice of~$\chi$ that we will adopt in this paper is
\begin{align}\label{eq:Chi_natural}
\chi = \left\lbrace
\begin{array}{cc}
1 & \textrm{for} \quad 1 \leq r \leq r_h \\
\Omega^{\frac{1}{1-n}} & \textrm{for} \quad r_h \leq r \leq r_\mathscr{I} \, ,
\end{array} \right.
\end{align}
for~$\Omega$ given in~\eqref{eq:Omega}. This gives the following system of equations
\begin{align}\label{eq:hyp_NLWE_rescaled_FOR_null}
\p_t \tilde{\psi} = &\ - \frac{1}{C_+^R - C_-^R} \left( C_-^R \, \frac{\tilde{\psi}_\xi}{\chi} - C_+^R \, \tilde{\psi}_{\ul \xi} \right) \, , \non \\
\p_t \tilde{\psi}_\xi = &\ \frac{\chi \, C_+^R}{(C_+^R - C_-^R) R' + C_-^R} \bigg[ - \frac{C_-^R}{\chi} \, \p_r \tilde{\psi}_\xi - \frac{R'}{R} \bigg( C_-^R \, \frac{\tilde{\psi}_\xi}{\chi} \non \\
& \hspace*{-2.0em} + C_+^R \, \tilde{\psi}_{\ul \xi} \bigg) + \frac{\tilde{\psi}_\xi}{\chi} \bigg( \frac{2 \, C_-^R \, \chi'}{\chi} - \frac{ C_+^R \, (C_-^R)' - C_-^R \, (C_+^R)'}{C_+^R - C_-^R} \bigg) \non \\
& \hspace*{-1.0em} + \frac{(C_+^R - C_-^R) R'}{2 R^2} \bigg( \frac{1}{\sin \theta} \p_\theta \left( \sin\theta \: \tilde{\psi}_\theta \right) + \frac{1}{\sin^2 \theta} \, \p_\phi \tilde{\psi}_\phi \bigg) \non \\ 
& - \frac{1}{2} \left( C_+^R - C_-^R \right) R' \left( F \, \tilde{\psi} + \frac{\lambda}{\chi^2} \, \tilde{\psi}^3 \right) + \zeta \, C_+^R \bigg( \p_r \tilde{\psi} \non \\
& \hspace*{-1.0em} - \frac{\chi' \, \tilde{\psi}}{\chi} - \frac{((C_+^R - C_-^R)R' + C_-^R)}{C_+^R \, (C_+^R - C_-^R)} \frac{\tilde{\psi}_\xi}{\chi} + \frac{\tilde{\psi}_{\ul \xi}}{C_+^R - C_-^R} \bigg) \bigg] \, , \non \\
\p_t \tilde{\psi}_{\underline{\xi}} = &\ - C_+^R \, \p_r \tilde{\psi}_{\ul \xi} - \frac{R'}{R} \bigg( C_-^R \, \frac{\tilde{\psi}_\xi}{\chi} + C_+^R \, \tilde{\psi}_{\ul \xi} \bigg) + \tilde{\psi}_{\ul \xi} \, \bigg( \frac{C_+^R \, \chi'}{\chi} \non \\
& \hspace*{-2.0em} - \frac{\left( C_+^R \, (C_-^R)' - C_-^R \, (C_+^R)' \right)}{C_+^R - C_-^R} \bigg) - \frac{1}{2} \left( C_+^R - C_-^R \right) R' \bigg( F \, \tilde{\psi} \non \\
& + \frac{\lambda}{\chi^2} \, \tilde{\psi}^3 \bigg) + \frac{(C_+^R - C_-^R) R'}{2 R^2} \bigg( \frac{1}{\sin \theta} \p_\theta \left( \sin\theta \: \tilde{\psi}_\theta \right) \non \\ 
& \hspace*{-1.0em} + \frac{1}{\sin^2 \theta} \, \p_\phi \tilde{\psi}_\phi \bigg) + \zeta \, C_-^R \bigg( \p_r \tilde{\psi} - \frac{\chi' \, \tilde{\psi}}{\chi} + \frac{\tilde{\psi}_{\ul \xi}}{C_+^R - C_-^R} \non \\
& - \frac{((C_+^R - C_-^R)R' + C_-^R)}{C_+^R \, (C_+^R - C_-^R)} \frac{\tilde{\psi}_\xi}{\chi} \bigg) \, , \non \\
\p_t \tilde{\psi}_\theta = &\ - \frac{1}{C_+^R - C_-^R} \left( C_-^R \, \frac{\p_\theta \tilde{\psi}_\xi}{\chi} - C_+^R \, \p_\theta \tilde{\psi}_{\ul \xi} \right) \non \\
& + \zeta \, (\p_\theta \tilde{\psi} - \tilde{\psi}_\theta) \, , \non \\
\p_t \tilde{\psi}_\phi = &\ - \frac{1}{C_+^R - C_-^R} \left( C_-^R \, \frac{\p_\phi \tilde{\psi}_\xi}{\chi} - C_+^R \, \p_\phi \tilde{\psi}_{\ul \xi} \right) \non \\
& + \zeta \, (\p_\phi \tilde{\psi} -  \tilde{\psi}_\phi) \, .
\end{align}
With the asymptotic conditions~\eqref{eq:Asymptotic_flat}, this system remains regular at $\mathscr{I}^+$ whenever~$\zeta \sim 1/R$,~$F \sim 1/R^2$ and~$\lambda = O(1)$ for large~$R$, which, for~$n = 2$, leads to the limit
\begin{align}\label{eq:hyp_NLWE_rescaled_FOR_null_scri}
\p_t \tilde{\psi} = &\ \frac{\tilde{\psi}_{\ul \xi}}{2} \, , \non \\
\p_t \tilde{\psi}_\xi = &\ - \frac{\tilde{\psi}_{\ul \xi}}{2} - \frac{\chi \, F \, \tilde{\psi}}{2} \, , \non \\
\p_t \tilde{\psi}_{\underline{\xi}} = &\ - \p_r \tilde{\psi}_{\ul \xi} + 2 \bigg( \frac{1}{\sin \theta} \p_\theta \left( \sin\theta \: \tilde{\psi}_\theta \right) + \frac{1}{\sin^2 \theta} \, \p_\phi \tilde{\psi}_\phi \bigg) \non \\ 
& + 2 \, \tilde{\psi}_\xi - R' F \, \tilde{\psi} - 2 \, \lambda \, \tilde{\psi}^3 + 2 \,\tilde{\zeta} \left( \tilde{\psi}_\xi + \tilde{\psi} \right) \, , \non \\
\p_t \tilde{\psi}_\theta = &\ \frac{\p_\theta \tilde{\psi}_{\ul \xi}}{2} \, , \non \\
\p_t \tilde{\psi}_\phi = &\ \frac{\p_\phi \tilde{\psi}_{\ul \xi}}{2} \, ,
\end{align}
where~$\tilde{\zeta} = \chi \, \zeta$. We will take~$\tilde{\zeta} = 0$ or~$1$ for all our purposes. For~$F$ falling-off like~$1/R$ or slower for large~$R$, this system is singular at~$\mathscr{I}^+$, as explained previously~\cite{GauRedKum26, Gau26}.

\subsection{Conserved energy on Cauchy and hyperboloidal slices}
\label{sec:Cons_Energy_hyp_slices}

The only missing piece to derive the~IBP scheme presented in sec.~\ref{sec:IBP_scheme} is the conserved current~$\mathcal{J}^a$ associated with our system. This current can be derived from the Lagrangian density
\begin{align}\label{eq:Lagrangian}
\mathcal{L} = - \frac{1}{2} \left( \p_\mu \psi \, \p^\mu \psi + F \, \psi^2 \right) - \frac{\lambda}{4} \psi^4 \, ,
\end{align}
which gives the wave equation~\eqref{eq:Wave_Eq} from the Euler-Lagrange equation
\begin{align}\label{eq:EL_eq}
\frac{1}{\sqrt{-g}} \p_\mu \left( \sqrt{-g} \frac{\p \mathcal{L}}{\p (\p_\mu \psi)} \right) - \frac{\p \mathcal{L}}{\p \psi} = 0 \, ,
\end{align}
and the following stress-energy tensor
\begin{align}\label{eq:Stress_Energy}
\hspace*{-0.8em} T_{\mu\nu} & \equiv - \left( \frac{\p \mathcal{L}}{\p (\p^\mu \psi)} \p_\nu \psi - g_{\mu\nu} \mathcal{L} \right) \non \\
& = \p_\mu \psi \, \p_\nu \psi - \frac{1}{2} g_{\mu\nu} \bigg( \p^\alpha \psi \, \p_\alpha \psi + F \, \psi^2 + \frac{\lambda}{2} \psi^4 \bigg) \, .
\end{align}
Contracting it with a vector field~$K^\mu$, taking total divergence of the resulting vector, and then substituting the wave equation~\eqref{eq:Wave_Eq} gives
\begin{align}\label{eq:Total_Div}
\hspace*{-2.0em} \nabla^\mu (T_{\mu\nu} \, K^\nu) = &\ \left( \nabla^\mu T_{\mu\nu} \right) K^\nu + T_{\mu\nu} (\nabla^\mu K^\nu) \non \\
= &\ - \frac{1}{2} K^\nu \left( \left( \nabla_\nu F \right) \psi^2 + \frac{1}{2} \left( \nabla_\nu \lambda \right) \psi^4 \right) \non \\
& + T_{\mu\nu} \nabla^\mu K^\nu \, .
\end{align}
Since~$F$ and~$\lambda$ are functions that depend solely on spatial coordinates, the first two terms on the right side vanish whenever~$K^\mu$ is timelike and takes the form~$K^\mu = (K^T, 0, 0, 0)$. Additionally,~$T_{\mu\nu}$ is a symmetric~$(^0_2)$ tensor, so the last term on the right vanishes whenever~$K^\mu$ is a Killing vector,
\begin{align}
\nabla_\mu K_\nu + \nabla_\nu K_\mu = 0 \, .
\end{align}
Both of these conditions are satisfied when when~$K^\mu$ is the timelike Killing vector~$K^\mu = (\p_T)^\mu = (1, 0, 0, 0)$ associated with the metric~\eqref{eq:Metric_Sph_Symm_Stat}. This gives the conserved current~$\mathcal{J}^\mu \equiv T^\mu{}_\nu \, K^\nu$, satisfying~$\nabla_\mu \mathcal{J}^\mu = 0$.

In the coordinate basis~\eqref{eq:Std_Sph_Pol_Coords}, this conserved current can now be expressed as
\begin{align}\label{eq:4-current_Cauchy}
\mathcal{J}^{\mu'} = &\ \left\{ \mathcal{J}^T, \mathcal{J}^{i'} \right\} \non \\
= &\ \left\{ - \frac{1}{2} \, F \, \psi^2 - \frac{1}{4} \, \lambda \, \psi^4 - \frac{\psi_T^2 - C_+^R \, C_-^R \, \psi_T \, \psi_R}{C_+^R - C_-^R} \right. \non \\
& \hspace*{-2.0em} - \frac{\psi_\theta^2 + \csc\theta \; \psi_\phi^2}{2R^2} \, , - \frac{(C_+^R + C_-^R) \, \psi_T^2 - 2 \, C_+^R \, C_-^R \, \psi_T \, \psi_R}{C_+^R - C_-^R} \, , \non \\
& \left. \frac{\psi_T \, \psi_\theta}{R^2} \, , \frac{\psi_T \, \psi_\phi}{R^2 \, \sin^2 \theta} \right\} \non \\
= &\ \left\{ - \frac{1}{2} \, F \, \psi^2 - \frac{1}{4} \, \lambda \, \psi^4 + \frac{C_-^R \, \psi_\xi^2 - C_+^R \, \psi_{\ul \xi}^2}{(C_+^R - C_-^R)^2} \right. \non \\
& - \frac{\psi_\theta^2 + \csc\theta \; \psi_\phi^2}{2R^2} \, , \frac{(C_-^R)^2 \, \psi_\xi^2 - (C_+^R)^2  \, \psi_{\ul \xi}^2}{(C_+^R - C_-^R)^2} \, , \non \\
& \left. \frac{\psi_\theta \, (C_+^R \, \psi_{\ul \xi} - C_-^R \, \psi_\xi)}{R^2 \, (C_+^R - C_-^R)} \, , \frac{\psi_\phi \, (C_+^R \, \psi_{\ul \xi} - C_-^R \, \psi_\xi)}{R^2 \, \sin^2 \theta \, (C_+^R - C_-^R)} \right\} \, ,
\end{align}
which gives the following Hamiltonian density
\begin{align}\label{eq:Ham_Cauchy}
\mathcal{H}_N = &\ A \, \Bigg( \frac{1}{2} \, F \, \psi^2 + \frac{1}{4} \, \lambda \, \psi^4 + \frac{\psi_T^2 - C_+^R \, C_-^R \, \psi_R^2}{C_+^R - C_-^R} \non \\
& + \frac{\psi_\theta^2 + \csc^2\theta \: \psi_\phi^2}{2 \, R^2} \Bigg) \, , \non \\
= &\ A \, \Bigg( \frac{1}{2} \, F \, \psi^2 + \frac{1}{4} \, \lambda \, \psi^4 + \frac{C_+^R \, \psi_{\ul \xi}^2 - C_-^R \, \psi_\xi^2}{(C_+^R - C_-^R)^2} \non \\
& + \frac{\psi_\theta^2 + \csc^2\theta \: \psi_\phi^2}{2 \, R^2} \Bigg) \, ,
\end{align}
The subscript~$N$ denotes that it is defined on the slices with the unit normal~$N$ as given in eq.~\eqref{eq:Gauge_Cauchy}. Using~\eqref{eq:Edot}, one can now show that the time rate of change of total energy on these slices is
\begin{align}\label{eq:Ham-dot_Cauchy}
\int_{\Sigma_T} \frac{\p (\sqrt{\gamma^{(N)}} \, \mathcal{H}_N)}{\p T} \, d^3 X = & \int_{\Sigma_T} \frac{1}{A} D_{i'} \left( A \, \mathcal{J}^{i'} \right) A \sqrt{\gamma^{(N)}} \, d^3 X \non \\
& \hspace*{-4.0em} = \left( \int_{T, R_o} - \int_{T, R_h} \right) \left( A \, \mathcal{J}^{i'} \right) \, dS_{i'} \non \\
& \hspace*{-4.0em} = \left( \int_{T, R_o} - \int_{T, R_h} \right) \mathcal{J}^R R^2 \sin\theta \, d\theta \, d\phi \, ,
\end{align}
where we take the inner and outer boundaries to be the spheres with radii~$R_h$ and~$R_o$, respectively. This gives $dS_{i'} = S_{i'} \, \sqrt{q^{(N,S)}} = S_{i'} \, R^2 \sin\theta$. Here~$S_{i'}$ are the unit normals defined in~\eqref{eq:2+1+1_Cauchy}. For fixed boundaries, we have $dR_e/dT = dR_o/dT = 0$, and~\eqref{eq:Edot_Surface} gives
\begin{align}\label{eq:Edot_Bound_Cauchy}
\dot{E}_N(T) = & - \left( \int_{T, R_o} - \int_{T, R_h} \right) \big( (C_+^R + C_-^R) \psi_T \non \\
& + 2 \, C_+^R \, C_-^R \, \psi_R \big) \frac{\psi_T \, R^2 \sin\theta \, d\theta \, d\phi}{C_+^R - C_-^R} \non \\
= & \left( \int_{T, R_o} - \int_{T, R_h} \right) \frac{(C_-^R)^2 \, \psi_\xi^2 - (C_+^R)^2 \, \psi_{\ul \xi}^2}{(C_+^R - C_-^R)^2} \non \\
& R^2 \sin\theta \, d\theta \, d\phi \, .
\end{align}

We define similar quantities on hyperboloidal slices in terms of the rescaled characteristic~FOR variables, which are given as follows:
\begin{align}
\mathcal{J}^\mu = &\ \left\{ \mathcal{J}^t, \mathcal{J}^i \right\} \non \\
= &\ \left\{ - \frac{ F \, \tilde{\psi}^2}{2 \, \chi^2} - \frac{ \lambda \, \tilde{\psi}^4}{2 \, \chi^4} + \frac{1}{(C_+^R - C_-^R)^2 \, R' \, \chi^2} \Bigg( - C_+^R \, \tilde{\psi}_{\ul \xi}^2 \right. \non \\
& \left. + \frac{C_-^R \, ((C_+^R - C_-^R) R' + C_-^R) \, \tilde{\psi}_\xi^2}{C_+^R \, \chi^2} \right) - \frac{\tilde{\psi}_\theta^2 + \csc\theta \; \tilde{\psi}_\phi^2}{2 \, R^2 \, \chi^2} \, , \non \\
& \frac{1}{(C_+^R - C_-^R)^2 \, R' \, \chi^2} \left( \frac{(C_-^R)^2 \, \tilde{\psi}_\xi^2}{\chi^2} - (C_+^R)^2 \, \tilde{\psi}_{\ul \xi}^2 \right) \, , \non \\
& \frac{\tilde{\psi}_\theta}{R^2 \, (C_+^R - C_-^R) \, \chi^2} \left( C_+^R \, \tilde{\psi}_{\ul \xi} - \frac{C_-^R \, \tilde{\psi}_\xi}{\chi} \right) \, , \non \\
& \left. \frac{\tilde{\psi}_\phi}{R^2 \, \sin^2 \theta \, (C_+^R - C_-^R) \, \chi^2} \left( C_+^R \, \tilde{\psi}_{\ul \xi} - \frac{C_-^R \, \tilde{\psi}_\xi}{\chi} \right) \right\rbrace \, ,
\end{align}
and
\begin{align}\label{eq:Ham_hyp}
\mathcal{H}_n = &\ \frac{\alpha}{\chi^2} \, \Bigg( \frac{F \, \tilde{\psi}^2}{2} + \frac{\lambda \, \tilde{\psi}^4}{4 \, \chi^2} - \frac{C_-^R \, \tilde{\psi}_\xi^2 \, ((C_+^R - C_-^R) R' + C_-^R)}{C_+^R \, (C_+^R - C_-^R)^2 \, R' \, \chi^2} \non \\
& + \frac{C_+^R \, \tilde{\psi}_{\ul \xi}^2}{(C_+^R - C_-^R)^2 \, R'} + \frac{\tilde{\psi}_\theta^2 + \csc^2\theta \: \tilde{\psi}_\phi^2}{2 \, R^2} \Bigg) \, .
\end{align}
In this case,~$dS_i = s_i \sqrt{q^{(n,s)}} = s_i \, R^2 \sin\theta$, which gives
\begin{align}\label{eq:Edot_Bound_hyp}
\int_{\Sigma_t} & \frac{\p (\sqrt{\gamma^{(n)}} \, \mathcal{H}_n)}{\p t} \, d^3 x = \left( \int_{r_\mathscr{I}} - \int_{r_h} \right) \mathcal{J}^r R^2 R' \sin\theta \, d\theta \, d\phi \non \\
= & \left( \int_{\mathbb{S}^2, r_\mathscr{I}} - \int_{\mathbb{S}^2, r = r_h} \right) \frac{1}{(C_+^R - C_-^R)^2} \Bigg( \frac{(C_-^R)^2 \, \tilde{\psi}_\xi^2}{\chi^2} \non \\
& - (C_+^R)^2 \, \tilde{\psi}_{\ul \xi}^2 \Bigg) \frac{R^2}{\chi^2} \sin\theta \, d\theta \, d\phi \, .
\end{align}
It is interesting to note that the quantity~$\varepsilon$ in~\cite{GauVanHil21, GauRedKum26, Gau26} was actually $\mathcal{H}_n \sqrt{\gamma^{(n)}}$ in the flat case,~$C_\pm^R = \pm 1$ identically.

Taking the inner and outer boundaries to be outgoing and incoming null hypersurfaces, respectively, gives $dr_e/dt = c_+^r = C_+^R$ and~$dr_o/dt = c_-^r$, as specified in~\eqref{eq:Height_prime}. From eq.~\eqref{eq:Edot_Surface}, we find that
\begin{align}
\dot{E}_n(t) = & \int_{\mathbb{S}^2, r = r_o} \frac{C_+^R \, C_-^R \, R^2 \, R' \, \sin\theta}{2 \, ((C_+^R - C_-^R) R' + C_-^R) \, \chi^2} \Bigg( F \, \tilde{\psi}^2 + \frac{\lambda \, \tilde{\psi}^4}{2 \, \chi^2} \non \\
& - \frac{2 \, C_+^R \, \tilde{\psi}_{\ul \xi}^2}{C_-^R \, (C_+^R - C_-^R)} + \frac{\tilde{\psi}_\theta^2 + \csc^2\theta \, \tilde{\psi}_\phi^2}{R^2} \Bigg) \, d\theta \, d\phi \non \\
& - \int_{\mathbb{S}^2, r = r_e} \frac{R^2 \, R' \, \sin\theta}{2 \, \chi^2} \Bigg( C_+^R \, F \, \tilde{\psi}^2 + \frac{C_+^R \, \lambda \, \tilde{\psi}^4}{2 \, \chi^2} \non \\
& - \frac{2 \, C_-^R \, \tilde{\psi}_\xi^2}{(C_+^R - C_-^R) \, \chi^2} + \frac{C_+^R \, (\tilde{\psi}_\theta^2 + \csc^2\theta \, \tilde{\psi}_\phi^2)}{R^2} \Bigg) \, d\theta \, d\phi \non \\
\leq &\ 0 \, .
\end{align}
Setting~$r_o = r_\mathscr{I}$, where~$R \rightarrow \infty$,~$C_\pm^R \rightarrow \pm 1$,~$R^2/\chi^2 \rightarrow 1$, and $R'/(2R'-1) \rightarrow 1/2$, and~$r_e = r_h = R_h$, where~$C_+^R \rightarrow 0$, $C_-^R \rightarrow -1$, $R' = \chi = 1$, we get
\begin{align}\label{eq:Flux_horizon_scri}
\dot{E}_n(t) = & - \frac{1}{4} \int_{\mathbb{S}^2, r = r_\mathscr{I}} \left( F \, \tilde{\psi}^2 + \tilde{\psi}_{\ul \xi}^2 \right) \sin\theta \, d\theta \, d\phi \non \\
& - \int_{\mathbb{S}^2, r = r_h} \tilde{\psi}_\xi^2 \, R_h^2 \sin\theta \; d\theta \, d\phi \non \\
\leq &\ 0 \, .
\end{align}
The second term vanishes in the absence of the inner boundary, yielding an expression analogous to the one presented in~\cite{GauVanHil21, GauRedKum26, Gau26}.

\subsection{Regularized Covariant Divergence Operators}\label{sec:Reg_Cov_Div}

The spatial covariant divergence operators appearing in~\eqref{eq:Continuity_Equation} and~\eqref{eq:Partial_E} are
\begin{align}\label{eq:Tilded_Operators}
& \tilde{\p}_i f = \frac{1}{\sqrt{-g}} \p_i ( \sqrt{-g} f) \ , \non \\
\textrm{or,} \quad & \tilde{\p}_R f = \frac{1}{R^2} \p_R (R^2 f) = \p_R f + \frac{2}{R} f \, , \non \\
& \tilde{\p}_\theta f = \frac{1}{\sin\theta} \p_\theta ((\sin\theta) \, f) = \p_\theta f + \cot\theta \; f \, , \non \\
& \tilde{\p}_\phi f = \p_\phi f \, .
\end{align}
Introducing these operators in eq.~\eqref{eq:NLWE_FOR_Constraint_damping}, by simply substituting for~$1/R$ and~$\cot\theta$, and applying them only on the dynamical variables~$\psi_{\alpha'}$ gives the form which does not lead to an~SBP scheme. However, the covariant form
\begin{align}
\frac{1}{\sqrt{-g}} \p_a (\sqrt{-g} \, \psi^a) - F \, \psi - \lambda \, \psi^3 = 0
\end{align}
suggests that these operators should  instead act on the components of the dual vector~$\psi^{\mu'} = (\psi^T, \psi^R, \psi^\theta, \psi^\phi)$ given in \eqref{eq:FORu_TR_comps_TR_vars}, which modifies~\eqref{eq:NLWE_FOR_Constraint_damping} to
\begin{align}\label{eq:NLWE_FOR_Tilded_Constraint_damping}
\p_T \psi = &\ \psi_T \, , \non \\
\p_T \psi_T = &\ - (C_+^R - C_-^R) \bigg( \tilde{\p}_R \left( \frac{C_+^R \, C_-^R \, \psi_R}{C_+^R - C_-^R} \right) + \frac{1}{2} \left( F \, \psi + \lambda \, \psi^3 \right) \non \\
& + \frac{1}{2} \tilde{\p}_R \left( \frac{(C_+^R + C_-^R) \, \psi_T}{C_+^R - C_-^R} \right) - \frac{\tilde{\p}_\theta \psi_\theta + \csc^2 \theta \; \tilde{\p}_\phi \psi_\phi}{2 R^2} \bigg) \non \\
& - \frac{\left( C_+^R + C_-^R \right)}{2} \, \p_R \psi_T \, , \non \\
\p_T \psi_R = &\ \p_R \psi_T + \zeta \, (\p_R \psi - \psi_R) \, , \non \\
\p_T \psi_\theta = &\ \p_\theta \psi_T + \zeta \, (\p_\theta \psi -  \psi_\theta) \, , \non \\
\p_T \psi_\phi = &\ \p_\phi \psi_T + \zeta \, (\p_\phi \psi -  \psi_\phi) \, .
\end{align}
Clearly, equations in this form look more succinct than the one given in~\eqref{eq:NLWE_FOR_Constraint_damping}. These are the exact equations which yield a discrete version that aligns with the underlying SBP scheme. When expressed in terms of the characteristic variables, these equations now appear as 
\begin{align}\label{eq:NLWE_Characteristic_FOR_Tilded_Constraint_damping}
\p_T \psi = &\ - \frac{C_-^R \, \psi_\xi - C_+^R \, \psi_{\ul \xi}}{C_+^R - C_-^R} \, , \non \\
\p_T \psi_\xi = &\ - \frac{C_+^R - C_-^R}{2} \bigg( (\p_R + \tilde{\p}_R) \left( \frac{C_-^R \, \psi_\xi}{C_+^R - C_-^R} \right) \non \\
& \hspace*{-1.0em} - (\p_R - \tilde{\p}_R) \left( \frac{C_+^R \, \psi_{\ul \xi}}{C_+^R - C_-^R} \right) - \frac{\tilde{\p}_\theta \psi_\theta + \csc^2 \theta \; \tilde{\p}_\phi \psi_\phi}{R^2} \non \\
& + F \, \psi + \lambda \, \psi^3 \bigg) + \zeta \, C_+^R \left( \p_R \psi - \frac{\psi_\xi - \psi_{\ul \xi}}{C_+^R - C_-^R} \right) \, , \non \\
\p_T \psi_{\underline{\xi}} = &\ \frac{C_+^R - C_-^R}{2} \bigg( (\p_R - \tilde{\p}_R) \left( \frac{C_-^R \, \psi_\xi}{C_+^R - C_-^R} \right) - F \, \psi - \lambda \, \psi^3 \non \\
& \hspace*{-1.0em} - (\p_R + \tilde{\p}_R) \left( \frac{C_+^R \, \psi_{\ul \xi}}{C_+^R - C_-^R} \right) + \frac{\tilde{\p}_\theta \psi_\theta + \csc^2 \theta \; \tilde{\p}_\phi \psi_\phi}{R^2} \bigg) \non \\
& + \zeta \, C_-^R \left( \p_R \psi - \frac{\psi_\xi - \psi_{\ul \xi}}{C_+^R - C_-^R} \right) \, , \non \\
\p_T \psi_\theta = &\ - \frac{C_-^R \, \p_\theta \psi_\xi - C_+^R \, \p_\theta \psi_{\ul \xi}}{C_+^R - C_-^R} + \zeta \, (\p_\theta \psi -  \psi_\theta) \, , \non \\
\p_T \psi_\phi = &\ - \frac{C_-^R \, \p_\phi \psi_\xi - C_+^R \, \p_\phi \psi_{\ul \xi}}{C_+^R - C_-^R} + \zeta \, (\p_\phi \psi -  \psi_\phi) \, ,
\end{align}
which are again much tidier than those given in~\eqref{eq:NLWE_Characteristic_FOR_Constraint_damping}, and lead to the underlying~SBP scheme.

To derive similar expressions for the rescaled characteristic variables on hyperboloidal slices, we define the regularized covariant radial divergence operator as
\begin{align}\label{eq:Regular_Tilded_Operator}
& \tilde{\p}_r f \equiv \frac{\chi^2}{R^2} \p_r \left( \frac{R^2}{\chi^2} f \right) = \p_r f + 2 \left( \frac{R'}{R} - \frac{\chi'}{\chi} \right) f \, ,
\end{align}
which reduces to a simplified form
\begin{align}\label{eq:Regular_Tilded_Operator_simple}
& \tilde{\p}_r f \equiv \frac{1}{r^2} \p_r \left( r^2 f \right) = \p_r f + \frac{2}{r} \, f \, ,
\end{align}
whenever the rescaling factor~\eqref{eq:Chi_natural} is used. This modifies \eqref{eq:hyp_NLWE_rescaled_FOR_null} to the following form
\begin{align}\label{eq:hyp_NLWE_rescaled_FOR_null_Tilded}
\p_t \tilde{\psi} = &\ - \frac{1}{C_+^R - C_-^R} \left( C_-^R \, \frac{\tilde{\psi}_\xi}{\chi} - C_+^R \, \tilde{\psi}_{\ul \xi} \right) \, , \non  \\
\p_t \tilde{\psi}_\xi = &\ \frac{\chi \, C_+^R \, (C_+^R - C_-^R)}{(C_+^R - C_-^R) R' + C_-^R} \bigg[ \left( \frac{\p_r - \tilde{\p}_r}{2} \right) \left( \frac{C_+^R \, \tilde{\psi}_{\ul \xi}}{C_+^R - C_-^R} \right) \non \\
& - \left( \frac{\p_r + \tilde{\p}_r}{2} \right) \left( \frac{C_-^R \, \tilde{\psi}_\xi}{\chi (C_+^R - C_-^R)} \right) - \frac{\chi' \, C_+^R \, \tilde{\psi}_{\ul \xi}}{\chi \, (C_+^R - C_-^R)} \non \\
& + \frac{R' \, ( \tilde{\p}_\theta \tilde{\psi}_\theta + \csc^2 \theta \; \tilde{\p}_\phi \tilde{\psi}_\phi )}{2 R^2} - \frac{1}{2} \, R' \left( F \, \tilde{\psi} + \frac{\lambda}{\chi^2} \tilde{\psi}^3 \right) \non \\
& + \frac{C_+^R \, \zeta}{C_+^R - C_-^R} \bigg( \p_r \tilde{\psi} - \frac{\chi'}{\chi} \tilde{\psi} + \frac{\tilde{\psi}_{\ul \xi}}{C_+^R - C_-^R} \non \\
& - \frac{((C_+^R - C_-^R) R' + C_-^R) \, \tilde{\psi}_\xi}{\chi \, C_+^R \, (C_+^R - C_-^R)} \bigg) \bigg] \, , \non \\
\p_t \tilde{\psi}_{\underline{\xi}} = &\ (C_+^R - C_-^R) \bigg[ \left( \frac{\p_r - \tilde{\p}_r}{2} \right) \left( \frac{C_-^R \, \tilde{\psi}_\xi}{\chi (C_+^R - C_-^R)} \right) \non \\
& - \left( \frac{\p_r + \tilde{\p}_r}{2} \right) \left( \frac{C_+^R \, \tilde{\psi}_{\ul \xi}}{C_+^R - C_-^R} \right) - \frac{\chi' \, C_-^R \, \tilde{\psi}_\xi}{\chi^2 \, (C_+^R - C_-^R)} \non \\
& + \frac{R' \, ( \tilde{\p}_\theta \tilde{\psi}_\theta + \csc^2 \theta \; \tilde{\p}_\phi \tilde{\psi}_\phi )}{2 R^2} - \frac{1}{2} \, R' \left( F \, \tilde{\psi} + \frac{\lambda}{\chi^2} \tilde{\psi}^3 \right) \non \\
& + \frac{C_-^R \, \zeta}{C_+^R - C_-^R} \bigg( \p_r \tilde{\psi} - \frac{\chi'}{\chi} \tilde{\psi} + \frac{\tilde{\psi}_{\ul \xi}}{C_+^R - C_-^R} \non \\
& - \frac{((C_+^R - C_-^R) R' + C_-^R) \, \tilde{\psi}_\xi}{\chi \, C_+^R \, (C_+^R - C_-^R)} \bigg) \bigg] \, , \non \\
\p_t \tilde{\psi}_\theta = &\ - \frac{1}{C_+^R - C_-^R} \left( C_-^R \, \frac{\p_\theta \tilde{\psi}_\xi}{\chi} - C_+^R \, \p_\theta \tilde{\psi}_{\ul \xi} \right) \non \\
& + \zeta \, (\p_\theta \tilde{\psi} - \tilde{\psi}_\theta) \, , \non \\
\p_t \tilde{\psi}_\phi = &\ - \frac{1}{C_+^R - C_-^R} \left( C_-^R \, \frac{\p_\phi \tilde{\psi}_\xi}{\chi} - C_+^R \, \p_\phi \tilde{\psi}_{\ul \xi} \right) \non \\
& + \zeta \, (\p_\phi \tilde{\psi} -  \tilde{\psi}_\phi) \, ,
\end{align}
everywhere
\begin{align}\label{eq:hyp_NLWE_rescaled_FOR_null_Tilded_z-axis}
\p_t \tilde{\psi} = &\ - \frac{1}{C_+^R - C_-^R} \left( C_-^R \, \frac{\tilde{\psi}_\xi}{\chi} - C_+^R \, \tilde{\psi}_{\ul \xi} \right) \, , \non  \\
\p_t \tilde{\psi}_\xi = &\ \frac{\chi \, C_+^R \, (C_+^R - C_-^R)}{(C_+^R - C_-^R) R' + C_-^R} \bigg[ \left( \frac{\p_r - \tilde{\p}_r}{2} \right) \left( \frac{C_+^R \, \tilde{\psi}_{\ul \xi}}{C_+^R - C_-^R} \right) \non \\
& - \left( \frac{\p_r + \tilde{\p}_r}{2} \right) \left( \frac{C_-^R \, \tilde{\psi}_\xi}{\chi (C_+^R - C_-^R)} \right) - \frac{\chi' \, C_+^R \, \tilde{\psi}_{\ul \xi}}{\chi \, (C_+^R - C_-^R)} \non \\
& + \frac{R' \, \p_\theta \tilde{\psi}_{\theta (m = 0)}}{R^2} - \frac{1}{2} \, R' \left( F \, \tilde{\psi} + \frac{\lambda}{\chi^2} \tilde{\psi}^3 \right) \non \\
& + \frac{C_+^R \, \zeta}{C_+^R - C_-^R} \bigg( \p_r \tilde{\psi} - \frac{\chi'}{\chi} \tilde{\psi} + \frac{\tilde{\psi}_{\ul \xi}}{C_+^R - C_-^R} \non \\
& - \frac{((C_+^R - C_-^R) R' + C_-^R) \, \tilde{\psi}_\xi}{\chi \, C_+^R \, (C_+^R - C_-^R)} \bigg) \bigg] \, , \non \\
\p_t \tilde{\psi}_{\underline{\xi}} = &\ (C_+^R - C_-^R) \bigg[ \left( \frac{\p_r - \tilde{\p}_r}{2} \right) \left( \frac{C_-^R \, \tilde{\psi}_\xi}{\chi (C_+^R - C_-^R)} \right) \non \\
& - \left( \frac{\p_r + \tilde{\p}_r}{2} \right) \left( \frac{C_+^R \, \tilde{\psi}_{\ul \xi}}{C_+^R - C_-^R} \right) - \frac{\chi' \, C_-^R \, \tilde{\psi}_\xi}{\chi^2 \, (C_+^R - C_-^R)} \non \\
& + \frac{R' \, \p_\theta \tilde{\psi}_{\theta (m = 0)}}{R^2} - \frac{1}{2} \, R' \left( F \, \tilde{\psi} + \frac{\lambda}{\chi^2} \tilde{\psi}^3 \right) \non \\
& + \frac{C_-^R \, \zeta}{C_+^R - C_-^R} \bigg( \p_r \tilde{\psi} - \frac{\chi'}{\chi} \tilde{\psi} + \frac{\tilde{\psi}_{\ul \xi}}{C_+^R - C_-^R} \non \\
& - \frac{((C_+^R - C_-^R) R' + C_-^R) \, \tilde{\psi}_\xi}{\chi \, C_+^R \, (C_+^R - C_-^R)} \bigg) \bigg] \, , \non \\
\p_t \tilde{\psi}_\theta = &\ - \frac{1}{C_+^R - C_-^R} \left( C_-^R \, \frac{\p_\theta \tilde{\psi}_\xi}{\chi} - C_+^R \, \p_\theta \tilde{\psi}_{\ul \xi} \right) \non \\
& + \zeta \, (\p_\theta \tilde{\psi} - \tilde{\psi}_\theta) \, , \non \\
\p_t \tilde{\psi}_\phi = &\ 0 \, ,
\end{align}
on the~$z$-axis, and, for a regular centre,
\begin{align}\label{eq:hyp_NLWE_rescaled_FOR_null_Tilded_origin}
\p_t \tilde{\psi} = &\ \frac{(\tilde{\psi}_\xi + \tilde{\psi}_{\ul \xi})}{2} \, , \non  \\
\p_t \tilde{\psi}_\xi = &\ C_+^R \bigg( 3 \, \p_r \tilde{\psi}_{\xi (l=0)} + \frac{\p_r \tilde{\psi}_\xi + \p_r \tilde{\psi}_{\ul \xi}}{2} - F \, \tilde{\psi} - \lambda \, \tilde{\psi}^3 \bigg) \non \\
& - \frac{\left( C_+^R \right)'}{2} ( 6 \, \tilde{\psi}_{\xi (l=0)} + \tilde{\psi}_\xi - \tilde{\psi}_{\ul \xi}) + \zeta \bigg( C_+^R \, \p_r \psi \non \\
& - \frac{\tilde{\psi}_\xi - \tilde{\psi}_{\ul \xi}}{2} \bigg) \, , \non \\
\p_t \tilde{\psi}_{\underline{\xi}} = &\ C_+^R \bigg( 3 \, \p_r \tilde{\psi}_{\xi (l=0)} - \frac{\p_r \tilde{\psi}_\xi + \p_r \tilde{\psi}_{\ul \xi}}{2} - F \, \tilde{\psi} - \lambda \, \tilde{\psi}^3 \bigg) \non \\
& - \frac{\left( C_+^R \right)'}{2} ( 6 \, \tilde{\psi}_{\xi (l=0)} - \tilde{\psi}_\xi + \tilde{\psi}_{\ul \xi}) - \zeta \bigg( C_+^R \, \p_r \psi \non \\
& - \frac{\tilde{\psi}_\xi - \tilde{\psi}_{\ul \xi}}{2} \bigg) \, , \non \\
\p_t \tilde{\psi}_\theta = &\ 0 \, , \non \\
\p_t \tilde{\psi}_\phi = &\ 0 \, ,
\end{align}
at the origin. Equations at the horizon, if there is one, are now expressed as
\begin{align}\label{eq:hyp_NLWE_rescaled_FOR_null_Tilded_Horizon}
\p_t \tilde{\psi} = &\ \tilde{\psi}_\xi \, , \non  \\
\p_t \tilde{\psi}_\xi = &\ \left( \frac{\p_r - \tilde{\p}_r}{2} \right) \left( \frac{C_+^R \, \tilde{\psi}_{\ul \xi}}{C_+^R - C_-^R} \right) + \frac{( \tilde{\p}_\theta \tilde{\psi}_\theta + \csc^2 \theta \; \tilde{\p}_\phi \tilde{\psi}_\phi )}{2 R_h^2} \non \\
& - \left( \frac{\p_r + \tilde{\p}_r}{2} \right) \left( \frac{C_-^R \, \tilde{\psi}_\xi}{\chi (C_+^R - C_-^R)} \right) - \frac{1}{2} \, F \, \tilde{\psi} - \frac{1}{2} \lambda \, \tilde{\psi}^3 \, , \non \\
\p_t \tilde{\psi}_{\underline{\xi}} = &\ \left( \frac{\p_r - \tilde{\p}_r}{2} \right) \left( \frac{C_-^R \, \tilde{\psi}_\xi}{\chi (C_+^R - C_-^R)} \right) - \frac{1}{2} \, F \, \tilde{\psi} - \frac{1}{2} \lambda \, \tilde{\psi}^3 \non \\
& \hspace*{-2.0em} - \left( \frac{\p_r + \tilde{\p}_r}{2} \right) \left( \frac{C_+^R \, \tilde{\psi}_{\ul \xi}}{C_+^R - C_-^R} \right) + \frac{( \tilde{\p}_\theta \tilde{\psi}_\theta + \csc^2 \theta \; \tilde{\p}_\phi \tilde{\psi}_\phi )}{2 R_h^2} \non \\
& - \zeta \bigg( \p_r \tilde{\psi} + \tilde{\psi}_{\ul \xi} - \tilde{\psi}_\xi \bigg) \, , \non \\
\p_t \tilde{\psi}_\theta = &\ \p_\theta \tilde{\psi}_\xi + \zeta \, (\p_\theta \tilde{\psi} - \tilde{\psi}_\theta) \, , \non \\
\p_t \tilde{\psi}_\phi = &\ \p_\phi \tilde{\psi}_\xi + \zeta \, (\p_\phi \tilde{\psi} -  \tilde{\psi}_\phi) \, ,
\end{align}
everywhere, and
\begin{align}\label{eq:hyp_NLWE_rescaled_FOR_null_Tilded_Horizon_z-axis}
\p_t \tilde{\psi} = &\ \tilde{\psi}_\xi \, , \non  \\
\p_t \tilde{\psi}_\xi = &\ \left( \frac{\p_r - \tilde{\p}_r}{2} \right) \left( \frac{C_+^R \, \tilde{\psi}_{\ul \xi}}{C_+^R - C_-^R} \right) + \frac{\p_\theta \tilde{\psi}_{\theta (m = 0)}}{R_h^2} \non \\
& \hspace*{-1.0em} - \left( \frac{\p_r + \tilde{\p}_r}{2} \right) \left( \frac{C_-^R \, \tilde{\psi}_\xi}{\chi (C_+^R - C_-^R)} \right) - \frac{1}{2} \, F \, \tilde{\psi} - \frac{1}{2} \lambda \, \tilde{\psi}^3 \, , \non \\
\p_t \tilde{\psi}_{\underline{\xi}} = &\ \left( \frac{\p_r - \tilde{\p}_r}{2} \right) \left( \frac{C_-^R \, \tilde{\psi}_\xi}{\chi (C_+^R - C_-^R)} \right) - \frac{1}{2} \, F \, \tilde{\psi} - \frac{1}{2} \lambda \, \tilde{\psi}^3 \non \\
& - \left( \frac{\p_r + \tilde{\p}_r}{2} \right) \left( \frac{C_+^R \, \tilde{\psi}_{\ul \xi}}{C_+^R - C_-^R} \right) + \frac{\p_\theta \tilde{\psi}_{\theta (m = 0)}}{R_h^2} \non \\
& - \zeta \bigg( \p_r \tilde{\psi} + \tilde{\psi}_{\ul \xi} - \tilde{\psi}_\xi \bigg) \, , \non \\
\p_t \tilde{\psi}_\theta = &\ \p_\theta \tilde{\psi}_\xi + \zeta \, (\p_\theta \tilde{\psi} - \tilde{\psi}_\theta) \, , \non \\
\p_t \tilde{\psi}_\phi = &\ 0 \, ,
\end{align}
on the~$z$-axis. Setting~$n=2$ in~\eqref{eq:Omega}, equations at~$\mathscr{I}^+$ are now reduced to
\begin{align}\label{eq:hyp_NLWE_rescaled_FOR_null_Tilded_scri}
\p_t \tilde{\psi} = &\ \frac{\tilde{\psi}_{\ul \xi}}{2} \, , \non \\
\p_t \tilde{\psi}_\xi = &\ \frac{1}{2} \left( - \tilde{\psi}_{\ul \xi} - \chi \, F \, \tilde{\psi} \right) \, , \non \\
\p_t \tilde{\psi}_{\underline{\xi}} = &\ (\p_r - \tilde{\p}_r) \left( \frac{C_-^R \, \tilde{\psi}_\xi}{\chi (C_+^R - C_-^R)} \right) - (\p_r + \tilde{\p}_r) \left( \frac{C_+^R \, \tilde{\psi}_{\ul \xi}}{C_+^R - C_-^R} \right) \non \\
& + 2 \, (\tilde{\p}_\theta \tilde{\psi}_\theta + \csc^2 \theta \; \tilde{\p}_\phi \tilde{\psi}_\phi) + 2 \, \tilde{\psi}_\xi - R' F \, \tilde{\psi} - 2 \, \lambda \, \tilde{\psi}^3 \non \\
& + 2 \, \tilde{\zeta} \bigg( \tilde{\psi} + \tilde{\psi}_\xi \bigg) \, , \non \\
\p_t \tilde{\psi}_\theta = &\ \frac{\p_\theta \tilde{\psi}_{\ul \xi}}{2} \, , \non \\
\p_t \tilde{\psi}_\phi = &\ \frac{\p_\phi \tilde{\psi}_{\ul \xi}}{2} \, ,
\end{align}
everywhere, and
\begin{align}\label{eq:hyp_NLWE_rescaled_FOR_null_Tilded_scri_z-axis}
\p_t \tilde{\psi} = &\ \frac{\tilde{\psi}_{\ul \xi}}{2} \, , \non \\
\p_t \tilde{\psi}_\xi = &\ \frac{1}{2} \left( - \tilde{\psi}_{\ul \xi} - \chi \, F \, \tilde{\psi} \right) \, , \non \\
\p_t \tilde{\psi}_{\underline{\xi}} = &\ (\p_r - \tilde{\p}_r) \left( \frac{C_-^R \, \tilde{\psi}_\xi}{\chi (C_+^R - C_-^R)} \right) - (\p_r + \tilde{\p}_r) \left( \frac{C_+^R \, \tilde{\psi}_{\ul \xi}}{C_+^R - C_-^R} \right) \non \\
& + 4 \, \p_\theta \tilde{\psi}_{\theta (m = 0)} + 2 \, \tilde{\psi}_\xi - R' F \, \tilde{\psi} - 2 \, \lambda \, \tilde{\psi}^3 \non \\
& + 2 \, \tilde{\zeta} \bigg( \tilde{\psi} + \tilde{\psi}_\xi \bigg) \, , \non \\
\p_t \tilde{\psi}_\theta = &\ \frac{\p_\theta \tilde{\psi}_{\ul \xi}}{2} \, , \non \\
\p_t \tilde{\psi}_\phi = &\ 0 \, ,
\end{align}
on the~$z$-axis. Here, we took~$\zeta = \tilde{\zeta}/\chi$ as in~\eqref{eq:hyp_NLWE_rescaled_FOR_null_scri}. These equations are regular at~$\mathscr{I}^+$ wherever~$\tilde{\zeta} = O(1)$ everywhere. Eqs.~\eqref{eq:hyp_NLWE_rescaled_FOR_null_Tilded}-\eqref{eq:hyp_NLWE_rescaled_FOR_null_Tilded_scri_z-axis} constitute the final set of equations we will use discretize to derive our~SBP scheme.

\subsection{Hyperbolicity}\label{sec:Hyperbolicity}

From the conclusions of~\cite{GauRedKum26}, we ensured symmetric hyperbolicity by adding constraint damping terms only to the spatial part of the evolution equations~\eqref{eq:NLWE_FOR_Constraint_damping} via vector addition. This was accomplished by using the same damping parameter,~$\zeta$, for all constraints.

Expressing the systems \eqref{eq:NLWE_FOR_Constraint_damping}, \eqref{eq:NLWE_Characteristic_FOR_Constraint_damping} and \eqref{eq:hyp_NLWE_rescaled_FOR_null} in the standard form
\begin{align}\label{eq:NLWE_vector_form}
\p_t \mathbf{u} = \mathbf{A}^i \, \p_i \mathbf{u} + \mathbf{S \, u} \, ,
\end{align}
where~$\mathbf{u}$ represents the state vector, which consists of the dynamical variables, while~$\mathbf{A}^i$ denotes the velocity matrices along the coordinate directions. These matrices collect all terms that involve spatial derivatives of the state vector in those directions. The source matrix,~$\mathbf{S}$, contains the remaining terms in the equations.

The symmetrizers of the velocity matrices~$\mathbf{A}^i$, such that~$\mathbf{HA}^i$ are symmetric for every~$i$, corresponding to the systems \eqref{eq:NLWE_FOR_Constraint_damping}, \eqref{eq:NLWE_Characteristic_FOR_Constraint_damping} and \eqref{eq:hyp_NLWE_rescaled_FOR_null} are
\begin{widetext}
\begin{align}\label{eq:Symmetrizer_TR_Cauchy_zeta}
\mathbf{H\zeta^{TR}_N} = \frac{R^2 \sin\theta}{2} \left( \begin{array}{ccccc}
F + \frac{\lambda}{2} \, \psi^2 & \frac{2 \, \zeta}{C_+^R - C_-^R} & \frac{2 \, \zeta \, (C_+^R + C_-^R)}{C_+^R - C_-^R} & 0 & 0 \\
\frac{2 \, \zeta}{C_+^R - C_-^R} & \frac{2}{C_+^R - C_-^R} & 0 & 0 & 0 \\
\frac{2 \, \zeta \, (C_+^R + C_-^R)}{C_+^R - C_-^R} & 0 & -\frac{2 \, C_+^R \, C_-^R}{C_+^R - C_-^R} & 0 & 0 \\
0 & 0 & 0 & \frac{1}{R^2} & 0 \\
0 & 0 & 0 & 0 & \frac{1}{R^2 \, \sin^2 \theta}
\end{array} \right) \, ,
\end{align}
\begin{align}\label{eq:Symmetrizer_null_Cauchy_zeta}
\mathbf{H\zeta^{\xi}_N} = \frac{R^2 \sin\theta}{2} \left( \begin{array}{ccccc}
F + \frac{\lambda}{2} \, \psi^2 & \frac{2 \, \zeta \, C_+^R}{(C_+^R - C_-^R)^2} & \frac{- 2 \, \zeta \, C_-^R}{(C_+^R - C_-^R)^2} & 0 & 0 \\
\frac{2 \, \zeta \, C_+^R}{(C_+^R - C_-^R)^2} & \frac{- 2 \, C_-^R}{(C_+^R - C_-^R)^2} & 0 & 0 & 0 \\
\frac{- 2 \, \zeta \, C_-^R}{(C_+^R - C_-^R)^2} & 0 & \frac{2 \, C_+^R}{(C_+^R - C_-^R)^2} & 0 & 0 \\
0 & 0 & 0 & \frac{1}{R^2} & 0 \\
0 & 0 & 0 & 0 & \frac{1}{R^2 \, \sin^2 \theta}
\end{array} \right) \, ,
\end{align}
\begin{align}\label{eq:Symmetrizer_null_hyp_zeta}
\mathbf{H\zeta^\xi_n} = \frac{R^2 \sin\theta}{2 \, \chi^2} \left( \begin{array}{ccccc}
R' \left( F + \frac{\lambda \, \tilde{\psi}^2}{2 \, \chi^2} \right) & \frac{2 \, \zeta \, ((C_+^R - C_-^R) R' + C_-^R)}{(C_+^R - C_-^R)^2 \chi} & \frac{- 2 \, \zeta \, C_-^R}{(C_+^R - C_-^R)^2} & 0 & 0 \\
\frac{2 \, \zeta \, ((C_+^R - C_-^R) R' + C_-^R)}{(C_+^R - C_-^R)^2 \chi} & \frac{- 2 \, C_-^R \, ((C_+^R - C_-^R) R' + C_-^R)}{C_+^R \, (C_+^R - C_-^R)^2 \, \chi^2} & 0 & 0 & 0 \\
\frac{- 2 \, \zeta \, C_-^R}{(C_+^R - C_-^R)^2} & 0 & \frac{2 \, C_+^R}{(C_+^R - C_-^R)^2} & 0 & 0 \\
0 & 0 & 0 & \frac{R'}{R^2} & 0 \\
0 & 0 & 0 & 0 & \frac{R'}{R^2 \, \sin^2 \theta}
\end{array} \right) \, ,
\end{align}
\end{widetext}
respectively. The subscripts~$\mathbf{N}$ and~$\mathbf{n}$ indicate that these matrices are defined on standard Cauchy and hyperboloidal slices, respectively. The superscripts~$\mathbf{TR}$ and~$\xi$ denote that they are associated with the Cauchy and characteristic FOR variables, respectively. On hyperboloidal slices, the symmetrizer~$\mathbf{H\zeta^\xi_n}$ is associated with the rescaled characteristic variables defined in \eqref{eq:Rescaled_FOR_null_comps}. These results can be verified by following the same steps outlined in~\cite{GauRedKum26}.

These symmetrizers can be utilized to define energy integrals for equations with nonzero~$\zeta$. They yield the Hamiltonian densities given by equations~\eqref{eq:Ham_Cauchy} and~\eqref{eq:Ham_hyp} when~$\zeta = 0$. On Cauchy slices, the energy integrals derived from the first two symmetrizers mentioned above are nonnegative whenever
\begin{align}
F + \frac{\lambda}{2} \psi^2 \geq \frac{- 2 \, \zeta^2}{(C_+^R - C_-^R)} \left( \frac{C_+^R}{C_-^R} + \frac{C_+^R + C_-^R}{C_+^R} \right) \, .
\end{align}
In the hyperboloidal case, a similar condition holds whenever
\begin{align}
F + \frac{\lambda \, \tilde{\psi}^2}{2 \, \chi^2} \geq \frac{- 2 \, \zeta^2}{C_+^R - C_-^R} \left( \frac{C_+^R}{C_-^R} + \frac{C_+^R + C_-^R}{C_+^R \, R'} \right) \, .
\end{align}
This result parallels what we found in~\cite{GauRedKum26}.

\section{Discretization}\label{sec:Discretization}

A comprehensive discussion of the~SBP overview, discretization, discrete representation, grid structure, and the resulting SBP scheme can be found in~\cite{GauRedKum26}. In line with our previous works, we limit our focus to a semi-discretization scheme that discretizes only the spatial coordinates, while treating the time coordinate as continuous. We then solve this semidiscrete system using method of lines,~RK4 in our case. Detailed studies on various time integrators can be found in~\cite{MarBoyBru14, MarBoyGle19, BoyMarSil22, MarBraZen23, BoyMar23}.

\subsection{Discrete System}\label{sec:Discrete_setup}

The spatial coordinates are discretized to take specific values:~$r_I$,~$\theta_J$ and~$\phi_K$ within the intervals~$[r_e,r_\mathscr{I}]$,~$[0,\pi]$ and~$[0,2\pi)$, respectively. Here, $r_e \geq 0$ represents the position of the inner boundary. If a horizon exists, this boundary is taken to be the horizon radius~$r_h$. In cases of a singular center without a horizon,~$r_e$ is designated as the excision radius. For a regular center without a horizon, we set~$r_e = 0$. In all scenarios, we take~$r_\mathscr{I} = r_e + s_\mathscr{I}$.

The indices~$I, J$ and~$K$ can take integer values in~$[0, N_r]$,~$[0, N_\theta]$ and~$[0, N_\phi)$, respectively, with~$N_r, N_\theta$ and~$N_\phi$ being positive integers. Therefore, the grid points are defined at
\begin{align}\label{eq:grid}
& \hspace*{-1.0em} r_I \in \{r_e, r_e + \Delta r, r_e + 2\Delta r, \ldots, r_e + N_r\Delta r = r_\mathscr{I} \} \, , \non \\
& \hspace*{-1.0em} \theta_J \in \{0, \Delta \theta, 2\Delta \theta, \ldots, N_\theta \Delta \theta = \pi \} \, , \non \\
& \hspace*{-1.0em} \phi_K \in \{0,\Delta \phi,2\Delta \phi,\ldots,(N_\phi - 1)\Delta \phi = 2\pi - \Delta\phi \} \, ,
\end{align}
with~$\Delta r = s_\mathscr{I}/N_r$, $\Delta \theta = \pi/N_\theta$ and~$\Delta \phi = 2\pi/N_\phi$. As mentioned after eq.~\eqref{eq:Omega}, we set~$s_\mathscr{I} = 1$ for all our purposes. This evenly spaced grid is appropriate for finite difference~(FD) methods. A similar grid can also be constructed for pseudo-spectral methods, depending on the choice of spectral basis, which we will discuss in the future.

All the dynamical variables, which were originally functions of the coordinates, are now replaced by arrays of integers and are represented in the uppercase. For example, we define~$(\Psi_\alpha)_{IJK} \equiv \psi_\alpha(r_I, \theta_J, \phi_K)$, where~$\psi_\alpha$ here stands for any of the variables~$\psi$, $\psi_+$, $\psi_-$, $\psi_\theta$, or~$\psi_\phi$. In general, the state vector~$\mathbf{u}$, introduced in~\eqref{eq:NLWE_vector_form}, is now replaced by~$\mathbf{U}_{I J K} \equiv \mathbf{u}(r_I, \theta_J, \phi_K)$, with~$\mathbf{U} = \{ U_\alpha \} \equiv (\tilde{\Psi}, \tilde{\Psi}_+, \tilde{\Psi}_-, \tilde{\Psi}_\theta, \tilde{\Psi}_\phi)^T$.

Next, we discretize the operators. We denote the discrete analogues of the partial derivatives~$\p_{i'}$ and~$\p_i$ as~$(\Upsilon^{i'})^{-1} D_{i'}$ and $(\Upsilon^i)^{-1} D_i$, respectively, and the covariant divergence operators~$\tilde{\p}_{i'}$ and~$\tilde{\p}_i$ with~$(\Upsilon^{i'})^{-1} \tilde{D}_{i'}$ and~$(\Upsilon^i)^{-1} \tilde{D}_i$, respectively. This notation ensures that the discrete operators~$D_{i'}$,~$D_i$,~$\tilde{D}_{i'}$ and~$\tilde{D}_i$ remain dimensionless. Here~$\Upsilon^{i'}$ and~$\Upsilon^i$ are the quadrature matrices corresponding to the coordinate bases~$X^{i'}$ and~$x^i$, respectively, which serve as the discrete analogues of~$dX^{i'}$ and~$dx^i$. Finally, all coefficients~$f(r,\theta,\phi)$ in the continuum equations are replaced by the discrete operators~$[f]$ in the discrete equations.

In these notations, the discrete analogue of the symmetric hyperbolic system~\cref{eq:NLWE_vector_form} can be expressed as
\begin{align}\label{eq:NLWE_vector_form_Discrete}
\p_t \mathbf{U} = \mathbf{\hat{A}}^i \, (\Upsilon^i)^{-1} \, D_i \mathbf{U} + \mathbf{\hat{S} \, U} \, ,
\end{align}
with~$\mathbf{\hat{A}}^i$ and~$\mathbf{\hat{S}}$ having clear meanings. Although Einstein's summation convention is used, the index~$i$ appears here thrice, as~$(\Upsilon^i)^{-1} D_i$ represents a discrete approximation of~$\p_i$, and $A^i$ is the corresponding velocity matrix.

For the uniformly spaced grid~\eqref{eq:grid}, we take
\begin{align}\label{eq:Quadrature_diagonal}
& \Upsilon^r = {\rm diag}(\Delta r/2, \Delta r, \ldots, \Delta r, \Delta r/2)_{(N_r + 1 ) \times (N_r + 1)} \, , \non \\
& \Upsilon^\theta = {\rm diag}(\Delta\theta/2, \Delta\theta, \ldots, \Delta\theta, \Delta\theta/2)_{(N_\theta + 1 ) \times (N_\theta + 1)} \, , \non \\
& \Upsilon^\phi = {\rm diag}(\Delta\phi, \Delta\phi, \ldots, \Delta\phi, \Delta\phi)_{N_\phi \times N_\phi} \, ,
\end{align}
and define
\begin{align}\label{eq:Quadrature}
\Upsilon_{I'J'K'IJK} \equiv \Upsilon^r_{I'I} \, \Upsilon^\theta_{J'J} \, \Upsilon^\phi_{K'K} \, ,
\end{align}
which is an operator on the grid space but a scalar on the state space of~$\mathbf{U}$, so the energy norm is defined as
\begin{align}\label{eq:Energy_norm_vector_form_Discrete}
\hat{E}(t) \equiv &\ \frac{1}{2} (\mathbf{U}, \mathbf{U})_\mathbf{H} \equiv \frac{1}{2} (\mathbf{U}, \mathbf{\hat{H}} \Upsilon \mathbf{U}) \non \\
\equiv &\ \frac{1}{2} \sum_{\substack{I', J', K' \\ I'', J'', K'' \\ I, \, J, \, K}} \mathbf{U}_{I'J'K'}^T \, \Upsilon_{\substack{I' J' K' \\ I'' J'' K''}} \, \mathbf{\hat{H}}_{\substack{I'' J'' K'' \\ I \, J \, K}} \, \mathbf{U}_{IJK} \, .
\end{align}
Here,~$\mathbf{\hat{H}}$ stands for a discrete analogue of any of the symmetrizers given in~\eqref{eq:Symmetrizer_TR_Cauchy_zeta}-\eqref{eq:Symmetrizer_null_hyp_zeta}. We also take all the multiplicative operators~$[f(r,\theta,\phi)]$ to be diagonal over the grid space, with components
\begin{align}\label{eq:Discrete_Coefficients}
\hspace*{-1.0em} [f(r,\theta,\phi)]_{I J K I' J' K'} = \delta^r_{I I'} \, \delta^\theta_{J J'} \, \delta^\phi_{K K'} \, f(r_I, \theta_J, \phi_K) \, ,
\end{align}
where~$\delta^r_{II'}$,~$\delta^\theta_{JJ'}$ and~$\delta^\phi_{KK'}$ are Kronecker deltas of obvious dimensionalities, incorporating which the components of the symmetrizer now look like
\begin{align}\label{eq:Discrete_Symmetrizer}
\mathbf{\hat{H}}^{\alpha\beta}_{IJKI'J'K'} = \delta^r_{II'} \, \delta^\theta_{JJ'} \, \delta^\phi_{KK'} \, \mathbf{H}^{\alpha\beta}(r_I, \theta_J, \phi_K) \, .
\end{align}
where~$\alpha, \beta$ are the indices over the state space of~$\mathbf{U}$.

The nonlinear term in the equations can be discretized by introducing a symmetric quadrilinear function~$I^{(4)}$, which is a $4$-linear function~$I^{(4)}(\Psi_1,\Psi_2,\Psi_3,\Psi_4)$ that is symmetric with respect to all permutations of its arguments. Consequently, when~$I^{(4)}$ acts on three vectors,~$I^{(4)}(:,\Psi_2,\Psi_3,\Psi_4)$, it behaves like a vector. Similarly, when acting on two vectors,~$I^{(4)}(:,\Psi_2,\Psi_3,:)$, it behaves like a bilinear operator, akin to those described earlier. For this reason, we will denote $I^{(4)}(:,\Psi,\Psi,\Psi)$ as~$\Psi^3$, the operator~$I^{(4)}(:,\Psi,\Psi,:)$ as~$\left[ \Psi^2 \right]$, and~$I^{(4)}(\Psi,\Psi,\Psi,\Psi)$ as~$\Psi^4$. Again, for simplicity, we define~$I^{(4)}$ as
\begin{align}
I^{(4)}_{\substack{I_1, I_2, I_3, I_4 \\ J_1, J_2, J_3, J_4 \\ K_1, K_2, K_3, K_4}} = \left\lbrace \begin{array}{cc}
1 & \textrm{ for } \substack{I_1 = I_2 = I_3 = I_4 \\ J_1 = J_2 = J_3 = J_4 \\ K_1 = K_2 = K_3 = K_4} \, , \\
{} & {} \\
0 & \textrm{otherwise} \, .
\end{array} \right.
\end{align}
This property also gives
\begin{align}
\p_t \Psi^4 = 4 \, I^{(4)}(\dot{\Psi},\Psi,\Psi,\Psi) \, ,
\end{align}
or, more generally, for any time-independent operator~$\mathcal{O}$,
\begin{align}
\p_t \left( \Psi^T \, \mathcal{O} \, \Psi^3 \right) = 4 \, \dot{\Psi}^T \, \mathcal{O} \, \Psi^3 = 4 \, (\dot{\Psi}^3)^T \, \mathcal{O} \, \dot{\Psi} \, .
\end{align}

All the above substitutions now give
\begin{align}\label{eq:Energy_change_Discrete}
\frac{d}{dt} \hat{E}(t) = &\ (\mathbf{U}, \mathbf{\hat{A}}^i \, (\Upsilon^i)^{-1} \, D_i \mathbf{U} + \mathbf{\hat{S} \, U})_\mathbf{H} + \frac{1}{2} (\mathbf{U}, \mathbf{\dot{\hat{H}}} \Upsilon \mathbf{U}) \non \\
& + \frac{1}{2} (\mathbf{U}, \mathbf{\hat{H}} \, \dot{\Upsilon} \mathbf{U}) \, ,
\end{align}
where~$\dot{\Upsilon} \equiv \p_t \Upsilon$ and~$\mathbf{\dot{\hat{H}}} \equiv \p_t \mathbf{\hat{H}}$. The first two terms on the right give a discrete analogue of the first term on the right in~\eqref{eq:Edot}, while the third term corresponds to the remaining terms in that equation. Since the symmetrizers given in~\eqref{eq:Symmetrizer_TR_Cauchy_zeta}-\eqref{eq:Symmetrizer_null_hyp_zeta} are time independent, the discrete representation~\eqref{eq:Discrete_Symmetrizer} gives~$\mathbf{\dot{\hat{H}}} = 0$. We can construct a grid such that
\begin{align}
\dot{\Upsilon} = \dot{\Upsilon}^r \, \Upsilon^\theta \, \Upsilon^\phi = {\rm diag}(\dot{\Upsilon}^r_{0,0}, 0, \ldots, 0, \dot{\Upsilon}^r_{N_r + 1, N_r + 1}) \, \Upsilon^\theta \, \Upsilon^\phi \, ,
\end{align}
so that it captures the motion of the boundaries. A suitable~SBP scheme in this case will then reduce the first term on the right in~\eqref{eq:Energy_change_Discrete} to boundary terms 
\begin{align}
(\mathbf{U}, \mathbf{\hat{A}}^i \, (\Upsilon^i)^{-1} \, D_i \mathbf{U} + \mathbf{\hat{S} \, U})_\mathbf{H} = (\mathbf{U}, \mathbf{U})_\mathbf{\p H} \, ,
\end{align}
where~$(\mathbf{U}, \mathbf{U})_\mathbf{\p H}$ represents a discrete analogue to the surface integrals at the boundaries of the domain. This is defined by
\begin{align}
(\mathbf{U}, \mathbf{U})_\mathbf{\p H} \equiv \frac{1}{2} \sum_{\substack{I', J', K' \\ I'', J'', K'' \\ I, \, J, \, K}} \mathbf{U}_{I'J'K'}^T \, \Upsilon_{\substack{I' J' K' \\ I'' J'' K''}} \, \mathbf{\hat{B}}_{\substack{I'' J'' K'' \\ I \, J \, K}} \, \mathbf{U}_{IJK} \, ,
\end{align}
for some boundary matrix~$\mathbf{\hat{B}}$, which is nontrivial only on the boundaries of the domain. With such an~SBP scheme, the entire expression becomes a discrete analogue of~\eqref{eq:Edot_Surface}.

Although a uniformly spaced grid is used, the entire construction described above is independent of the grid structure and of the choice of discretization methods, whether~FD or pseudo-spectral. The same result will apply to the~SBP scheme derived below. For more details, refer to~\cite{GauRedKum26}.

\subsection{Discrete Equations and the SBP scheme}\label{sec:SBP_Scheme}

As we now consider a nontrivial metric, we will first demonstrate the construction of our~SBP scheme scheme using the simplest system described by eq.~\eqref{eq:NLWE_FOR_Tilded_Constraint_damping}. This system consists of the Cauchy FOR variables on Cauchy slices. We will then increase the complexity by addressing eq.~\eqref{eq:NLWE_Characteristic_FOR_Tilded_Constraint_damping}, which involves characteristic FOR variables on the same slices. Finally, we will focus on our primary system of interest, given by eq.~\eqref{eq:hyp_NLWE_rescaled_FOR_null_Tilded}, which consists of the rescaled characteristic variables on hyperboloidal slices. This final system will be the one we implement numerically. All these equations clearly illustrate the variables on which these SBP operators should act.

\subsubsection{Cauchy FOR variables on Cauchy Slices}\label{sec:Cauchy-FOR_system}

We discretize the radial coordinate~$R \in [R_e, R_o]$ n the same manner as we did for the compactified radial coordinate~$r$ in eq.~\eqref{eq:grid}. We define
\begin{align}
\bar{\Upsilon} \equiv \Upsilon^R \, \Upsilon^\theta \, \Upsilon^\phi \, ,
\end{align}
and assume that it satisfies all the properties described in the previous subsection. Additionally, we apply fixed boundaries on~$\Sigma_R$ to ensure that all boundary terms in eq.~\eqref{eq:Edot}, with~$t = T$, vanish.

In the notations described above, the discrete version of the equations~\eqref{eq:NLWE_FOR_Tilded_Constraint_damping} is now expressed as
\begin{align}\label{eq:Discrete_EOM_Cauchy_FOR}
\hspace*{-0.5em} \dot{\Psi} = &\ \Psi_T \, , \non \\
\hspace*{-0.5em} \dot{\Psi}_T = &\ - \left[ \frac{C_+^R - C_-^R}{2} \right] \bigg( (\Upsilon^R)^{-1} \tilde{D}_R \left[ \frac{C_+^R + C_-^R}{C_+^R - C_-^R} \right] \Psi_T \non \\
& + (\Upsilon^R)^{-1} \tilde{D}_R \left[ \frac{2 \, C_+^R \, C_-^R}{C_+^R - C_-^R} \right] \Psi_R + \left[ F \right] \Psi + \left[ \lambda \right] \Psi^3 \non \\
& - \left[ \frac{1}{R^2} \right] \bigg( (\Upsilon^\theta)^{-1} \tilde{D}_\theta \tilde{\Psi}_\theta + \left[ \frac{1}{\sin^2\theta} \right] (\Upsilon^\phi)^{-1} \tilde{D}_\phi \tilde{\Psi}_\phi \bigg) \bigg) \non \\
& - \left[ \frac{C_+^R + C_-^R}{2}\right] (\Upsilon^R)^{-1} D_R \Psi_T \, , \non \\
\hspace*{-0.5em} \dot{\Psi}_R = &\ (\Upsilon^R)^{-1} D_R \Psi_T + \left[ \zeta \right] \left( (\Upsilon^R)^{-1} D_R \Psi - \Psi_R \right) \, , \non \\
\hspace*{-0.5em} \dot{\Psi}_\theta = &\ (\Upsilon^\theta)^{-1} D_\theta \Psi_T + \left[ \zeta \right] \left( (\Upsilon^\theta)^{-1} D_\theta \Psi - \Psi_\theta \right) \, , \non \\
\hspace*{-0.5em} \dot{\Psi}_\phi = &\ (\Upsilon^\phi)^{-1} D_\phi \Psi_T + \left[ \zeta \right] \left( (\Upsilon^\phi)^{-1} D_\phi \Psi - \Psi_\phi \right) \, .
\end{align}
One ansatz of the discrete energy norm associated to this system is taken from the Hamiltonian density~\eqref{eq:Ham_Cauchy}, and is given by
\begin{align}\label{eq:Discrete_Energy_TR_Cauchy}
\hat{E}(T) = &\ \frac{1}{2} \bigg( \Psi^T \, \bar{\Upsilon} \, [F] \left[ R^2 \sin\theta \right] \Psi + \Psi_T^T \, \bar{\Upsilon} \left[ \frac{2 R^2 \sin\theta}{C_+^R - C_-^R} \right] \Psi_T \non \\
& - \Psi_R^T \, \bar{\Upsilon} \left[ \frac{2 \, C_+^R \, C_-^R \, R^2 \, \sin\theta}{C_+^R - C_-^R} \right] \Psi_R +\Psi_\theta^T \, \bar{\Upsilon} \left[ \sin\theta \right] \Psi_\theta \non \\
& + \Psi_\phi^T \, \bar{\Upsilon} \left[ \frac{1}{\sin\theta} \right] \Psi_\phi + \frac{1}{2} \Psi^T \, \bar{\Upsilon} \, [\lambda] \left[ R^2 \sin\theta \right] \Psi^3 \bigg) \, .
\end{align}
Taking its partial time derivative, substituting the equations of motion~(EOMs)~\eqref{eq:Discrete_EOM_Cauchy_FOR} with~$\zeta = 0$, while also applying the symmetry and commutativity properties of the multiplicative operators outlined previously, we obtain
\begin{align}\label{eq:Discrete_E-Dot_TR_Cauchy}
\dot{\hat{E}} = &\ - \Psi_T^T \, \Upsilon^\theta \, \Upsilon^\phi \left[ R^2 \sin\theta \right] \tilde{D}_R \left( \left[ \frac{C_+^R + C_-^R}{C_+^R - C_-^R} \right] \Psi_T \right. \non \\
& \left. + \left[ \frac{2 \, C_+^R \, C_-^R}{C_+^R - C_-^R} \right] \Psi_R \right) - \left( \Psi_T^T \left[ \frac{C_+^R + C_-^R}{C_+^R - C_-^R} \right] \right. \non \\
& \left. + \Psi_R^T \left[ \frac{2 \, C_+^R \, C_-^R}{C_+^R - C_-^R} \right] \right) \left[ R^2 \sin\theta \right] \Upsilon^\theta \, \Upsilon^\phi D_R \Psi_T \non \\
& + \Psi_T^T \, \Upsilon^R \, \Upsilon^\phi \left[ \sin\theta \right] \tilde{D}_\theta \Psi_\theta + \Psi_\theta^T \, \Upsilon^R \, \Upsilon^\phi \left[ \sin\theta \right] D_\theta \Psi_T \non \\
& + \Psi_T^T \, \Upsilon^R \, \Upsilon^\theta \left[ \frac{1}{\sin\theta} \right] \tilde{D}_\phi \Psi_\phi + \Psi_\phi^T \, \Upsilon^R \, \Upsilon^\theta \left[ \frac{1}{\sin\theta} \right] D_\phi \Psi_T \, .
\end{align}
Comparing it with a discrete version of the flux~\eqref{eq:Edot_Bound_Cauchy}
\begin{align}
\dot{\hat{E}} = - \Psi_T^T \, \Upsilon^\theta \, \Upsilon^\phi \, B \, \left( \left[ \frac{C_+^R + C_-^R}{C_+^R - C_-^R} \right] \Psi_T + \left[ \frac{2 \, C_+^R \, C_-^R}{C_+^R - C_-^R} \right] \Psi_R \right) \, ,
\end{align}
we arrive at the following~SBP relations
\begin{align}\label{eq:SBP_Cauchy}
& D_R^T \left[ R^2 \sin\theta \right] + \left[ R^2 \sin\theta \right] \tilde{D}_R = B \, , \non \\
& \left[ \sin\theta \right] \tilde{D}_\theta + D_\theta^T \left[ \sin\theta \right] = 0 \, , \non \\
& \left[ \csc\theta \right] \tilde{D}_\phi +  D_\phi^T \left[ \csc\theta \right] = 0 \, .
\end{align}
Here, we used the symmetry property of all the multiplicative operators, which is true in our case as we are taking them to be diagonal. These relations describe the operators~$\tilde{D}_{i'}$ in terms of~$D_{i'}$ as
\begin{align}\label{eq:Dtilde_Cauchy}
& \tilde{D}_R = - \left[ \frac{1}{R^2} \right] D_R^T \left[ R^2 \right] + \left[ \frac{1}{R^2 \, \sin\theta} \right] B \, , \non \\
& \tilde{D}_\theta = - \left[ \frac{1}{\sin\theta} \right] D_\theta^T \left[ \sin\theta \right] \, , \quad \tilde{D}_\phi = - D_\phi^T \, ,
\end{align}
where the radial operator looks similar to the one obtained in~\cite{GunGarGar10}.

\subsubsection{Characteristic FOR variables on Cauchy Slices}\label{sec:Null-FOR_system}

Similarly, a discrete version of the system~\eqref{eq:NLWE_Characteristic_FOR_Tilded_Constraint_damping} can be expressed as
\begin{align}\label{eq:Discrete_EOM_Characteristic_FOR}
\dot{\Psi} = &\ - \left[ \frac{1}{C_+^R - C_-^R} \right] \left( \left[ C_-^R \right] \Psi_\xi - \left[ C_+^R \right] \Psi_{\ul \xi} \right) \, , \non  \\
\dot{\Psi}_\xi = &\ - \left[ \frac{C_+^R - C_-^R}{2} \right] \bigg( (\Upsilon^R)^{-1} \left( D_R + \tilde{D}_R \right) \left[ \frac{C_-^R}{C_+^R - C_-^R} \right] \Psi_\xi \non \\
& \hspace*{-2.0em} - (\Upsilon^R)^{-1} \left( D_R - \tilde{D}_R \right) \left[ \frac{C_+^R}{C_+^R - C_-^R} \right] \Psi_{\ul \xi} + \left[ F \right] \Psi + \left[ \lambda \right] \Psi^3 \non \\
& - \left[ \frac{1}{R^2} \right] \bigg( (\Upsilon^\theta)^{-1} \tilde{D}_\theta \Psi_\theta + \left[ \frac{1}{\sin^2\theta} \right] (\Upsilon^\phi)^{-1} \tilde{D}_\phi \Psi_\phi \bigg) \bigg) \non \\
& + \left[ \zeta \, C_+^R \right] \left( (\Upsilon^R)^{-1} D_R \Psi - \left[ \frac{1}{C_+^R - C_-^R} \right] \left( \Psi_\xi - \Psi_{\ul \xi} \right) \right) \, , \non \\
\dot{\Psi}_{\ul \xi} = &\ \left[ \frac{C_+^R - C_-^R}{2} \right] \bigg( (\Upsilon^R)^{-1} \left( D_R - \tilde{D}_R \right) \left[ \frac{C_-^R}{C_+^R - C_-^R} \right] \Psi_\xi \non \\
& \hspace*{-1.0em} - (\Upsilon^R)^{-1} \left( D_R + \tilde{D}_R \right) \left[ \frac{C_+^R}{C_+^R - C_-^R} \right] \Psi_{\ul \xi} - \left[ F \right] \Psi - \left[ \lambda \right] \Psi^3 \non \\
& \hspace*{-1.0em} + \left[ \frac{1}{R^2} \right] \bigg( (\Upsilon^\theta)^{-1} \tilde{D}_\theta \Psi_\theta + \left[ \frac{1}{\sin^2\theta} \right] (\Upsilon^\phi)^{-1} \tilde{D}_\phi \Psi_\phi \bigg) \bigg) \non \\
& \hspace*{-1.0em} + \left[ \zeta \, C_-^R \right] \left( (\Upsilon^R)^{-1} D_R \Psi - \left[ \frac{1}{C_+^R - C_-^R} \right] \left( \Psi_\xi - \Psi_{\ul \xi} \right) \right) \, , \non \\
\dot{\Psi}_\theta = &\ - \left[ \frac{1}{C_+^R - C_-^R} \right] \bigg( \left[ C_-^R \right] (\Upsilon^\theta)^{-1} D_\theta \Psi_\xi \non \\
& - \left[ C_+^R \right] (\Upsilon^\theta)^{-1} D_\theta \Psi_{\ul \xi} \bigg) + \left[ \zeta \right] \left( (\Upsilon^\theta)^{-1} D_\theta \Psi - \Psi_\theta \right) \, , \non \\
\dot{\Psi}_\phi = &\ - \left[ \frac{1}{C_+^R - C_-^R} \right] \bigg( \left[ C_-^R \right] (\Upsilon^\phi)^{-1} D_\phi \Psi_\xi \non \\
& - \left[ C_+^R \right] (\Upsilon^\phi)^{-1} D_\phi \Psi_{\ul \xi} \bigg) + \left[ \zeta \right] \left( (\Upsilon^\theta)^{-1} D_\phi \Psi - \Psi_\phi \right) \, ,
\end{align}
The associated discrete energy can again be obtained by discretizing~\eqref{eq:Ham_Cauchy} as
\begin{align}
\hat{E}(T) = &\ \frac{1}{2} \bigg( \Psi^T \, \bar{\Upsilon} \, [F] \left[ R^2 \sin\theta \right] \Psi + \Psi_\phi^T \, \bar{\Upsilon} \left[ \frac{1}{\sin\theta} \right] \Psi_\phi \non \\
& + \Psi_\xi^T \, \bar{\Upsilon} \left[ \frac{- 2 \, C_-^R \, R^2 \, \sin\theta}{(C_+^R - C_-^R)^2} \right] \Psi_\xi + \Psi_\theta^T \, \bar{\Upsilon} \left[ \sin\theta \right] \Psi_\theta \non \\
& + \Psi_{\ul \xi}^T \, \bar{\Upsilon} \left[ \frac{2 \, C_+^R \, R^2 \, \sin\theta}{(C_+^R - C_-^R)^2} \right] \Psi_{\ul \xi} \non \\
& + \frac{1}{2} \Psi^T \, \bar{\Upsilon} \, [\lambda] \left[ R^2 \sin\theta \right] \Psi^3 \bigg) \, .
\end{align}
Following the same steps as before, we obtain
\begin{align}
\dot{\hat{E}}(T) = &\ \Psi_\xi^T \left[ \frac{C_-^R}{C_+^R - C_-^R} \right]^T \Upsilon^\theta \, \Upsilon^\phi \left[ R^2 \sin\theta \right] \left[ \frac{D_R + \tilde{D}_R}{2} \right] \non \\
& \left[ \frac{C_-^R}{C_+^R - C_-^R} \right] \Psi_\xi - \Psi_{\ul \xi}^T \left[ \frac{C_+^R}{C_+^R - C_-^R} \right]^T \Upsilon^\theta \, \Upsilon^\phi \non \\
& \left[ R^2 \sin\theta \right] \left[ \frac{D_R + \tilde{D}_R}{2} \right] \left[ \frac{C_+^R}{C_+^R - C_-^R} \right] \Psi_{\ul \xi} \non \\
& \hspace*{-1.0em} + \Psi_{\ul \xi}^T \left[ \frac{C_+^R}{C_+^R - C_-^R} \right]^T \Upsilon^\theta \, \Upsilon^\phi \left[ R^2 \sin\theta \right] \left[ \frac{D_R - \tilde{D}_R}{2} \right] \non \\
& \left[ \frac{C_-^R}{C_+^R - C_-^R} \right] \Psi_\xi - \Psi_\xi^T \left[ \frac{C_-^R}{C_+^R - C_-^R} \right]^T \Upsilon^\theta \, \Upsilon^\phi \non \\
& \left[ R^2 \sin\theta \right] \left[ \frac{D_r - \tilde{D}_r}{2} \right] \left[ \frac{C_+^R}{C_+^R - C_-^R} \right] \Psi_{\ul \xi} \non \\
& + \left( \Psi_{\ul \xi}^T \left[ \frac{C_+^R}{C_+^R - C_-^R} \right]^T - \Psi_\xi^T \left[ \frac{C_-^R}{C_+^R - C_-^R} \right]^T \right) \non \\
& \Upsilon^R \, \Upsilon^\phi \left[ \sin\theta \right] \tilde{D}_\theta \Psi_\theta + \Psi_\theta^T \, \Upsilon^r \, \Upsilon^\phi \left[ \sin\theta \right] D_\theta \non \\
& \left( \left[ \frac{C_+^R}{C_+^R - C_-^R} \right] \Psi_{\ul \xi} - \left[ \frac{C_-^R}{C_+^R - C_-^R} \right] \Psi_\xi \right) \non \\
& + \left( \Psi_{\ul \xi}^T \left[ \frac{C_+^R}{C_+^R - C_-^R} \right]^T - \Psi_\xi^T \left[ \frac{C_-^R}{C_+^R - C_-^R} \right]^T \right) \non \\
& \Upsilon^r \, \Upsilon^\theta \left[ \frac{1}{\sin\theta} \right] \, \tilde{D}_\phi \Psi_\phi + \Psi_\phi^T \, \Upsilon^r \, \Upsilon^\theta \left[ \frac{1}{\sin\theta} \right] D_\phi \non \\
& \left( \left[ \frac{C_+^R}{C_+^R - C_-^R} \right] \Psi_{\ul \xi} - \left[ \frac{C_-^R}{C_+^R - C_-^R} \right] \Psi_\xi \right) \, .
\end{align}
Equating it again with a discrete version of the energy flux \eqref{eq:Edot_Bound_Cauchy}
\begin{align}
\dot{\hat{E}} = &\ \Psi_\xi^T \left[ \frac{C_-^R}{\chi (C_+^R - C_-^R)} \right]^T \Upsilon^\theta \, \Upsilon^\phi \, B \left[ \frac{C_-^R}{\chi (C_+^R - C_-^R)} \right] \Psi_\xi \non \\
& - \Psi_{\ul \xi}^T \left[ \frac{C_+^R}{C_+^R - C_-^R} \right]^T \Upsilon^\theta \, \Upsilon^\phi \, B \left[ \frac{C_+^R}{C_+^R - C_-^R} \right] \Psi_{\ul \xi} \, ,
\end{align}
we arrive the following~SBP relations
\begin{align}
& \left[ R^2 \sin\theta \right] \left[ \frac{D_R + \tilde{D}_R}{2} \right] + \left( \left[ R^2 \sin\theta \right] \left[ \frac{D_R + \tilde{D}_R}{2} \right] \right)^T \non \\
& = 2 \, B \, , \non \\
& \left[ R^2 \sin\theta \right] \left[ \frac{D_R - \tilde{D}_R}{2} \right] - \left( \left[ R^2 \sin\theta \right] \left[ \frac{D_R - \tilde{D}_R}{2} \right] \right)^T \non \\
& = 0 \, , \non \\
& \left[ \sin\theta \right] \tilde{D}_\theta + D_\theta^T \left[ \sin\theta \right] = 0 \, , \non \\
& \left[ \csc\theta \right] \tilde{D}_\phi + D_\phi^T \left[ \csc\theta \right] = 0 \, ,
\end{align}
which again yield the same operator relations as those found in~\eqref{eq:Dtilde_Cauchy}. This is expected since the only difference between the previous and current systems is the selection of the FOR variables. As the underlying system, spacetime foliation and the coordinates used remain unchanged, the resulting operators are also the same. We will revisit the implications of these relations shortly.

\subsubsection{Characteristic FOR variables on Hyperboloidal Slices}\label{sec:hyp_Null-FOR_system}

With the above construction, the discrete versions of the~EOMs~\eqref{eq:hyp_NLWE_rescaled_FOR_null_Tilded}-\eqref{eq:hyp_NLWE_rescaled_FOR_null_Tilded_scri_z-axis} are given as follows:
\begin{align}\label{eq:Discrete_EOM_bulk}
\dot{\tilde{\Psi}} = &\ - \left[ \frac{1}{C_+^R - C_-^R} \right] \left( \left[ \frac{C_-^R}{\chi} \right] \tilde{\Psi}_\xi - \left[ C_+^R \right] \tilde{\Psi}_{\ul \xi} \right) \, , \non  \\
\dot{\tilde{\Psi}}_\xi = &\ \left[ \frac{\chi \, C_+^R \, (C_+^R - C_-^R)}{(C_+^R - C_-^R) R' + C_-^R} \right] \left( - \left[ \frac{\chi' \, C_+^R}{\chi \, (C_+^R - C_-^R)} \right] \tilde{\Psi}_{\ul \xi} \right. \non \\
& \hspace*{-1.0em} - (\Upsilon^r)^{-1} \left[ \frac{D_r + \tilde{D}_r}{2} \right] \left[ \frac{C_-^R}{\chi (C_+^R - C_-^R)} \right] \tilde{\Psi}_\xi - \left[ \frac{R' F}{2} \right] \tilde{\Psi} \non \\
& +  (\Upsilon^r)^{-1} \left[ \frac{D_r - \tilde{D}_r}{2} \right] \left[ \frac{C_+^R}{C_+^R - C_-^R} \right] \tilde{\Psi}_{\ul \xi} - \left[ \frac{R' \, \lambda}{2 \, \chi^2} \right] \tilde{\Psi}^3 \non \\
& + \left[ \frac{R'}{2 R^2} \right] \bigg( (\Upsilon^\theta)^{-1} \tilde{D}_\theta \tilde{\Psi}_\theta + \left[ \frac{1}{\sin^2\theta} \right] (\Upsilon^\phi)^{-1} \tilde{D}_\phi \tilde{\Psi}_\phi \bigg) \non \\
& + \tilde{\zeta} \left[ \frac{C_+^R}{\chi \, (C_+^R - C_-^R)} \right] \bigg( (\Upsilon^r)^{-1} D_r \tilde{\Psi} - \left[ \frac{\chi'}{\chi} \right] \tilde{\Psi} \non \\
& \left. + \left[ \frac{1}{C_+^R - C_-^R} \right] \tilde{\Psi}_{\ul \xi} - \left[ \frac{((C_+^R - C_-^R) R' + C_-^R)}{\chi \, C_+^R \, (C_+^R - C_-^R)} \right] \tilde{\Psi}_\xi \bigg) \right) \, , \non \\
\dot{\tilde{\Psi}}_{\underline{\xi}} = &\ \left[ C_+^R - C_-^R \right] \left( (\Upsilon^r)^{-1} \left[ \frac{D_r - \tilde{D}_r}{2} \right] \left[ \frac{C_-^R}{\chi (C_+^R - C_-^R)} \right] \tilde{\Psi}_\xi \right. \non \\
& - (\Upsilon^r)^{-1} \left[ \frac{D_r + \tilde{D}_r}{2} \right] \left[ \frac{C_+^R}{C_+^R - C_-^R} \right] \tilde{\Psi}_{\ul \xi} - \left[ \frac{R' \, F}{2} \right] \tilde{\Psi} \non \\
& + \left[ \frac{R'}{2 R^2} \right] \bigg( (\Upsilon^\theta)^{-1} \tilde{D}_\theta \tilde{\Psi}_\theta + \left[ \frac{1}{\sin^2\theta} \right] (\Upsilon^\phi)^{-1} \tilde{D}_\phi \tilde{\Psi}_\phi \bigg) \non \\
& - \left[ \frac{\chi' \, C_-^R}{\chi^2 \, (C_+^R - C_-^R)} \right] \tilde{\Psi}_\xi - \left[ \frac{R' \, \lambda}{2 \, \chi^2} \right] \tilde{\Psi}^3 \non \\
& + \tilde{\zeta} \left[ \frac{C_-^R}{\chi \, (C_+^R - C_-^R)} \right] \left( (\Upsilon^r)^{-1} D_r \tilde{\Psi} - \left[ \frac{\chi'}{\chi} \right] \tilde{\Psi} \right. \non \\
& \hspace*{-1.0em} \left. + \left[ \frac{1}{C_+^R - C_-^R} \right] \tilde{\Psi}_{\ul \xi} - \left[ \frac{((C_+^R - C_-^R) R' + C_-^R)}{\chi \, C_+^R \, (C_+^R - C_-^R)} \right] \tilde{\Psi}_\xi \right) \Bigg) \, , \non \\
\dot{\tilde{\Psi}}_\theta = &\ - \left[ \frac{1}{C_+^R - C_-^R} \right] \left( \left[ \frac{C_-^R}{\chi} \right] (\Upsilon^\theta)^{-1} D_\theta \tilde{\Psi}_\xi \right. \non \\
& - \left[ C_+^R \right] (\Upsilon^\theta)^{-1} D_\theta \tilde{\Psi}_{\ul \xi} \bigg) + \tilde{\zeta} \left[ \frac{1}{\chi} \right] \left( (\Upsilon^\theta)^{-1} D_\theta \tilde{\Psi} - \tilde{\Psi}_\theta \right) \, , \non \\
\dot{\tilde{\Psi}}_\phi = &\ - \left[ \frac{1}{C_+^R - C_-^R} \right] \left( \left[ \frac{C_-^R}{\chi} \right] (\Upsilon^\phi)^{-1} D_\phi \tilde{\Psi}_\xi \right. \non \\
& - \left[ C_+^R \right] (\Upsilon^\phi)^{-1} D_\phi \tilde{\Psi}_{\ul \xi} \bigg) + \tilde{\zeta} \left[ \frac{1}{\chi} \right] \left( (\Upsilon^\phi)^{-1} D_\phi \tilde{\Psi} - \tilde{\Psi}_\phi \right) \, ,
\end{align}
everywhere,
\begin{align}\label{eq:Discrete_EOM_bulk_z-axis}
\dot{\tilde{\Psi}} = &\ - \left[ \frac{1}{C_+^R - C_-^R} \right] \left( \left[ \frac{C_-^R}{\chi} \right] \tilde{\Psi}_\xi - \left[ C_+^R \right] \tilde{\Psi}_{\ul \xi} \right) \, , \non  \\
\dot{\tilde{\Psi}}_\xi = &\ \left[ \frac{\chi \, C_+^R \, (C_+^R - C_-^R)}{(C_+^R - C_-^R) R' + C_-^R} \right] \left( - \left[ \frac{\chi' \, C_+^R}{\chi \, (C_+^R - C_-^R)} \right] \tilde{\Psi}_{\ul \xi} \right. \non \\
& - (\Upsilon^r)^{-1} \left[ \frac{D_r + \tilde{D}_r}{2} \right] \left[ \frac{C_-^R}{\chi (C_+^R - C_-^R)} \right] \tilde{\Psi}_\xi \non \\
& +  (\Upsilon^r)^{-1} \left[ \frac{D_r - \tilde{D}_r}{2} \right] \left[ \frac{C_+^R}{C_+^R - C_-^R} \right] \tilde{\Psi}_{\ul \xi} - \left[ \frac{R' \, F}{2} \right] \tilde{\Psi} \non \\
& + \left[ \frac{R'}{R^2} \right] (\Upsilon^\theta)^{-1} D_\theta \tilde{\Psi}_{\theta (m=0)} - \left[ \frac{R' \, \lambda}{2 \, \chi^2} \right] \tilde{\Psi}^3 \non \\
& + \tilde{\zeta} \left[ \frac{C_+^R}{\chi \, (C_+^R - C_-^R)} \right] \bigg( (\Upsilon^r)^{-1} D_r \tilde{\Psi} - \left[ \frac{\chi'}{\chi} \right] \tilde{\Psi} \non \\
& \left. + \left[ \frac{1}{C_+^R - C_-^R} \right] \tilde{\Psi}_{\ul \xi} - \left[ \frac{((C_+^R - C_-^R) R' + C_-^R)}{\chi \, C_+^R \, (C_+^R - C_-^R)} \right] \tilde{\Psi}_\xi \bigg) \right) \, , \non \\
\dot{\tilde{\Psi}}_{\underline{\xi}} = &\ \left[ C_+^R - C_-^R \right] \left( (\Upsilon^r)^{-1} \left[ \frac{D_r - \tilde{D}_r}{2} \right] \left[ \frac{C_-^R}{\chi (C_+^R - C_-^R)} \right] \tilde{\Psi}_\xi \right. \non \\
& - (\Upsilon^r)^{-1} \left[ \frac{D_r + \tilde{D}_r}{2} \right] \left[ \frac{C_+^R}{C_+^R - C_-^R} \right] \tilde{\Psi}_{\ul \xi} - \left[ \frac{R' \, F}{2} \right] \tilde{\Psi} \non \\
& + \left[ \frac{R'}{R^2} \right] (\Upsilon^\theta)^{-1} D_\theta \tilde{\Psi}_{\theta (m=0)} - \left[ \frac{\chi' \, C_-^R}{\chi^2 \, (C_+^R - C_-^R)} \right] \tilde{\Psi}_\xi \non \\
& - \left[ \frac{R' \, \lambda}{2 \, \chi^2} \right] \tilde{\Psi}^3 + \tilde{\zeta} \left[ \frac{C_-^R}{\chi \, (C_+^R - C_-^R)} \right] \left( (\Upsilon^r)^{-1} D_r \tilde{\Psi} \right. \non \\
& + \left[ \frac{1}{C_+^R - C_-^R} \right] \tilde{\Psi}_{\ul \xi} - \left[ \frac{((C_+^R - C_-^R) R' + C_-^R)}{\chi \, C_+^R \, (C_+^R - C_-^R)} \right] \tilde{\Psi}_\xi \non \\
& \left. - \left[ \frac{\chi'}{\chi} \right] \tilde{\Psi} \right) \Bigg) \, , \non \\
\dot{\tilde{\Psi}}_\theta = &\ - \left[ \frac{1}{C_+^R - C_-^R} \right] \left( \left[ \frac{C_-^R}{\chi} \right] (\Upsilon^\theta)^{-1} D_\theta \tilde{\Psi}_\xi \right. \non \\
& - \left[ C_+^R \right] (\Upsilon^\theta)^{-1} D_\theta \tilde{\Psi}_{\ul \xi} \bigg) + \tilde{\zeta} \left[ \frac{1}{\chi} \right] \left( (\Upsilon^\theta)^{-1} D_\theta \tilde{\Psi} - \tilde{\Psi}_\theta \right) \, , \non \\
\dot{\tilde{\Psi}}_\phi = &\ 0 \, ,
\end{align}
on the~$z$-axis, and, for a regular centre
\begin{align}\label{eq:Discrete_EOM_origin}
\dot{\tilde{\Psi}} = &\ \frac{\tilde{\Psi}_\xi + \tilde{\Psi}_{\ul \xi}}{2} \, , \non  \\
\dot{\tilde{\Psi}}_\xi = &\ C_+^R \, \bigg( (\Upsilon^r)^{-1} D_r \left( 3 \, \tilde{\Psi}_{\xi (l=0)} + \frac{\tilde{\Psi}_\xi + \tilde{\Psi}_{\ul \xi}}{2} \right) - F \, \tilde{\Psi} \non \\
& - \lambda \, \tilde{\Psi}^3 \bigg) - \frac{\left( C_+^R \right)'}{2} \left( 6 \, \tilde{\Psi}_{\xi (l=0)} + \tilde{\Psi}_\xi - \tilde{\Psi}_{\ul \xi} \right) \non \\
& + \tilde{\zeta} \, \bigg( C_+^R \, (\Upsilon^r)^{-1} D_r \tilde{\Psi} - \frac{\tilde{\Psi}_\xi - \tilde{\Psi}_{\ul \xi}}{2} \bigg) \, , \non \\
\dot{\tilde{\Psi}}_{\underline{\xi}} = &\ C_+^R \, \bigg( (\Upsilon^r)^{-1} D_r \left( 3 \, \tilde{\Psi}_{\xi (l=0)} - \frac{\tilde{\Psi}_\xi + \tilde{\Psi}_{\ul \xi}}{2} \right) - F \, \Psi \non \\
& - \lambda \, \tilde{\Psi}^3 \bigg) - \frac{\left( C_+^R \right)'}{2} \left( 6 \, \tilde{\Psi}_{\xi (l=0)} - \tilde{\Psi}_\xi + \tilde{\Psi}_{\ul \xi} \right) \non \\
& - \tilde{\zeta} \, \bigg( C_+^R \, (\Upsilon^r)^{-1} D_r \tilde{\Psi} - \frac{\tilde{\Psi}_\xi - \tilde{\Psi}_{\ul \xi}}{2} \bigg) \, , \non \\
\dot{\tilde{\Psi}}_\theta = &\ 0 \, , \non \\
\dot{\tilde{\Psi}}_\phi = &\ 0 \, ,
\end{align}
at the origin. For a singular centre, equations at the horizon look like
\begin{align}\label{eq:Discrete_EOM_Horizon}
\dot{\tilde{\Psi}} = &\ \tilde{\Psi}_\xi \, , \non  \\
\dot{\tilde{\Psi}}_\xi = &\ (\Upsilon^r)^{-1} \left[ \frac{D_r - \tilde{D}_r}{2} \right] \left[ \frac{C_+^R}{C_+^R - C_-^R} \right] \tilde{\Psi}_{\ul \xi} - \left[ \frac{F}{2} \right] \tilde{\Psi} \non \\
& - (\Upsilon^r)^{-1} \left[ \frac{D_r + \tilde{D}_r}{2} \right] \left[ \frac{C_-^R}{\chi \, (C_+^R - C_-^R)} \right] \tilde{\Psi}_\xi - \left[ \frac{\lambda}{2} \right] \tilde{\Psi}^3 \non \\
& + \left[ \frac{1}{2 R_h^2} \right] \left( (\Upsilon^\theta)^{-1} \tilde{D}_\theta \tilde{\Psi}_\theta + \left[ \frac{1}{\sin^2\theta} \right] (\Upsilon^\phi)^{-1} \tilde{D}_\phi \tilde{\Psi}_\phi \right) \non \\
\dot{\tilde{\Psi}}_{\underline{\xi}} = &\ (\Upsilon^r)^{-1} \left[ \frac{D_r - \tilde{D}_r}{2} \right] \left[ \frac{C_-^R}{\chi (C_+^R - C_-^R)} \right] \tilde{\Psi}_\xi - \left[ \frac{F}{2} \right] \tilde{\Psi} \non \\
& - (\Upsilon^r)^{-1} \left[ \frac{D_r + \tilde{D}_r}{2} \right] \left[ \frac{C_+^R}{C_+^R - C_-^R} \right] \tilde{\Psi}_{\ul \xi} - \left[ \frac{\lambda}{2} \right] \tilde{\Psi}^3 \non \\
& + \left[ \frac{1}{2 R_h^2} \right] \left( (\Upsilon^\theta)^{-1} \tilde{D}_\theta \tilde{\Psi}_\theta + \left[ \frac{1}{\sin^2\theta} \right] (\Upsilon^\phi)^{-1} \tilde{D}_\phi \tilde{\Psi}_\phi \right) \non \\
& - \tilde{\zeta} \bigg( (\Upsilon^r)^{-1} D_r \tilde{\Psi} + \tilde{\Psi}_{\ul \xi} - \tilde{\Psi}_\xi \bigg) \, , \non \\
\dot{\tilde{\Psi}}_\theta = &\ (\Upsilon^\theta)^{-1} D_\theta \tilde{\Psi}_\xi + \tilde{\zeta} \left( (\Upsilon^\theta)^{-1} D_\theta \tilde{\Psi} - \tilde{\Psi}_\theta \right) \, , \non \\
\dot{\tilde{\Psi}}_\phi = &\ (\Upsilon^\phi)^{-1} D_\phi \tilde{\Psi}_\xi + \tilde{\zeta} \left( (\Upsilon^\phi)^{-1} D_\phi \tilde{\Psi} - \tilde{\Psi}_\phi \right) \, ,
\end{align}
everywhere, and
\begin{align}\label{eq:Discrete_EOM_Horizon_z-axis}
\dot{\tilde{\Psi}} = &\ \tilde{\Psi}_\xi \, , \non  \\
\dot{\tilde{\Psi}}_\xi = &\ (\Upsilon^r)^{-1} \left[ \frac{D_r - \tilde{D}_r}{2} \right] \left[ \frac{C_+^R}{C_+^R - C_-^R} \right] \tilde{\Psi}_{\ul \xi} - \left[ \frac{F}{2} \right] \tilde{\Psi} \non \\
& - (\Upsilon^r)^{-1} \left[ \frac{D_r + \tilde{D}_r}{2} \right] \left[ \frac{C_-^R}{\chi \, (C_+^R - C_-^R)} \right] \tilde{\Psi}_\xi - \left[ \frac{\lambda}{2} \right] \tilde{\Psi}^3 \non \\
& + \left[ \frac{1}{R_h^2} \right] (\Upsilon^\theta)^{-1} D_\theta \tilde{\Psi}_{\theta (m = 0)} \non \\
\dot{\tilde{\Psi}}_{\underline{\xi}} = &\ (\Upsilon^r)^{-1} \left[ \frac{D_r - \tilde{D}_r}{2} \right] \left[ \frac{C_-^R}{\chi (C_+^R - C_-^R)} \right] \tilde{\Psi}_\xi - \left[ \frac{F}{2} \right] \tilde{\Psi} \non \\
& - (\Upsilon^r)^{-1} \left[ \frac{D_r + \tilde{D}_r}{2} \right] \left[ \frac{C_+^R}{C_+^R - C_-^R} \right] \tilde{\Psi}_{\ul \xi} - \left[ \frac{\lambda}{2} \right] \tilde{\Psi}^3 \non \\
& + \left[ \frac{1}{R_h^2} \right] (\Upsilon^\theta)^{-1} D_\theta \tilde{\Psi}_{\theta (m = 0)} - \tilde{\zeta} \bigg( (\Upsilon^r)^{-1} D_r \tilde{\Psi} + \tilde{\Psi}_{\ul \xi} \non \\
& - \tilde{\Psi}_\xi \bigg) \, , \non \\
\dot{\tilde{\Psi}}_\theta = &\ (\Upsilon^\theta)^{-1} D_\theta \tilde{\Psi}_\xi + \tilde{\zeta} \left( (\Upsilon^\theta)^{-1} D_\theta \tilde{\Psi} - \tilde{\Psi}_\theta \right) \, , \non \\
\dot{\tilde{\Psi}}_\phi = &\ 0 \, ,
\end{align}
on the~$z$-axis.

Those at~$\mathscr{I}^+$, for~$n=2$, become
\begin{align}\label{eq:Discrete_EOM_scri}
\dot{\tilde{\Psi}} = &\ \frac{1}{2} \, \tilde{\Psi}_{\ul \xi} \, , \non  \\
\dot{\tilde{\Psi}}_\xi = &\ \frac{1}{2} \left( - \tilde{\Psi}_{\ul \xi} - \left[ \chi \, F \right] \, \tilde{\Psi} \right) \, , \non \\
\dot{\tilde{\Psi}}_{\underline{\xi}} = &\ (\Upsilon^r)^{-1} \left[ \frac{D_r - \tilde{D}_r}{2} \right] \left[ \frac{C_-^R}{\chi (C_+^R - C_-^R)} \right] \tilde{\Psi}_\xi - \left[ R' F \right] \tilde{\Psi} \non \\
& - (\Upsilon^r)^{-1} \left[ \frac{D_r + \tilde{D}_r}{2} \right] \left[ \frac{C_+^R}{C_+^R - C_-^R} \right] \tilde{\Psi}_{\ul \xi} + 2 \, \tilde{\Psi}_\xi \non \\
& + 2 \left( (\Upsilon^\theta)^{-1} \tilde{D}_\theta \tilde{\Psi}_\theta + \left[ \frac{1}{\sin^2\theta} \right] (\Upsilon^\phi)^{-1} \tilde{D}_\phi \tilde{\Psi}_\phi \right) \non \\
& - 2 \left[ \lambda \right] \tilde{\Psi}^3 + 2 \, \tilde{\zeta} \bigg( \tilde{\Psi} + \tilde{\Psi}_\xi \bigg) \, , \non \\
\dot{\tilde{\Psi}}_\theta = &\ \frac{1}{2} \, (\Upsilon^\theta)^{-1} D_\theta \tilde{\Psi}_{\ul \xi} \, , \non \\
\dot{\tilde{\Psi}}_\phi = &\ \frac{1}{2} \, (\Upsilon^\phi)^{-1} D_\phi \tilde{\Psi}_{\ul \xi} \, ,
\end{align}
everywhere, and
\begin{align}\label{eq:Discrete_EOM_z-axis_scri}
\dot{\tilde{\Psi}} = &\ \frac{1}{2} \, \tilde{\Psi}_{\ul \xi} \, , \non  \\
\dot{\tilde{\Psi}}_\xi = &\ - \frac{1}{2} \left( \tilde{\Psi}_{\ul \xi} + \left[ \chi \, F \right] \, \tilde{\Psi} \right) \, , \non \\
\dot{\tilde{\Psi}}_{\underline{\xi}} = &\ (\Upsilon^r)^{-1} \left[ \frac{D_r - \tilde{D}_r}{2} \right] \left[ \frac{C_-^R}{\chi (C_+^R - C_-^R)} \right] \tilde{\Psi}_\xi - \left[ R' F \right] \tilde{\Psi} \non \\
& - (\Upsilon^r)^{-1} \left[ \frac{D_r + \tilde{D}_r}{2} \right] \left[ \frac{C_+^R}{C_+^R - C_-^R} \right] \tilde{\Psi}_{\ul \xi} + 2 \, \tilde{\Psi}_\xi \non \\
& + 4 \, (\Upsilon^\theta)^{-1} D_\theta \tilde{\Psi}_{\theta (m = 0)} - 2 \left[ \lambda \right] \tilde{\Psi}^3 + 2 \, \tilde{\zeta} \bigg( \tilde{\Psi} + \tilde{\Psi}_\xi \bigg) \, , \non \\
\dot{\tilde{\Psi}}_\theta = &\ \frac{1}{2} \, (\Upsilon^\theta)^{-1} D_\theta \tilde{\Psi}_{\ul \xi} \, , \non \\
\dot{\tilde{\Psi}}_\phi = &\ 0 \, ,
\end{align}
on the~$z$-axis. We compute the~$m=0$ and~$l=0$ modes the same way we did in our previous work~\cite{GauRedKum26, Gau26}, essentially by taking the discrete versions of~\eqref{eq:m=0_mode} and~\eqref{eq:l=0_mode}. The~$m=0$ mode is extracted from the relation
\begin{align}\label{eq:Discrete_m=0_mode}
(\Psi_{m=0})_{IJK} = \frac{1}{2 \pi} \sum_{K'=0}^{N_\phi - 1} (\Upsilon^\phi)_{KK'} \Psi_{IJK'} \, ,
\end{align}
which requires that, for every grid point~$K$, located at $\phi_K$, there exists a grid point~$K + N_\phi/2$ located at~$\phi_K + \pi$, for~$\phi_K < \pi$, or~$K - N_\phi/2$, located at~$\phi_K - \pi$, for~$\phi_K \geq \pi$. This ensures that all modes with~$m \neq 0$ are properly canceled. Consequently, this condition necessitates that~$N_\phi$ be even.

Similarly, the~$l=0$ mode, extracted from the relation
\begin{align}\label{eq:Discrete_l=0_mode}
(\Psi_{l=0})_{IJK} = \frac{1}{4\pi} \sum_{\substack{J',J'' \\ =0}}^{N_\theta} \sum_{K'=0}^{N_\phi - 1} (\Upsilon^\theta)_{JJ'} \, (\Upsilon^\phi)_{KK'} \, [\sin\theta]_{J'J''} \, \Psi_{IJ''K'} \, ,
\end{align}
additionally requires that for every grid point~$J$, located at~$\theta_J$, there must be a grid point~$N_\theta - J$ located at~$\pi - \theta_J$. This guarantees that all modes with~$l>0$ are canceled appropriately. As a result, the modes~$\Psi_{m=0}$ are, independent of~$K$, while the mode~$\Psi_{l=0}$ is independent of both~$J$ and~$K$.

We derive the~SBP scheme for the case,~$\tilde{\zeta} = 0$, as the case~$\tilde{\zeta} = 1$ does not modify any~SBP relation, ref.~\cite{GauRedKum26, Gau26}. The Hamiltonian~\eqref{eq:Ham_hyp}, and so the symmetrizer~\eqref{eq:Symmetrizer_null_hyp_zeta} with~$\zeta = 0$, suggest a specific form of the discrete energy
\begin{align}\label{eq:Discrete_Energy_Norm}
\hat{E}(t) = &\ \frac{1}{2} \bigg( \tilde{\Psi}^T \, \Upsilon \, [F] \left[ \frac{R' \, R^2 \, \sin\theta}{\chi^2} \right] \tilde{\Psi} + \tilde{\Psi}_\theta^T \, \Upsilon \left[ \frac{R' \, \sin\theta}{\chi^2} \right] \tilde{\Psi}_\theta \non \\
& + \tilde{\Psi}_\xi^T \, \Upsilon \left[ \frac{- 2 \, C_-^R \, ((C_+^R - C_-^R) R' + C_-^R) \, R^2 \, \sin\theta}{C_+^R \, (C_+^R - C_-^R)^2 \, \chi^4} \right] \tilde{\Psi}_\xi \non \\
& + \tilde{\Psi}_{\ul \xi}^T \, \Upsilon \left[ \frac{2 \, C_+^R \, R^2 \, \sin\theta}{(C_+^R - C_-^R)^2 \, \chi^2} \right] \tilde{\Psi}_{\ul \xi} + \tilde{\Psi}_\phi^T \, \Upsilon \left[ \frac{R'}{\chi^2 \, \sin\theta} \right] \tilde{\Psi}_\phi \non \\
& + \frac{1}{2} \tilde{\Psi}^T \, \Upsilon \, [\lambda] \left[ \frac{R' \, R^2 \, \sin\theta}{\chi^4} \right] \tilde{\Psi}^3 \bigg) \, .
\end{align}
Taking the partial time derivative and substituting the EOMs \eqref{eq:Discrete_EOM_bulk} with~$\tilde{\zeta} = 0$, while utilizing the symmetric properties that arise from the diagonal nature of all operators in the grid space, we obtain
\begin{align}
\hspace*{-0.8em} \p_t \hat{E} = &\ \tilde{\Psi}_\xi^T \left[ \frac{C_-^R}{\chi (C_+^R - C_-^R)} \right]^T \Upsilon^\theta \, \Upsilon^\phi \left[ \frac{R^2 \, \sin\theta}{\chi^2} \right] \left[ \frac{D_r + \tilde{D}_r}{2} \right] \non \\
& \left[ \frac{C_-^R}{\chi (C_+^R - C_-^R)} \right] \tilde{\Psi}_\xi - \tilde{\Psi}_{\ul \xi}^T \left[ \frac{C_+^R}{C_+^R - C_-^R} \right]^T \Upsilon^\theta \, \Upsilon^\phi \non \\
& \left[ \frac{R^2 \, \sin\theta}{\chi^2} \right] \left[ \frac{D_r + \tilde{D}_r}{2} \right] \left[ \frac{C_+^R}{C_+^R - C_-^R} \right] \tilde{\Psi}_{\ul \xi} \non \\
& + \tilde{\Psi}_{\ul \xi}^T \left[ \frac{C_+^R}{C_+^R - C_-^R} \right]^T \Upsilon^\theta \, \Upsilon^\phi \left[ \frac{R^2 \, \sin\theta}{\chi^2} \right] \left[ \frac{D_r - \tilde{D}_r}{2} \right] \non \\
& \left[ \frac{C_-^R}{\chi (C_+^R - C_-^R)} \right] \tilde{\Psi}_\xi - \tilde{\Psi}_\xi^T \left[ \frac{C_-^R}{\chi (C_+^R - C_-^R)} \right]^T \Upsilon^\theta \, \Upsilon^\phi \non \\
& \left[ \frac{R^2 \, \sin\theta}{\chi^2} \right] \left[ \frac{D_r - \tilde{D}_r}{2} \right] \left[ \frac{C_+^R}{C_+^R - C_-^R} \right] \tilde{\Psi}_{\ul \xi} \non \\
& + \left( \tilde{\Psi}_{\ul \xi}^T \left[ \frac{C_+^R}{C_+^R - C_-^R} \right]^T - \tilde{\Psi}_\xi^T \left[ \frac{C_-^R}{\chi (C_+^R - C_-^R)} \right]^T \right) \non \\
& \Upsilon^r \, \Upsilon^\phi \left[ \frac{R' \, \sin\theta}{\chi^2} \right] \, \tilde{D}_\theta \tilde{\Psi}_\theta + \tilde{\Psi}_\theta^T \, \Upsilon^r \, \Upsilon^\phi \left[ \frac{R' \, \sin\theta}{\chi^2} \right] D_\theta \non \\
& \left( \left[ \frac{C_+^R}{C_+^R - C_-^R} \right] \tilde{\Psi}_{\ul \xi} - \left[ \frac{C_-^R}{\chi (C_+^R - C_-^R)} \right] \tilde{\Psi}_\xi \right) \non \\
& + \left( \tilde{\Psi}_{\ul \xi}^T \left[ \frac{C_+^R}{C_+^R - C_-^R} \right]^T - \tilde{\Psi}_\xi^T \left[ \frac{C_-^R}{\chi (C_+^R - C_-^R)} \right]^T \right) \non \\
& \hspace*{-1.0em} \Upsilon^r \, \Upsilon^\theta \left[ \frac{R'}{\chi^2 \, \sin\theta} \right] \, \tilde{D}_\phi \tilde{\Psi}_\phi + \tilde{\Psi}_\phi^T \, \Upsilon^r \, \Upsilon^\theta \left[ \frac{R'}{\chi^2 \, \sin\theta} \right] D_\phi \non \\
& \left( \left[ \frac{C_+^R}{C_+^R - C_-^R} \right] \tilde{\Psi}_{\ul \xi} - \left[ \frac{C_-^R}{\chi (C_+^R - C_-^R)} \right] \tilde{\Psi}_\xi \right) \, .
\end{align}
The~SBP scheme is derived by requiring that this expression matches a discrete version of~\eqref{eq:Edot_Bound_hyp} for the flux at the outer boundary. One possible ansatz is
\begin{align}\label{eq:Boundary_Matrix_Definition}
\hspace*{-0.8em} \p_t \hat{E} = &\ \tilde{\Psi}_\xi^T \left[ \frac{C_-^R}{\chi (C_+^R - C_-^R)} \right]^T \Upsilon^\theta \, \Upsilon^\phi \, \tilde{B} \left[ \frac{C_-^R}{\chi (C_+^R - C_-^R)} \right] \tilde{\Psi}_\xi \non \\
& - \tilde{\Psi}_{\ul \xi}^T \left[ \frac{C_+^R}{C_+^R - C_-^R} \right]^T \Upsilon^\theta \, \Upsilon^\phi \, \tilde{B} \left[ \frac{C_+^R}{C_+^R - C_-^R} \right] \tilde{\Psi}_{\ul \xi} \, .
\end{align}
Here,~$\tilde{B}$ is again the boundary matrix which is nontrivial only at the boundary points~\cite{GauVanHil21, GauRedKum26, Gau26}, taken to be at~$r = r_h$ and~$r = r_\mathscr{I}$. Without loss of generality, we can assume it to be symmetric
\begin{align}
\tilde{B}_{IJKI'J'K'} = \tilde{B}_{I'JKIJ'K'} = \tilde{B}_{IJ'KI'JKK'} = \tilde{B}_{IJK'I'J'K} \, .
\end{align}
Equating the two expressions above, one arrives at the following \textit{\textbf{summation-by-parts~(SBP)}} relations
\begin{align}\label{eq:SBP_Scheme}
& \left[ \frac{R^2 \sin\theta}{\chi^2} \right] \left[ \frac{D_r + \tilde{D}_r}{2} \right] + \left( \left[ \frac{R^2 \sin\theta}{\chi^2} \right] \left[ \frac{D_r + \tilde{D}_r}{2} \right] \right)^T \non \\
& = 2 \, \tilde{B} \, , \non \\
& \left[ \frac{R^2 \sin\theta}{\chi^2} \right] \left[ \frac{D_r - \tilde{D}_r}{2} \right] - \left( \left[ \frac{R^2 \sin\theta}{\chi^2} \right] \left[ \frac{D_r - \tilde{D}_r}{2} \right] \right)^T \non \\
& = 0 \, , \non \\
& \left[ \frac{R' \, \sin\theta}{\chi^2} \right] \tilde{D}_\theta + \left( \left[ \frac{R' \, \sin\theta}{\chi^2} \right] D_\theta \right)^T = 0 \, , \non \\
& \left[ \frac{R'}{\chi^2 \, \sin\theta} \right] \tilde{D}_\phi + \left( \left[ \frac{R'}{\chi^2 \, \sin\theta} \right] D_\phi \right)^T = 0 \, .
\end{align}
Here, we utilized the diagonality property of~$\Upsilon^r$,~$\Upsilon^\theta$,~$\Upsilon^\phi$, and of all the multiplicative operators to ensure that all these operators commute with each other. Furthermore, we used the fact that~$\Upsilon^\theta$ and~$\Upsilon^\phi$ are scalars along the~$\hat{r}$-direction, and so they commute with all radial~FD operators. The same property holds for~$\Upsilon^r$ and~$\Upsilon^\phi$ along the~$\hat{\theta}$-direction, and for~$\Upsilon^r$ and~$\Upsilon^\theta$ along the~$\hat{\phi}$-direction.

Interestingly, all these~SBP relations are the same as the ones obtained in~\cite{GauRedKum26, Gau26}, and so, we obtain the same relations between~$D_i$ and~$\tilde{D}_i$, which are summarised as follows.

As there is no~$\phi$-dependence in the operators multiplied to~$D_\phi$ or~$\tilde{D}_\phi$, the last equation in~\eqref{eq:SBP_Scheme} gives
\begin{align}
\tilde{D}_\phi = - D_\phi^T \, ,
\end{align}
which reduces to~$\tilde{D}_\phi = D_\phi$ whenever we choose~$D_\phi$ to be antisymmetric,~$(D_\phi)^T = - D_\phi$. This relation is consistent with the continuum limit~\eqref{eq:Tilded_Operators}, and this antisymmetry can be assured by choosing it to be a centred-grid~FD operator throughout the domain, as we did in~\cite{GauRedKum26, Gau26}.

As all the radial multiplicative operators are scalars along the~$\hat{\theta}$-direction, they commute with~$D_\theta$ and~$\tilde{D}_\theta$, reducing the third equation in~\eqref{eq:SBP_Scheme} to
\begin{align}\label{eq:Dtilde_theta}
\tilde{D}_\theta = - \left[ \frac{1}{\sin\theta} \right] D_\theta^T \bigg[ \sin\theta \bigg] \, ,
\end{align}
which again gives an operator relation consistent with the continuum limit~\eqref{eq:Tilded_Operators} whenever we choose~$\tilde{D}_\theta$ to be antisymmetric~$(D_\theta)^T = - D_\theta$,
\begin{align}\label{eq:Dtilde_theta_applied}
\tilde{D}_\theta = \left[ \frac{1}{\sin\theta} \right] D_\theta \bigg[ \sin\theta \bigg] \, .
\end{align}
As~$\tilde{\p}_\theta$, and so~$\tilde{D}_\theta$, do not appear in the equations on the~$z$-axis, cf.~\eqref{eq:hyp_NLWE_rescaled_FOR_null_Tilded_z-axis},~\eqref{eq:hyp_NLWE_rescaled_FOR_null_Tilded_scri_z-axis},~\eqref{eq:Discrete_EOM_bulk_z-axis} and~\eqref{eq:Discrete_EOM_z-axis_scri}, their singular behavior in that region does not pose any issues. 

The first two equations in~\eqref{eq:SBP_Scheme} give a single equation
\begin{align}\label{eq:SBP_Scheme_1}
\tilde{D}_r = - \left[ \frac{\chi^2}{R^2} \right] D_r^T \left[ \frac{R^2}{\chi^2} \right] + 2 \left[ \frac{\chi^2}{R^2 \, \sin\theta} \right] \tilde{B} \, ,
\end{align}
with two unknowns,~$\tilde{D}_r$ and~$\tilde{B}$. Here, we again used the fact that any angular operator will commute with all the radial ones, leading to the proper cancellations in the first term on the right.

We again define~$\tilde{D}_r$ by hand to ensure consistency with the continuum definition~\eqref{eq:Regular_Tilded_Operator}, as
\begin{align}\label{eq:Dtilde_r}
\tilde{D}_r \equiv \left[ \frac{\chi^2}{R^2} \right] D_r \left[ \frac{R^2}{\chi^2} \right] \, ,
\end{align}
and then define~$\tilde{B}$ from the above relation to obtain
\begin{align}\label{eq:Boundary_Matrix}
\tilde{B} = &\ \frac{1}{2} \, \left[ \frac{R^2 \, \sin\theta}{\chi^2} \right] \left[ \frac{\chi^2}{R^2} \right] (D_r + D_r^T) \left[ \frac{R^2}{\chi^2} \right] \non \\
= &\ \frac{1}{2} \, \left[ \sin\theta \right] (D_r + D_r^T) \left[ \frac{R^2}{\chi^2} \right] \non \\
= &\ \frac{1}{2} \, (D_r + D_r^T) \left[ \frac{R^2 \, \sin\theta}{\chi^2} \right] \, ,
\end{align}
as~$[\sin\theta]$ commutes with both~$D_r$ and~$D_r^T$. However, it is important to note that this definition does not yield a symmetric~$\tilde{B}$ unless the operator $D_r + D_r^T$ is diagonal. This condition is satisfied only when the accuracy of~$D_r$ is dropped at the boundary points. Nevertheless, we can ensure that this matrix vanishes in the bulk region by defining~$D_r$ to be antisymmetric in that region. We will see this result in the next subsection. 

With this definition of~$\tilde{B}$, the right sides of the first two equations in~\eqref{eq:SBP_Scheme} are replaced by~$\tilde{B}^T+\tilde{B}$ and~$\tilde{B}^T-\tilde{B}$, respectively. With a consistent discretization, both~$B^T+B$ and~$B^T-B$ will converge to the continuum limit at the desired accuracy.

The boundary matrix~$B$ in~\eqref{eq:Dtilde_Cauchy} can similarly be expressed in terms of the operators~$D_R$ and~$\tilde{D}_R$ as
\begin{align}\label{eq:Boundary_Matrix_Cauchy}
B = \frac{1}{2} \, (D_R + D_R^T) \left[ R^2 \, \sin\theta \right] \, ,
\end{align}
and similar results apply to the boundary matrix~$B$ as well. Since neigher~$\tilde{\p}_R$ nor~$\tilde{\p}_r$, and consequently~$\tilde{D}_R$ and~$\tilde{D}_r$, are present in the equations at the origin, their singular behavior at that point is not a concern.

\subsection{Discrete Operators and Stencils}\label{sec:Disc_Ops}

We will use finite-difference~(FD) methods with second-order accuracy, and use a centred grid to define all the~FD operators~$D_r$,~$D_\theta$ and~$D_\phi$ everywhere, except at the boundary points where~$D_r$ is defined using a one-sided stencil. For a function~$f_{IJK} \equiv f(r_I, \theta_J, \phi_K)$, these operators are defined as
\begin{align}\label{eq:Dr_Bulk}
\left( D_r f \right)_{I,J,K} = \frac{f_{I+1,J,K} - f_{I-1,J,K}}{2} \, ,
\end{align}
for~$I = 1, \ldots, N_r-1$, and~$\forall$ $J$ and~$K$,
\begin{align}\label{eq:Dtheta_Bulk}
\left( D_\theta f \right)_{I,J,K} = \frac{f_{I,J+1,K} - f_{I,J-1,K}}{2} \, ,
\end{align}
for~$J = 1, \ldots, N_\theta-1$, and~$\forall$ $I$ and~$K$, and,
\begin{align}\label{eq:Dphi}
\left( D_\phi f \right)_{I,J,K} = \frac{f_{I,J,K+1} - f_{I,J,K-1}}{2} \, ,
\end{align}
for~$K = 1, \ldots, N_\phi-1$, and~$\forall$ $I$ and~$J$.

As in previous work~\cite{GauRedKum26, Gau26}, we define these operators at the endpoints- specifically, at the origin ($r=0$) for a regular center, along the polar axis ($\theta=0$ and $\pi$), and at the branch points ($\phi=0$ and $2\pi$)- by virtually extending the grid across the domain and introducing ghost points in regions where~$r<0$ (for a regular center),~$\theta < 0$ and~$\theta > \pi$, and~$\phi < 0$ and~$\phi \geq 2\pi$, while maintaining the same grid widths~$\Delta r$, $\Delta \theta$ and $\Delta \phi$. We then populate these ghost points with grid functions according to the parity conditions outlined in \eqref{eq:Parity}, \eqref{eq:Parity_phi}, \eqref{eq:Parity_FOR_R_theta}, \eqref{eq:Parity_FOR_R_theta_m=0_l=0}, \eqref{eq:Parity_FOR_xi_R}, \eqref{eq:Parity_FOR_xi_R_m=0_l=0} and \eqref{eq:Parity_Chi}. For the given forms of~$\Upsilon^i$ in~\eqref{eq:Quadrature_diagonal}, we define these operators at the endpoints as
\begin{align}\label{eq:FD_Endpoints}
& \left( D_r f \right)_{0,J,K} = \frac{f_{1,J,K} - f_{-1,J,K}}{4} \, , \quad \forall \, J,K \, , \non \\
& \left( D_\theta f \right)_{I,0,K} = \frac{f_{I,1,K} - f_{I,-1,K}}{4} \, , \quad \forall \, I,K \, , \quad \textrm{and} \non \\
& \left( D_\theta f \right)_{I,N_\theta,K} = \frac{f_{I,N_\theta + 1,K} - f_{I,N_\theta - 1,K}}{4} \, , \quad \forall \, I,K \non \\
& \left( D_\phi f \right)_{I,J,0} = \frac{f_{I,J,1} - f_{I,J,-1}}{2} \, , \quad \forall \, I,J \, .
\end{align}
so that $(\Upsilon^r)^{-1} D_r$, $(\Upsilon^\theta)^{-1} D_\theta$ and $(\Upsilon^\phi)^{-1} D_\phi$ remain discrete approximations of $\p_r$, $\p_\theta$ and $\p_\phi$, respectively, at these points as well.

These definitions ensure that~$D_\phi$ and~$D_\theta$ are antisymmetric throughout the entire domain, which implies that~$\tilde{D}_\phi = D_\phi$, and~$\tilde{D}_\theta$ given by \eqref{eq:Dtilde_theta_applied}, while the operator~$D_r$ is antisymmetric in the bulk, resulting in~$\tilde{B}_{II'} = 0$ for~$0 < I,I' < N_r$, making it a proper boundary matrix.

Considering the domain of~$R$ in~$[R_e, R_o]$, with~$R_e >0$ if there is an inner boundary, the operator~$D_R$ can be constructed similarl to~$D_r$ throughout the domain. This results in the boundary matrix~$B$, which satisfies all the same properties as~$\tilde{B}$. We encourage the reader to verify this as an exercise.

As in our previous works~\cite{GauVanHil21, GauRedKum26, Gau26}, we define~$D_r$ at the boundary points, corresponding to~$r = r_h$, if there is an inner boundary, and at the outer boundary~$r = r_\mathscr{I}$, using an upwinding method. We introduce two types of stencils, which lead to the development of \textit{SBP-TEM} (for \textit{truncation-error-matching}) and \textit{SBP-Stable} schemes, as we describe below.

\subsubsection{SBP-TEM}\label{sec:SBP_TEM}

A thorough discussion of the~TEM property, which matches truncation errors at all grid points, is provided in~\cite{Pre02, GauVanHil21, GauRedKum26, Gau26}. Therefore, we directly construct~$D_r$ here satisfying this property at both of its boundary points. The truncation error associated with~$D_r$, as defined in~\eqref{eq:Dr_Bulk}, is computed to be
\begin{align}\label{eq:Truncation_Error_Bulk}
\left( (\Upsilon^r)^{-1} D_r f \right)_I = f'_I + \frac{(\Delta r)^2}{6} f'''_I + \frac{(\Delta r)^4}{5!} f_I^{(5)} + \ldots \, ,
\end{align}
for~$I = 1, \ldots, N_r -1$, suppressing the indices~$J$ and~$K$ for brevity. We define~$D_r$ at~$I = N_r$ as
\begin{align}\label{eq:DrNr_TEM}
\left( D_r f \right)_{N_r, J, K} = &\ \frac{1}{4} \, \bigl( f_{N_r-4, J, K} - 5 \, f_{N_r-3, J, K} + 10 \, f_{N_r-2, J, K} \non \\
& - 11 \, f_{N_r-1, J, K} + 5 \, f_{N_r, J, K} \bigl) \, ,
\end{align}
for all~$J$ and~$K$, so that the resulting series expansion satisfies with~\eqref{eq:Truncation_Error_Bulk} up to order~$(\Delta r)^3$. If~$r_h = 0$,~$D_r$ at~$I = 0$ is defined as in~\eqref{eq:FD_Endpoints}, and the above expansion also holds at~$I = 0$. For~$r_h > 0$, we define~$D_r$ at~$I = 0$ as
\begin{align}\label{eq:Dr0_TEM}
\left( D_r f \right)_{0, J, K} = &\ \frac{1}{4} \, \bigl( - 5 \, f_{0, J, K} + 11 \, f_{1, J, K} - 10 \, f_{2, J, K} \non \\
& + 5 \, f_{3, J, K} - \, f_{4, J, K} \bigl) \, .
\end{align}
The resulting boundary matrix becomes
\begin{widetext}
\begin{align}
\tilde{B} = \left( \begin{array}{cccccccccccccc}
-\frac{5 \tilde{W}_0}{4} & \frac{9 \tilde{W}_1}{8} & -\frac{5 \tilde{W}_2}{4} & \frac{5 \tilde{W}_3}{8} & -\frac{\tilde{W}_4}{8} & 0 & \ldots & 0 & 0 & 0 & 0 & 0 & 0 \\
\frac{9 \tilde{W}_0}{8} & 0 & 0 & 0 & 0 & 0 & \ldots & 0 & 0 & 0 & 0 & 0 & 0 \\
-\frac{5 \tilde{W}_0}{4} & 0 & 0 & 0 & 0 & 0 & \ldots & 0 & 0 & 0 & 0 & 0 & 0 \\
\frac{5 \tilde{W}_0}{8} & 0 & 0 & 0 & 0 & 0 & \ldots & 0 & 0 & 0 & 0 & 0 & 0 \\
-\frac{\tilde{W}_0}{8} & 0 & 0 & 0 & 0 & 0 & \ldots & 0 & 0 & 0 & 0 & 0 & 0 \\
0 & 0 & 0 & 0 & 0 & 0 & \ldots & 0 & 0 & 0 & 0 & 0 & 0 \\
. & . & . & . & . & . & \ldots & . & . & . & . & . & . \\
. & . & . & . & . & . & \ldots & . & . & . & . & . & . \\
. & . & . & . & . & . & \ldots & . & . & . & . & . & . \\
0 & 0 & 0 & 0 & 0 & 0 & \ldots & 0 & 0 & 0 & 0 & 0 & 0 \\
0 & 0 & 0 & 0 & 0 & 0 & \ldots & 0 & 0 & 0 & 0 & 0 & \frac{\tilde{W}_{N_r}}{8} \\
0 & 0 & 0 & 0 & 0 & 0 & \ldots & 0 & 0 & 0 & 0 & 0 & -\frac{5 \tilde{W}_{N_r}}{8} \\
0 & 0 & 0 & 0 & 0 & 0 & \ldots & 0 & 0 & 0 & 0 & 0 & \frac{5 \tilde{W}_{N_r}}{4} \\
0 & 0 & 0 & 0 & 0 & 0 & \ldots & 0 & 0 & 0 & 0 & 0 & -\frac{9 \tilde{W}_{N_r}}{8} \\
0 & 0 & 0 & 0 & 0 & 0 & \ldots & 0 & \frac{\tilde{W}_{N_r-4}}{8} & -\frac{5 \tilde{W}_{N_r-3}}{8} & \frac{5 \tilde{W}_{N_r-2}}{4} & -\frac{9 \tilde{W}_{N_r-1}}{8} & \frac{5 \tilde{W}_{N_r}}{4}
\end{array} \right) \, ,
\end{align}
\end{widetext}
which is nontrivial in the first row and first column in their first~$5$ entries, and in the last row and the last column in their last~$5$ entries. Here, we define
\begin{align}
\tilde{W}_I \equiv \left[ \frac{R^2 \, \sin\theta}{\chi^2} \right]_{I,I} \, , \quad \forall \, J, K \, .
\end{align}
with the operator on the right having the diagonal representation \eqref{eq:Discrete_Coefficients}, with the indices~$J, J', K, K'$ suppressed.

As before~\cite{GauVanHil21, GauRedKum26, Gau26}, the resulting boundary matrix is neither diagonal nor positive definite in its symmetric part. This leads to a positive~$\dot{\hat{E}}(t)$ whenever the states associated with positive influx from the boundaries dominate over the others. However, there is only one eigenstate corresponding to a positive influx of energy from the outer boundary, and similarly, only one eigenvector relates to a positive influx from the inner boundary, if an inner boundary exists at the horizon. Both of these states are associated with highly noisy data near the boundaries, which is unphysical and can be addressed by introducing dissipation. In any case, the resulting flux at the boundaries approaches the continuum limit~\eqref{eq:Flux_horizon_scri} with second-order accuracy. For more details, see~\cite{GauVanHil21}.

\subsubsection{SBP-Stable}\label{sec:SBP_Stable}

Here, we choose to make~$\tilde{B}$ diagonal over preserving the accuracy of the~$D_r$ at the boundary points. With second-order accuracy in the bulk, this leads to defining
\begin{align}\label{eq:Dr_Stable_O}
(D_r f)_{N_r,J,K} = \frac{f_{N_r,J,K} - f_{N_r-1,J,K}}{2} \, , 
\end{align}
and, if there is an inner boundary,
\begin{align}\label{eq:Dr_Stable_I}
(D_r f)_{0,J,K} = \frac{f_{1,J,K} - f_{0,J,K}}{2} \, , 
\end{align}
for all~$J$ and~$K$, giving the following boundary matrix
\begin{align}
B = {\rm diag}(-\tilde{W}_0/2, 0, \ldots, 0, \tilde{W}_{N_r}/2) \, ,
\end{align}
which satisfies all the equations in~\eqref{eq:SBP_Scheme} identically. When the inner boundary is located at the horizon and the outer boundary is at~$\mathscr{I}^+$, this scheme guarantees that~$\dot{\hat{E}}(t)$ remains negative semi-definite for all times~$t$. Additionally, the discrete fluxes at both the horizon and at~$\mathscr{I}^+$ take the same form as the continuum expression provided in~\eqref{eq:Flux_horizon_scri}.

\subsection{Constraint Damping}\label{sec:Constraints}

We observe in~\eqref{eq:NLWE_FOR_Constraint_damping} that the only equations governing the~FOR constraint evolution $C_{i'}(T) = C_{i'}(0) \, e^{-\zeta \, T}$ are those arising from the definition of the~FOR variables~\eqref{eq:FOR_TR_comps}- specifically, the equations for~$\psi, \psi_R, \psi_\theta$ and~$\psi_\phi$. The equation for~$\psi_T$, which originates from the second-order system~\eqref{eq:Wave_Eq} does not play any role in this evolution. Therefore, we expect that our results will be consistent with those in the Minkowski case~\cite{GauRedKum26, Gau26}, even though the final expressions for these constraints are now modified.

The discrete~FOR constraints associated with our system \eqref{eq:Discrete_EOM_bulk} are now
\begin{align}
\hat{C}_r \equiv &\ \bigg( (\Upsilon^r)^{-1} D_r \tilde{\Psi} - \left[ \frac{\chi'}{\chi} \right] \tilde{\Psi} + \left[ \frac{1}{C_+^R - C_-^R} \right] \tilde{\Psi}_{\ul \xi} \non \\
& - \left[ \frac{((C_+^R - C_-^R) R' + C_-^R)}{\chi \, C_+^R \, (C_+^R - C_-^R)} \right] \tilde{\Psi}_\xi \bigg) \, , \non \\
\hat{C}_{\theta} \equiv &\ \Upsilon_{\theta}^{-1}D_{\theta}\tilde{\Psi} - \tilde{\Psi}_{\theta} \, , \quad
\hat{C}_{\phi} \equiv \Upsilon_{\phi}^{-1}D_{\phi}\tilde{\Psi} - \tilde{\Psi}_{\phi} \, ,
\end{align}
and the discrete~EOMs~\eqref{eq:Discrete_EOM_bulk} again give $\dot{\hat{C}}_i = - \zeta \, \hat{C}_i$, leading to the solution $\hat{C}_i (t) = \hat{C}_i (0) \, e^{-\zeta \, t}$, as in the continuum case. Taking~$\tilde{\zeta} = 0$ again leads to the solution $\hat{C}(t) = \hat{C}(0)$, for all~$t$.

The discrete constraints~$\hat{C}_i$ differ from the continuum ones~$C_i$ in the order of accuracy of the discretization scheme, which, in our case, is second-order in the bulk, and at the boundary for the~SBP-TEM discretization,
\begin{align}
& \hat{C}_r (t) = C_r (t) + O((\Delta r)^2) \, , \non \\
& \hat{C}_\theta (t) = C_\theta (t) + O((\Delta \theta)^2) \, , \non \\
& \hat{C}_\phi (t) = C_\phi (t) + O((\Delta \phi)^2) \, .
\end{align}
and first-order at the boundary in the case of an~SBP-Stable scheme. Therefore, the discrete constraints are generally violated for a continuum constraint satisfying~ID. However, this discrepancy diminishes with increasing resolution. It is important to note that the constraint damping terms damp the discrete constraints, and not the continuum ones. But this is the best we can do numerically.

\subsection{Dissipation}\label{sec:Dissipation}

Introducing artificial dissipation involves addressing three key questions:
\begin{enumerate}
\item Which equations should be augmented with the artificial dissipative terms, and on which variable should they act?
\item How to introduce artificial dissipation in the equations?
\item How to construct a dissipation operator in the given choice of coordinates?
\end{enumerate}
In our study~\cite{GauRedKum26}, we concluded that the only equation requiring augmentation with artificial dissipation is the~$\Psi_T$ equation, and it should only act on the variable~$\psi_T$. This is because it is the only equation derived from the original second-order equation~\eqref{eq:Wave_Eq}. Additionally,~$\Psi_T$ is the only variable that can introduce numerical noise to other variables through their equations of motion (EOMs)~\eqref{eq:Discrete_EOM_Cauchy_FOR}. The modification does not impact the FOR constraint evolutions for the reasons outlined in Sec.~\ref{sec:Constraints}.

Eq.~\eqref{eq:Discrete_EOM_Cauchy_FOR} and the energy~\eqref{eq:Discrete_Energy_TR_Cauchy} suggest that eq.~\eqref{eq:Discrete_EOM_Cauchy_FOR} should be modified to
\begin{align}\label{eq:Discrete_EOM_Cauchy_FOR_Dissipation}
& \dot{\Psi} = \cdots \, , \quad
\dot{\Psi}_T = \cdots + \left[ \frac{C_+^R - C_-^R}{2} \right] Q \, \Psi_T \, , \quad
\dot{\Psi}_R = \cdots \, , \non \\
& \dot{\Psi}_\theta = \cdots \, , \quad
\dot{\Psi}_\phi = \cdots \, ,
\end{align}
which modifies~$\dot{\hat{E}}(T)$ to
\begin{align}\label{eq:E-Dot_TR_Cauchy_Diss}
\dot{\hat{E}}(T) = &\ \cdots + \frac{1}{2} \, \Psi_T^T \, \bar{\Upsilon} \left[ R^2 \, \sin\theta \right] Q \, \Psi_T \, ,
\end{align}
where the ellipses~`$\cdots$' denote all the terms coming from the continuum expressions, given in eqs.~\eqref{eq:Discrete_EOM_Cauchy_FOR} and~\eqref{eq:Discrete_E-Dot_TR_Cauchy}. This introduces the following modification to our final system \eqref{eq:Discrete_EOM_bulk}
\begin{align}\label{eq:Discrete_EOM_Diss_bulk}
\dot{\tilde{\Psi}}_\xi = &\ \cdots + \frac{1}{2} \left[ \frac{\chi \, C_+^R \, (C_+^R - C_-^R)}{(C_+^R - C_-^R) R' + C_-^R} \right] \tilde{Q} \bigg( \left[ \frac{C_+^R}{C_+^R - C_-^R} \right] \tilde{\Psi}_{\ul \xi} \non \\
& - \left[ \frac{C_-^R}{\chi (C_+^R - C_-^R)} \right] \tilde{\Psi}_\xi \bigg) \, , \non \\
\dot{\tilde{\Psi}}_{\underline{\xi}} = &\ \cdots + \left[ \frac{C_+^R - C_-^R}{2} \right] \tilde{Q} \bigg( \left[ \frac{C_+^R}{C_+^R - C_-^R} \right] \tilde{\Psi}_{\ul \xi} \non \\
& - \left[ \frac{C_-^R}{\chi (C_+^R - C_-^R)} \right] \tilde{\Psi}_\xi \bigg) \, ,
\end{align}
which modifies~$\dot{\hat{E}}(t)$ to
\begin{align}
\dot{\hat{E}}(t) = \cdots + \tilde{\Psi}_T^T \, \Upsilon \left[ \frac{R^2 \sin\theta}{\chi^2} \right] \tilde{Q} \, \tilde{\Psi}_T \, ,
\end{align}
where
\begin{align}
\tilde{\Psi}_T \equiv \left[ \frac{C_+^R}{C_+^R - C_-^R} \right] \tilde{\Psi}_{\ul \xi} - \left[ \frac{C_-^R}{\chi (C_+^R - C_-^R)} \right] \tilde{\Psi}_\xi \, ,
\end{align}
and
\begin{align}
\tilde{Q} \equiv \left[ R' \, \chi \right] Q \left[ \frac{1}{\chi} \right]
\end{align}
is a reqularized dissipation operator on hyperboloidal slices, which should remain~$O(1)$ everywhere~\cite{GauRedKum26}. This answers the second question.

In our previous work~\cite{GauRedKum26}, we provided a comprehensive description of how to construct a dissipation operator. Initially, we outlined a method to incorporate boundary points into the definition of dissipation, ensuring that it meets the dissipative property in the standard $L^2$ norm for SBP-TEM and SBP-Stable discretizations. Following that, we defined dissipation in curvilinear coordinates, which also satisfies the dissipative property in energy norms. These dissipation operators turned out to be simply the generalizations of the standard Kreiss-Oliger dissipation operator~\cite{GusKreOli95, KreOli73, KreLor89}  adapted to these coordinates and norms.

Essentially, the overall idea was to define dissipation in terms of the powers of the regularized Laplacian operator~$\tilde{\nabla}^2$ on the underlying manifolds. Since this operator is not Lorentz invariant and the dissipation disappears in the continuum limit, we have the flexibility to define it differently on different manifolds. On the spatial slices $\Sigma_t$, we can define $\tilde{\nabla}^2$ as
\begin{align}
\tilde{\nabla}^2 \psi \equiv \tilde{\p}_i \left( \tilde{\gamma}^{ij} \p_j \right) \psi \, .
\end{align}
where~$\tilde{\gamma}^{(n)ij}$ represents a regularised metric on~$\Sigma_t$, which can be defined by hand. For simplicity, we choose $\tilde{\gamma}^{(n)ij} =$ diag$\left( 1, 1/r^2, 1/(r^2 \sin^2 \theta) \right)$ in our case. The overall construction is then similar to the one given in~\cite{GauRedKum26}.

To summarize, we concluded in~\cite{GauRedKum26} that the operator~$\tilde{Q}$ consists of three dissipation components:~$\tilde{Q}_r$,~$\tilde{Q}_\theta$, and~$\tilde{Q}_\phi$, each corresponding to the~$\hat{r}$,~$\hat{\theta}$, and~$\hat{\phi}$ directions, respectively. These components are defined in terms of the Laplacians on the spatial slice~$\Sigma_t$, the unit sphere~$\mathbb{S}^2$, and the unit circle~$\mathbb{S}^1$, respectively. With second-order accuracy, these operators can be defined to be discrete approximations of
\begin{align}
& - \left( \tilde{\p}_r \, \p_r + \frac{1}{r^2} \left( \tilde{\p}_\theta \, \p_\theta + \frac{1}{\sin^2\theta} \, \p_\phi^2 \right) \right)^2 \, , \non \\
& - \left(\tilde{\p}_\theta \, \p_\theta + \frac{1}{\sin^2\theta} \, \p_\phi^2 \right)^2 \, , \quad \textrm{and} \quad - \p_\phi^4 \, .
\end{align}
To ensure dimensional consistency, these operators are multiplied by $a_r \, (\Delta r)^3$, $a_\theta \, (\Delta \theta)^3/r$, and $a_\phi \, (\Delta \phi)^3/(r \, \sin\theta)$, respectively. Consequently, all these dissipative terms vanish at the third order, with~$a_r$,~$a_\theta$, and~$a_\phi$ serving as the dissipation parameters along the respective directions. The coefficients~$1/r$ and~$1/(r \, \sin\theta)$ further ensure that higher~$l$ modes are suppressed more strongly near the origin, while higher~$m$ modes face significant suppression both near the origin and along the~$z$-axis. A comprehensive discussion on how to discretize these operators in the~SBP-TEM and~SBP-Stabe schemes can be found in~\cite{GauRedKum26}.

Finally, we emphasize that while it is permissible to add dissipative terms to the remaining equations, doing so is unnecessary. Furthermore, incorporating dissipative terms into the temporal part of the~EOMs and adding constraint damping to their spatial part endows the overall modification with the structure of a~$4$-vector.

\subsection{Time Integration}\label{sec:Time_Int}

We utilize the standard fourth-order Runge-Kutta (RK4) time integrator, as in our previous works~\cite{GauRedKum26, Gau26}. However, defining
\begin{align}
r_m \equiv \left\lbrace \begin{array}{cc}
\Delta r \, , & \textrm{whenever} \quad r_h = 0 \, , \\
r_h \, , & \textrm{whenever} \quad r_h > 0 \, ,
\end{array} \right.
\end{align}
the Courant-Friedrichs-Lewy~(CFL) condition is now given by
\begin{align}
\Delta t = &\ \mathcal{CFL} \times \min \left( \Delta r_I, r_m \, \Delta\theta_J, r_m \, \sin(\Delta \theta_J) \, \Delta\phi_K \right) \non \\
= &\ \mathcal{CFL} \times \min \left( \frac{1}{N_r}, \frac{\pi \, r_m}{N_\theta}, \frac{2\pi \, r_m}{N_\phi} \sin \left( \frac{\pi}{N_\theta} \right) \right) \, .
\end{align}
where $\mathcal{CFL}$ represents the~CFL parameter. Here,~$\Delta t$ is the time step, and for our uniform grid, we have $\Delta r = 1/N_r$, $\Delta\theta = \pi/N_\theta$ and~$\Delta\phi = 2\pi/N_\phi$. For $r_h = 0$, $\pi/N_\theta << 1$ and $2\pi/N_\phi < 1$,
\begin{align}
& \min \left( \frac{1}{N_r}, \frac{\pi \, r_m}{N_\theta}, \frac{2\pi \, r_m}{N_\phi} \sin \left( \frac{\pi}{N_\theta} \right) \right) = \frac{2\pi \, \Delta r}{N_\phi} \sin \left( \frac{\pi}{N_\theta} \right) \non \\
& = \frac{2\pi}{N_r \, N_\phi} \sin \left( \frac{\pi}{N_\theta} \right) \approx \frac{2\pi^2}{N_r \, N_\theta \, N_\phi} \, ,
\end{align}
and so,~$\Delta t$ reduces cubically with increasing resolution. However, for~$r_h > 0$,
\begin{align}
& \hspace*{-1.0em} \min \left( \tfrac{1}{N_r}, \tfrac{\pi \, r_m}{N_\theta}, \tfrac{2\pi \, r_m}{N_\phi} \sin \left( \tfrac{\pi}{N_\theta} \right) \right)= \frac{1}{N_r} \textrm{, for, } N_r > \tfrac{N_\theta N_\phi}{2 \pi^2 r_h} \, ,
\end{align}
which implies that the required~$\Delta t$ will decrease linearly with increasing resolution, provided that~$N_r$ is sufficiently large. For~$(N_\theta, N_\phi) = (8, 16)$ and~$r_h = 2$, this condition is satisfied for~$N_r > 3$, and for~$(N_\theta, N_\phi) = (64, 128)$, it requires~$N_r > 207$,  which are considerably lower than the values we will employ in our numerical implementation.

\begin{figure}[!thbp]
\centering
\includegraphics[scale=1.1]{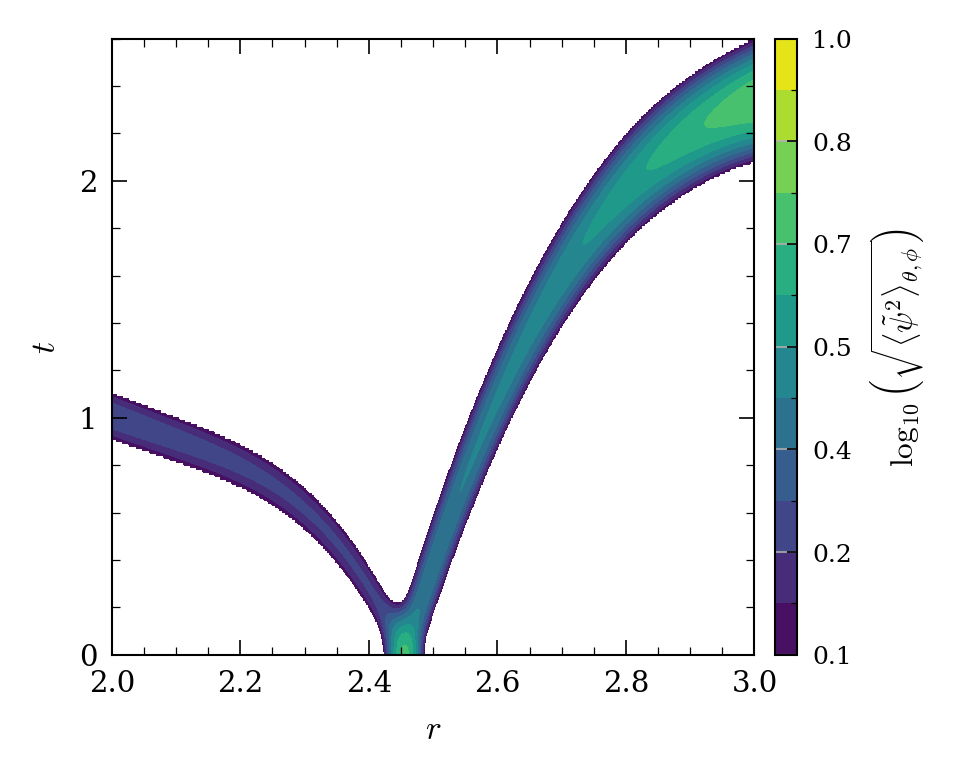}
\caption{Contour plot illustrating the ingoing and outgoing coordinate lightspeeds on the hyperboloidal slices constructed in sec. \ref{sec:Hyp_slices}. It demonstrates the splitting of a narrow pulse of the scalar field $\psi$ satisfying the~LWE, with a time-symmetric~ID, $\dot{\psi} = 0$, into ingoing and outgoing components. These components propagate from the centre of the domain towards the horizon, situated at $r = 2$ here, and $\mathscr{I}^+$, located at $r = 3$, respectively. The plot is truncated at low amplitudes for clarity.}
\label{fig:Contour_TEM}
\end{figure}

\section{Numerical Implementation and Results}\label{sec:Numerics}

We present all our numerical experiments on a Schwarzschild background using the horizon-penetrating coordinates. These coordinates are associated with the coordinate lightspeeds given in eq. \eqref{eq:SSKS}, which align with our gauge choice \eqref{eq:Horizon_Parameters} at the horizon, and reduces the system~\eqref{eq:Discrete_EOM_bulk}-\eqref{eq:Discrete_EOM_z-axis_scri} to a much simpler form. We will use the rescaling~\eqref{eq:Chi_natural} for all our purposes, which simplifies~$\tilde{\p}_r$ to the form presented in eq.~\eqref{eq:Regular_Tilded_Operator_simple}. Repeating similar experiments on other backgrounds in the class characterised by \eqref{eq:Inv_Metric_Sph_Symm_Stat}-\eqref{eq:Sph_Symm_Stat} will follow similarly. One such example is Reissner-Nordstr\"{o}m.

We test both our SBP-TEM and SBP-Stable schemes empirically for the linear cases,~$F = 0$ and $F = m^2$, both with~$\lambda = 0$, and then with the nonlinear case~$\lambda = 1$, with~$F = 0$, in eq.~\eqref{eq:Wave_Eq}. In these tests, we evaluate stability, energy evolution, convergence, and long-time behavior of the solutions at $\mathscr{I}^+$. Although we tested our scheme for different values of the compactification parameters~$n$ and~$s_\mathscr{I}$ defined in~\eqref{eq:Compactification}, we present our results only for the case~$n = 2$ and~$s_\mathscr{I} = 1$. All other cases give qualitatively similar results.

We work with~$\mathcal{CFL}$ in the range~$1 - 2.5$ depending on the specific requirements. In a Schwarzschild background,~$r_h = 2M > 0$, with~$M$ representing the black hole mass, and the origin, which is a singular point, is excluded from the domain. For all our purposes, we take~$M = 1$ unless mentioned otherwise.

\begin{figure}[!htbp]
\centering
\includegraphics[width=1.0\linewidth]{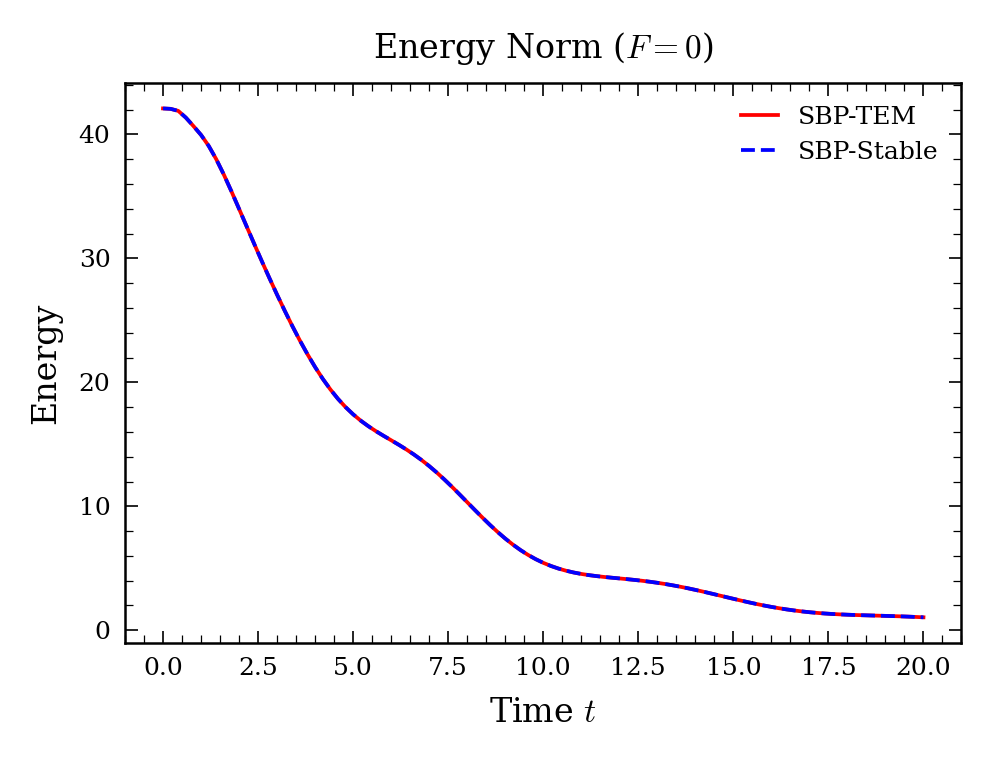}
\caption{Energy over time for the scalar field~$\psi$ satisfying the LWE~\eqref{eq:Wave_Eq}, with~$F = \lambda = 0$, from the~ID~\eqref{eq:psi_ID_00_20_22}, with~$a = 1$, $\sigma = 1$ and~$R_c = R_h = 2M = 2$. Both~SBP schemes show consistent results for long times. Energy decreases over a prolonged period because of the scattering due to curvature.}
\label{fig:energy_vs_t}
\end{figure}

As in the Minkowski case~\cite{GauRedKum26}, all our numerical evolutions stay stable even without dissipation,~$a_r = a_\theta = a_\phi = 0$. This stability is guaranteed from the proofs provided in the preceding sections. Since the origin is not included in the domain, and there is no explicit~$\phi$-dependence in any of the terms in the equations, we do not observe any numerical noise along the radial direction in the~SBP-TEM scheme, as well as along the azimuthal direction in both schemes. However, a small amount of numerical noise does occur along the~$\hat{\theta}$-direction due to a coordinate singularity on the~$z$-axis. Furthermore, we observe some noise along the radial direction at~$\mathscr{I}^+$ in the~SBP-Stable scheme. Both of these noises can be eliminated by introducing artificial dissipations~$\tilde{Q}_\theta$ and~$\tilde{Q}_r$, respectively, as defined in sec~\ref{sec:Dissipation}. Interestingly, very small amount of dissipation is required to remove these noises, with~$a_i \approx O(10^{-3})$, in both schemes.

For all the numerical results presented here, we use the~ID corresponding to the distribution
\begin{align}\label{eq:psi_ID_00_20_22}
& \psi(t = 0) = a \, e^{-\frac{(R- R_c)^2}{\sigma^2}} (1 + R^2 (\cos^2\theta - \sin^2\theta \, \sin(2\phi))) \, , \non \\
& \psi_T (t = 0) = 0 \, ,
\end{align}
with~$a = \sigma = 1$, and~$R_c = R_h$ unless stated otherwise. The~ID of the~FOR variables can be generated from their definitions~\eqref{eq:FOR_xi_comps} and~\eqref{eq:FOR_TR_comps} along with the rescalings~\eqref{eq:Rescaled_FOR_null_comps}, in the above distributions.

\begin{figure*}[!htbp]
\centering
\includegraphics[width=1.0\linewidth]{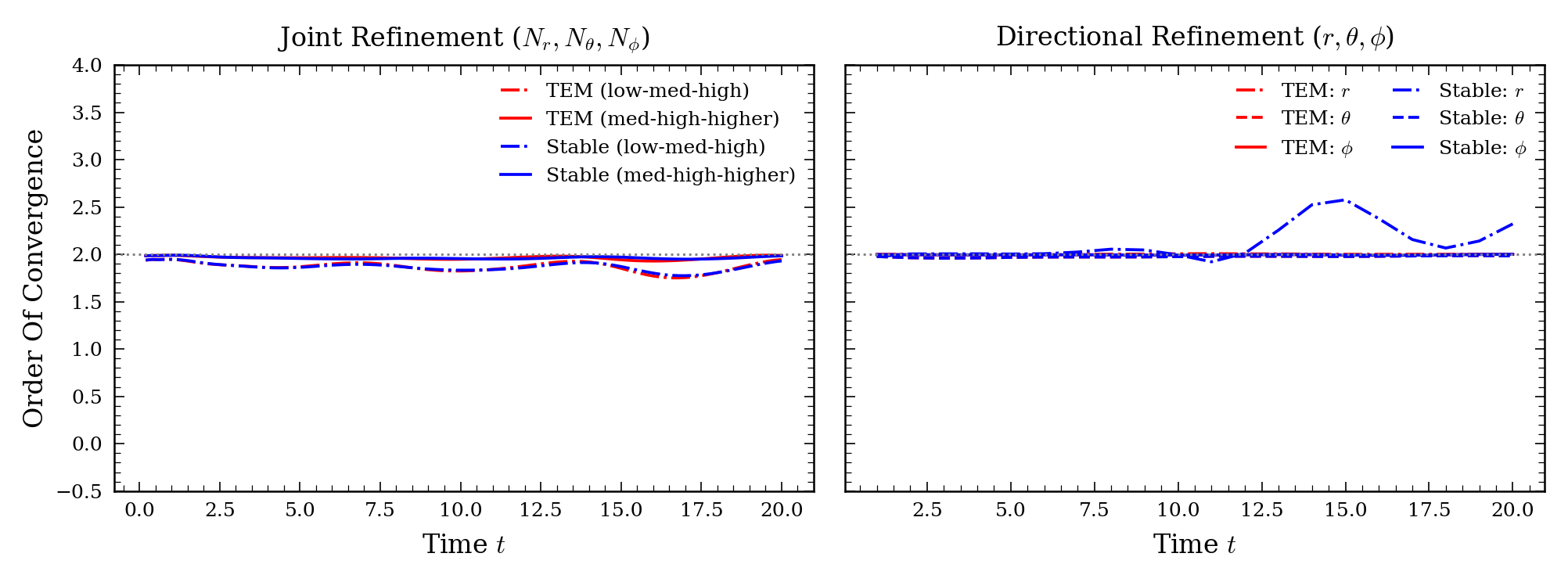}
\caption{Convergence order over time in the energy norm, both in~SBP-TEM and~SBP-Stable schemes, for the case~$F = \lambda = 0$ in~\eqref{eq:Wave_Eq}, and the~ID~\eqref{eq:psi_ID_00_20_22} with~$a = 1$, $\sigma = 1$, $R_c = R_h = 2M = 2$. \emph{Left panel}: When the resolution is increased uniformly along all directions. \emph{Right panel}: When it is increased along each coordinate direction separately.}
\label{fig:norm_conv_TEM_Stable}
\end{figure*}

\begin{figure*}[!htbp]
\centering
\includegraphics[width=\textwidth]{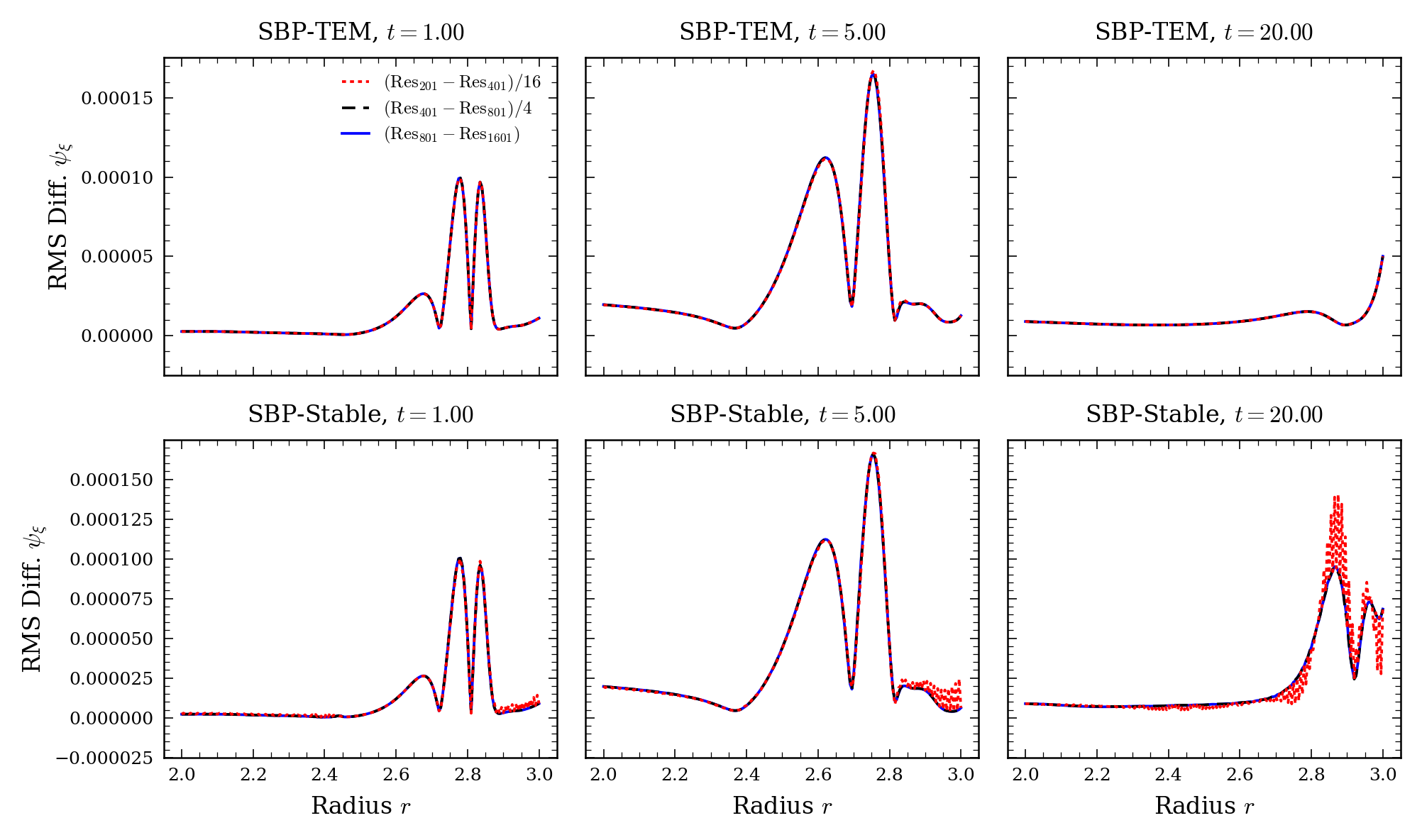}
\caption{Pointwise convergence along~$\hat{r}$ for $\tilde{\psi}_{\ul \xi}$, integrated over~$\mathbb{S}^2$, in both SBP schemes, at various times.}
\label{fig:r_convergence_psim}
\end{figure*}

\subsection{Linear Wave Equation, $F=0$, $\lambda = 0$}\label{sec:F=0}

Fig.~\ref{fig:Contour_TEM} provides a basic visualization of the ingoing and outgoing radial lightspeeds in hyperboloidal coordinates, derived in sec.~\ref{sec:Hyp_slices}, which transition from~$-1$ and~$0$ at the horizon to~$0$ and~$1$ at~$\mathscr{I}^+$, respectively. This figure shows the propagation of a narrow pulse in the~ID~\eqref{eq:psi_ID_00_20_22} with~$a = 1$,~$\sigma = 0.04$, and~$r_c = 2.5$ in the domain. Due to time symmetry,~$\psi_T = 0$, this pulse splits equally into ingoing and outgoing components, which eventually reach the horizon and~$\mathscr{I}^+$, respectively, and then exit the domain forever.

\begin{figure*}[!htbp]
\centering
\includegraphics[width=\textwidth]{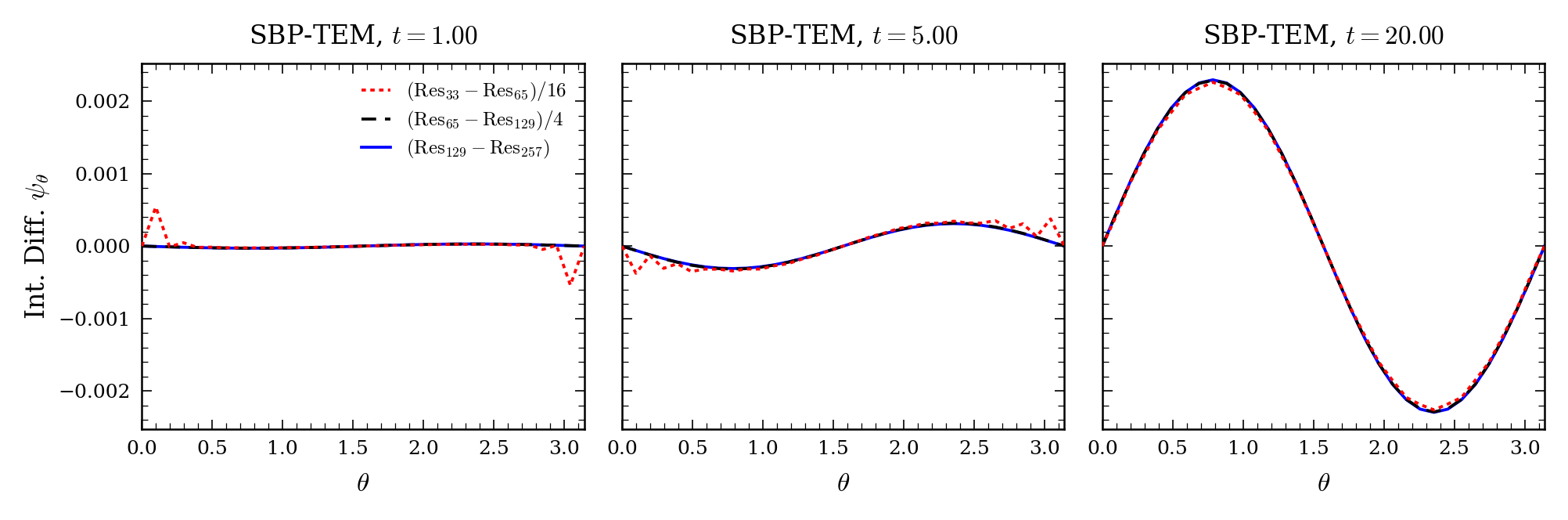}
\includegraphics[width=\textwidth]{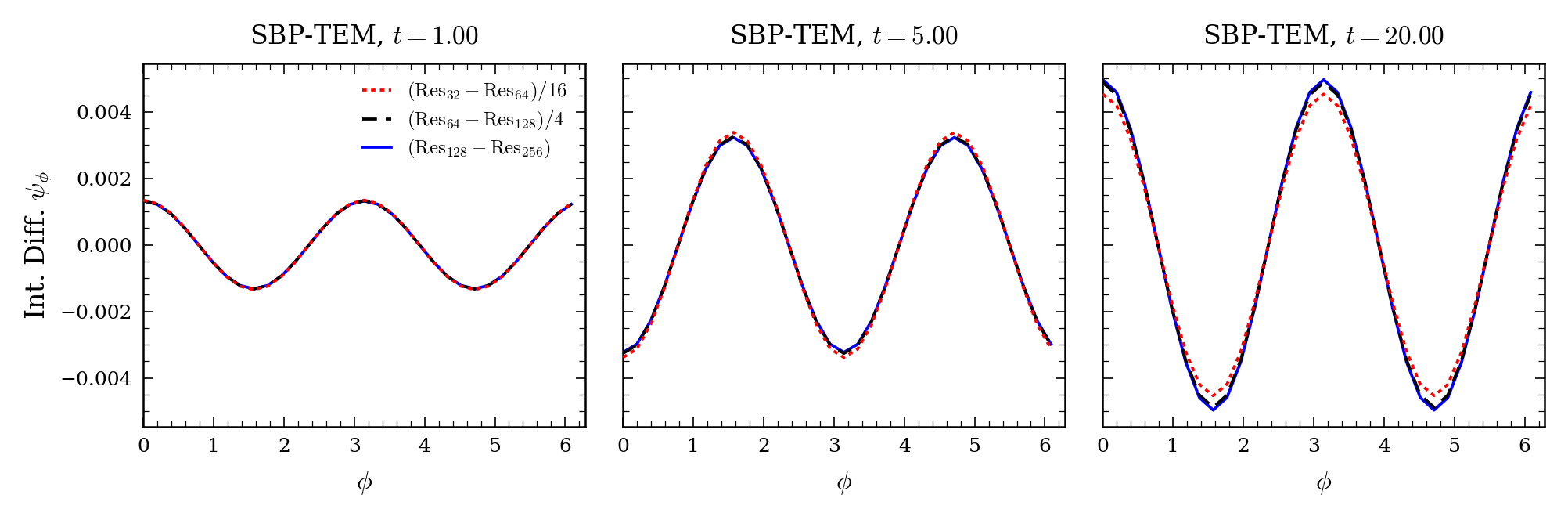}
\caption{Pointwise convergence of~$\tilde{\psi}_{\theta}$ along~$\hat{\theta}$, integrated over~$r$ and~$\phi$, and of~$\tilde{\psi}_\phi$ along~$\hat{\phi}$ integrated over$r$ and~$\theta$, in the~SBP-TEM scheme. Similar results are obtained from the~SBP-Stable scheme. The plots indicate a reasonable convergence along~$\hat{\theta}$, despite coordinate singularities on the polar axis, and a perfect convergence along~$\hat{\phi}$, at the second order across the domain.}
\label{fig:theta_convergence_psitheta}
\end{figure*}

The contour plot shows the region in the~$(t,r)$-plane where the integral~$\int |\tilde{\psi}|^2 \sin\theta \, d\theta \, d\phi$ exceeds the value $10^{\frac{1}{10}}$, with the color bands displaying the magnitude of this integral on a log scale. Although there is ``scattering due to curvature'' inside this ``smeared lightcone'', as suggested in~\cite{DeWBre60}, the cut-off removes this scattered signal to make this lightcone look prominent. The plot shows no numerical noise reflected from the boundaries of the domain at the resolution of~$(N_r, N_\theta, N_\phi) = (800, 8, 16)$.

The above results are also consistent with the energy evolution depicted in Fig.~\ref{fig:energy_vs_t}, which was derived from the ID \eqref{eq:psi_ID_00_20_22}, with~$a = 1$,~$\sigma = 1$ and~$R_c = R_h$. Here, we note that the total energy decreases in a single burst, as there is no reflection from the boundaries. However, the decrease occurs over an extended period. This behavior contrasts with the Minkowski case~\cite{GauVanHil21, GauRedKum26, Gau26}, where the signal reaches~$\mathscr{I}^+$ in two bursts, and leaves the domain by~$t = 2$. This prolonged decay is attributed to the scattering due to curvature mentioned above. Additionally, this plot demonstrates strong agreement between the SBP-TEM and SBP-Stable discretizations, at the resolution of~$(N_r, N_\theta, N_\phi) = (400,64,128)$.

\begin{figure*}[!htbp]
\centering
\includegraphics[width=1.0\linewidth]{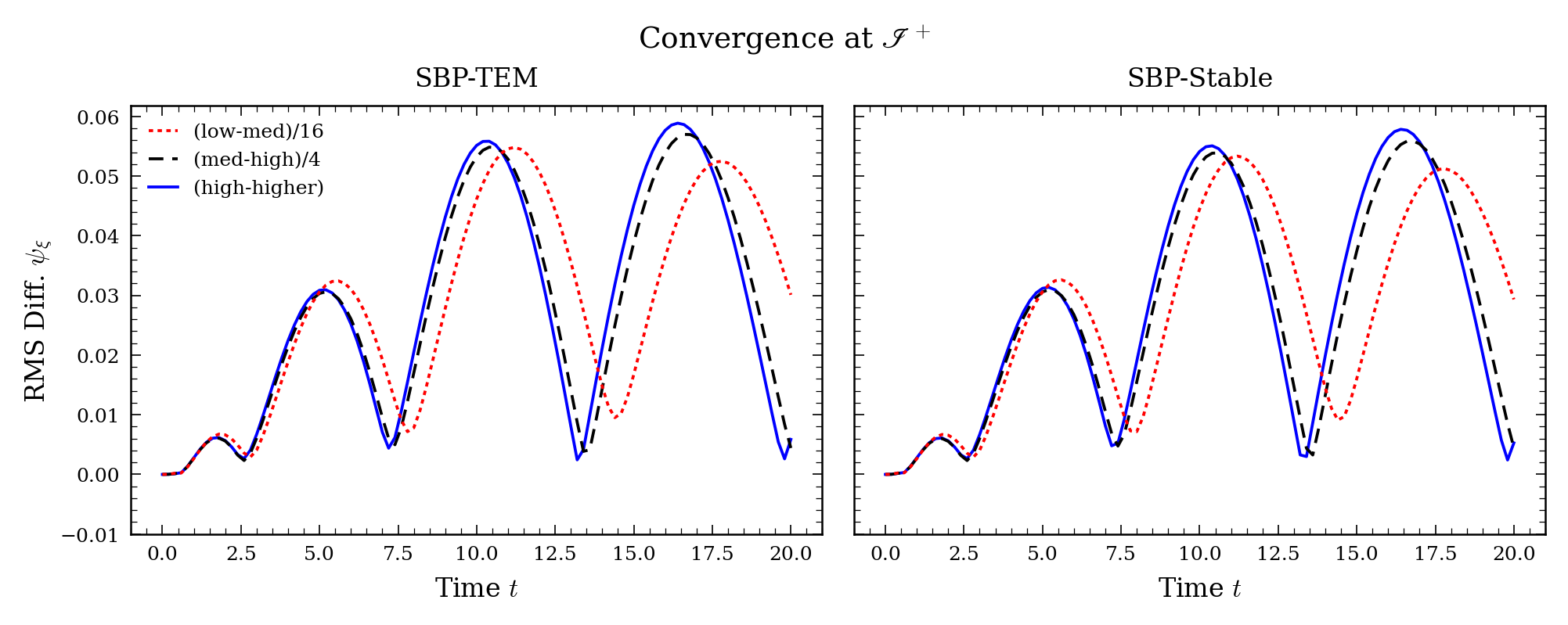}
\caption{Convergence at $\mathscr{I}^+$ of $\tilde{\psi}_-$ integrated over~$\mathbb{S}^2$ in both~SBP schemes, shows perfect second-order convergence over time.}
\label{fig:scri_convergence_psiminus}
\end{figure*}

\begin{figure*}[!htbp]
\centering
\includegraphics[width=1.0\linewidth]{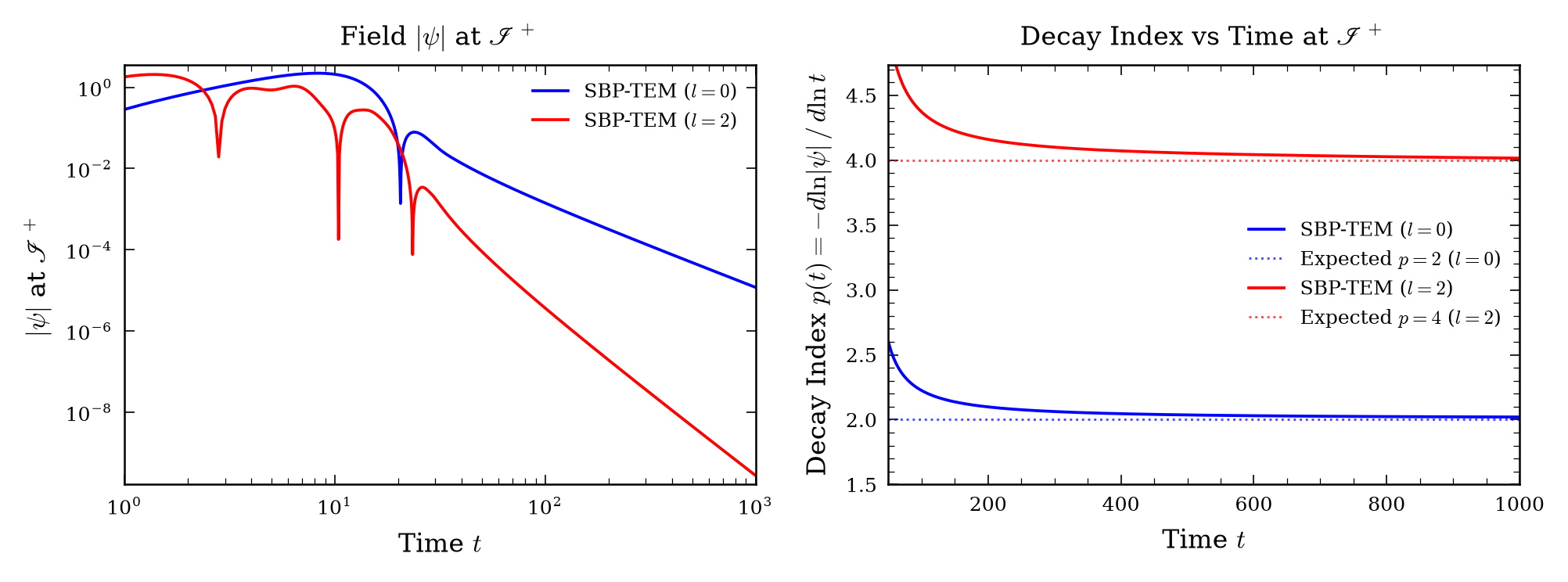}
\caption{Late-time tails at~$\mathscr{I}^+$ of the scalar field~$\psi$ satisfying the~LWE~\eqref{eq:Wave_Eq}, with~$F = \lambda = 0$, on a Schwarzschild background, presented for the~$l=0$ and~$l=2$ modes in a $\log-\log$ scale. In each case, the late-time signal clearly exhibits consistency with the Prices' law~\cite{Pri72}.}
\label{fig:late_time_tail_F=0}
\end{figure*}
 
The only sources of numerical noise in our setup are a decline in the accuracy at the boundary points in the~SBP-Stable scheme and the coordinate singularity on the~$z$-axis. As the origin, which was a major source of numerical noise in the Minkowski case~\cite{GauVanHil21, GauRedKum26, Gau26}, is not a part of the domain, most of the signal looks clean even without dissipation, even at the resolution of~$(N_r, N_\theta, N_\phi) = (50, 8, 16)$. All convergence plots with a small amount of dissipation look similar to those in the Minkowski case~\cite{GauRedKum26, Gau26}, and so we do not present them here again. However, we present the same tests without dissipation.

As usual, we compute norm convergence in the energy norm~\eqref{eq:Discrete_Energy_Norm} and pointwise convergence using the conventional methods, all explained in~\cite{GauRedKum26}. The left panel of Fig.~\ref{fig:norm_conv_TEM_Stable} shows perfect second-order convergence in the energy norm, with the base resolution of~$(N_r, N_\theta, N_\phi) = (50, 8, 16)$. This resolution is subsequently doubled in all directions at each refinement level. Notably, both the SBP-TEM and SBP-Stable schemes exhibit similar behavior, and we do not observe big wiggles in the plot as we did in~\cite{GauRedKum26, Gau26}. This finding suggests that those oscillations resulted from dissipation, which operates at a third order of accuracy. In the SBP-Stable scheme, a higher level of radial dissipation is required, which, unlike in the SBP-TEM case, is also active at the outer boundary. Consequently, more oscillations were observed in the norm convergence of the SBP-Stable scheme in~\cite{GauRedKum26, Gau26}. Fig~\ref{fig:norm_conv_TEM_Stable} was generated from the~ID~\eqref{eq:psi_ID_00_20_22}, with $a = 1$,~$\sigma = 1$ and~$r_c = r_h = 2M = 2$.

The right panel of~Fig.~\ref{fig:norm_conv_TEM_Stable} shows the same norm convergence, but with increased resolution in the individual directions. The base resolutions used to generate the norm convergence plots for~$\hat{r}$,~$\hat{\theta}$ and~$\hat{\phi}$ are $(N_r, N_\theta, N_\phi) = (200, 8, 16)$, $(200, 32, 32)$ and $(201, 8, 32)$, respectively, for both SBP schemes. We observe a perfect second-order convergence along~$\hat{r}$ in the~SBP-TEM case and along~$\hat{\theta}$ and~$\hat{\phi}$ in all cases. In the SBP-Stable scheme, there is some wiggle in the~$\hat{r}$ direction; however, the left panel indicates that the associated errors are negligible compared to those along the angular directions.

We demonstrate pointwise convergence along~$\hat{r}$,~$\hat{\theta}$ and $\hat{\phi}$ in Figs.~\ref{fig:r_convergence_psim} and~\ref{fig:theta_convergence_psitheta}, respectively, using the same data used to generate the right panel of~Fig~\ref{fig:norm_conv_TEM_Stable}. To generate the radial pointwise convergence, the errors are integrated over~$\mathbb{S}^2$. The plots show a perfect second-order convergence in the~SBP-TEM scheme, while a very good second-order convergence with some numerical noise near~$\mathscr{I}^+$ in the~SBP-Stable scheme, for~$\tilde{\psi}_-$. We obtain a similar behaviour in all the variables.

Pointwise convergence along the~$\hat{\theta}$ and~$\hat{\phi}$ directions is obtained similarly, but integrated over~$r$ and~$\phi$, and~$r$ and~$\theta$, respectively. Since the two SBP schemes differ only in the definition of~$D_r$ at the boundaries, keeping everything else the same, both schemes give the same result along~$\hat{\theta}$ and~$\hat{\phi}$, and so, we only present results from the~SBP-TEM scheme. We achieve an excellent second-order convergence along these directions, as demonstrated in Figs.~\ref{fig:theta_convergence_psitheta}.

Fig.~\ref{fig:scri_convergence_psiminus} illustrates the convergence of~$\tilde{\psi}_-$ at~$\mathscr{I}^+$, using the same data presented in the left panel of~Fig~\ref{fig:norm_conv_TEM_Stable}, which has been square-integrated over~$\mathbb{S}^2$. Notably, we observe a perfect second-order convergence in both SBP schemes, with a small deviation in the low resolution curve, due to a low base resolution of~$(N_r, N_\theta, N_\phi) = (50, 8, 16)$. All variables display a similar behavior.

Finally, we investigate the late-time behavior of the signal at $\mathscr{I}^+$. As these simulations need to run for very long times, and require high resolution and spectral accuracy to extract these late-time tails in~$3$D~\cite{ZenKid10, Rin25}, we resort to perform such simulations only in~$1$D. Specifically, we test the predictions of Prices' law~\cite{Pri72} for the~$l=0$ and~$l=2$ modes, which we generate from the~ID
\begin{align}\label{eq:psi_ID_l=0}
& \psi(t = 0) = a \, e^{-\frac{(R- R_c)^2}{\sigma^2}} \, , \quad \psi_T (t = 0) = 0 \, ,
\end{align}
with $M=0.25, a = 1$, $\sigma = 1$ and $r_c = r_h = 2M = 2$. Additionally, we carry out these simulations at the resolution of $N_r = 12800$ using the~SBP-TEM scheme. Fig.~\ref{fig:late_time_tail_F=0} illustrates that these modes exhibit decay rates of~$t^{-2}$ and~$t^{-4}$, respectively, which is consistent with the predicted rates of~$t^{-(l+2)}$ at~$\mathscr{I}^+$.

However, due to a decline in numerical accuracy at~$\mathscr{I}^+$ and the need to incorporate radial dissipation, which actively removes the numerical noise near~$\mathscr{I}^+$, the SBP-Stable schemes are unable to produce these tails accurately. Therefore, we do not present them here.

\subsection{Massive Klein-Gordon, $F=m^2$, $\lambda = 0$}\label{sec:F=m^2}

The issue of singularity at~$\mathscr{I}^+$ remains the same as in the Minkowski case~\cite{GauVanHil21, GauRedKum26, Gau26}, and so, the same fall-off property in the~ID towards~$\mathscr{I}^+$ is required. This requirement ensures that the solution exhibits the fall-off behaviour of the~ID towards~$\mathscr{I}^+$ for all times~\cite{Kla93, Win88}, giving a vanishing flux at~$\mathscr{I}^+$. Based on these results, one can use the~ID~\eqref{eq:psi_ID_00_20_22}, which falls-off faster than any inverse power of~$R$, and, thereby, ensures that the mass terms in the~EOMs and the energy norm vanish at~$\mathscr{I}^+$, allowing us to rewrite the EOMs at~$\mathscr{I}^+$ to
\begin{align}\label{eq:Discrete_MKG_EOM_scri}
\dot{\tilde{\Psi}} = &\ 0 \, , \quad
\dot{\tilde{\Psi}}_\xi = 0 \, , \quad
\dot{\tilde{\Psi}}_\theta = 0 \, , \quad
\dot{\tilde{\Psi}}_\phi = 0 \, , \non \\
\dot{\tilde{\Psi}}_{\underline{\xi}} = &\ (\Upsilon^r)^{-1} \left[ \frac{D_r - \tilde{D}_r}{2} \right] \left[ \frac{C_-^R}{\chi (C_+^R - C_-^R)} \right] \tilde{\Psi}_\xi \non \\
& - (\Upsilon^r)^{-1} \left[ \frac{D_r + \tilde{D}_r}{2} \right] \left[ \frac{C_+^R}{C_+^R - C_-^R} \right] \tilde{\Psi}_{\ul \xi} \, .
\end{align}

\begin{figure}[!thbp]
\centering
\includegraphics[width=1.0\linewidth]{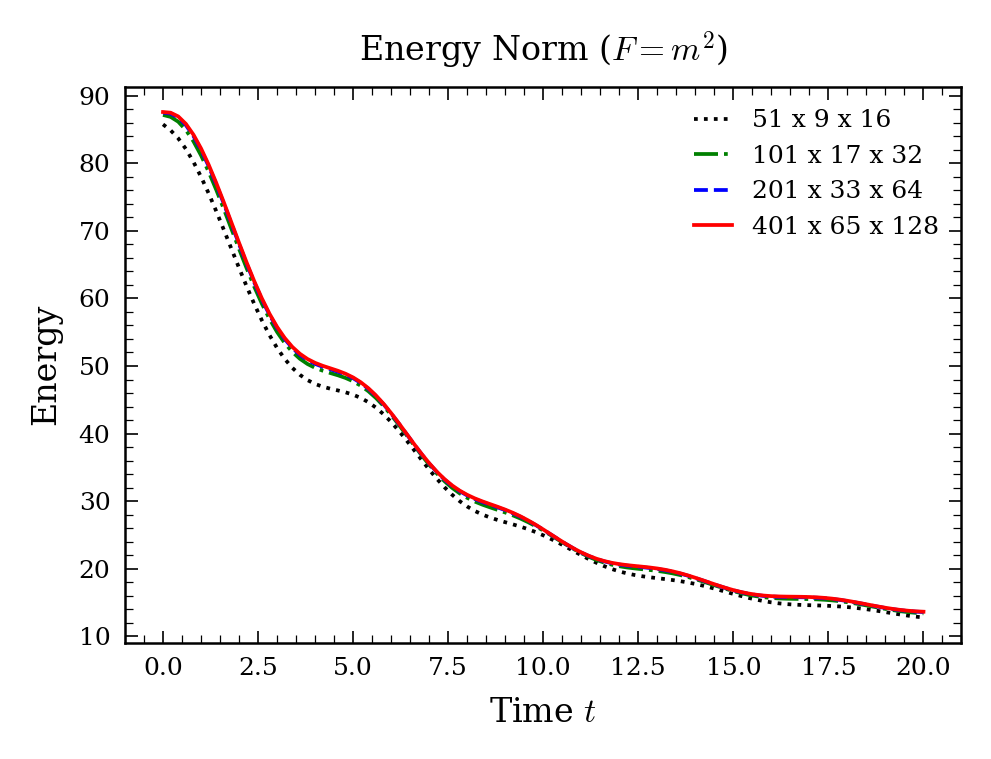}
\caption{Discrete energy over time on hyperboloidal slices for the massive field, obtained from the~SBP-Stable scheme with zero artificial dissipation. The presence of a horizon causes this energy to decrease over time.}
\label{fig:m2_energy_norm_zero_dissipation}
\end{figure}

As before, we evolve this system only in the~SBP-Stable scheme, as the SBP-TEM scheme is no longer capable of ensuring stable evolutions. The operators~$D_r$ and~$\tilde{D}_r$ are redefined at~$\mathscr{I}^+$ to be
\begin{align}\label{eq:MKG_Dr_Scri}
(D_r f)_{N_r, J, K} & \equiv -\frac{f_{N_r-1, J, K}}{2} \, , \quad \textrm{and,} \non \\
(\tilde{D}_r f)_{N_r, J, K} & \equiv - \left( \frac{\chi^2}{2 R^2} \right)_{N_r} \left( \frac{R^2}{\chi^2} \right)_{N_r-1} \, f_{N_r-1, J, K} \non \\
& = - \frac{r^2_{N_r-1} \, f_{N_r-1, J, K}}{2 \, r^2_{N_r}} \, .
\end{align}
These modifications give a vanishing discrete flux at~$\mathscr{I}^+$ without breaking the~SBP scheme. However, we now have a nonzero flux at the horizon, resulting in an overall negative~$\dot{E}$ in this case, as illustrated in Fig.~\ref{fig:m2_energy_norm_zero_dissipation}.

All numerical results, such as numerical stability, despite singularity at~$\mathscr{I}^+$, non-convergence along the radial direction, and perfect convergence along the angular directions, are consistent with those presented in~\cite{GauRedKum26, Gau26} and align with the Lax-Equivalence theorem~\cite{Tho95}. Therefore, we will not present these results again here. However, different radial modes for each spherical harmonic now couple to each other both due to the curvature and the potential term~$F \psi$.

Despite the lack of convergence along the radial direction, Fig.~\ref{fig:m2_energy_norm_zero_dissipation} demonstrates that the discrete energies approach a limiting value with increasing resolution. These plots are generated from the~ID~\eqref{eq:psi_ID_00_20_22} at various resolutions, starting with $(N_r, N_\theta, N_\phi) = (50, 8, 16)$, and doubling all these numbers with each refinement.

\begin{figure*}[!htbp]
\centering
\includegraphics[width=1.0\linewidth]{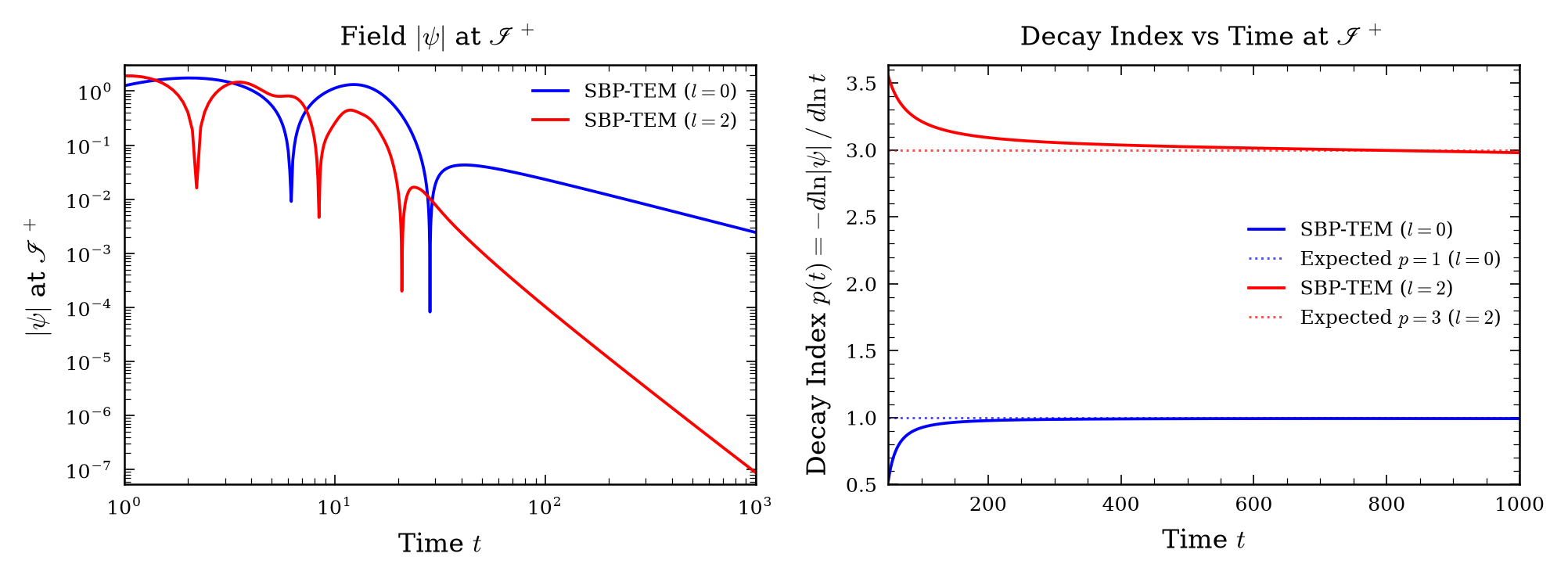}
\caption{Late-time tails at~$\mathscr{I}^+$ of the scalar field~$\psi$ satisfying the~NLWE~\eqref{eq:Wave_Eq}, with~$F = 0$ and $\lambda = 1$, on a Schwarzschild background. These plots are presented for the~$l=0$ and~$l=2$ modes in a $\log-\log$ scale. In each case, the late-time signal clearly exhibits a power law behavior, with slope = $t^{-(l+1)}$.}
\label{fig:late_time_tail_psi4}
\end{figure*}

\subsection{$\psi^4$-potential, $F = 0$, $\lambda = 1$}\label{sec:Psi4}

This is the simplest nonlinear system described by a Lagrangian that provides a well-defined concept of conserved energy, which is positive definite for~$\lambda > 0$. Consequently, this is the first nonlinear system we evolve using our SBP schemes.

By constructing an~ID through linear superposition of some modes in spherical harmonics~$Y_{l,m}$, the nonlinear term will couple all these modes throughout the evolution. New~$l>0$ modes will also be generated unless the~ID consists solely of the~$l = 0$ mode. Similarly, new~$m \neq 0$ modes will be created unless the~ID comprises only the~$m=0$ mode.

Since all these couplings and the creation of~$Y_{l,m}$ modes will be amplified like~$\tilde{\psi}^3$, taking~$|\tilde{\psi}| \gtrsim 1$ in the~ID will yield solutions that never converge at any resolution. Therefore, we select~$a = 0.1$ in the~ID~\eqref{eq:psi_ID_00_20_22}.

We observe similar convergence results as in the case of~$F = \lambda = 0$, so we will not present those results again here. However, the~$\psi^4$ potential generates its own late-time behavior at~$\mathscr{I}^+$, as shown in Fig.~\ref{fig:late_time_tail_psi4}. In a Schwarzschild background with~$M = 0.25$, these late-time tails exhibit a power law behavior, with different~$l$-modes dcaying like~$t^{-(l+1)}$ at~$\mathscr{I}^+$. Again, we utilized the same~$1$D setup as in the~$F = \lambda = 0$ case.

\section{Conclusions}\label{sec:Conclusions}

This paper represents our first attempt to extend the summation-by-parts~(SBP) framework, developed in prior works~\cite{GauVanHil21, GauRedKum26, Gau26, GunGarGar10}, from Minkowski to curved backgrounds. We begin by providing a general prescription for deriving an integration-by-parts (IBP) scheme for a given conservation law, which is framed in terms of a vanishing total divergence, applicable to any general spacetime background. This prescription can be used for any spacetime foliation consisting of spacelike hypersurfaces in arbitrary spatial dimensions.

Next, we focus on the class of spherically symmetric and static backgrounds, characterized by the metrics \eqref{eq:Inv_Metric_Sph_Symm_Stat}-\eqref{eq:Sph_Symm_Stat}, which represent the simplest case following Minkowski spacetime. We derive the IBP scheme on standard Cauchy and hyperboloidal slices, as constructed in secs.~\ref{sec:Metric} and~\ref{sec:Hyp_slices}.

Afterward, we introduce a simple nonlinear wave equation \eqref{eq:Wave_Eq}, which can be derived from a Lagrangian \eqref{eq:Lagrangian}. This wave equation has a well-defined notion of conserved energy, described by \eqref{eq:Ham_Cauchy} and \eqref{eq:Ham_hyp}, with the property of being positive definite for $F, \lambda > 0$. Furthermore, the resulting scheme can be generalized to any positive power of $\psi$ in the potential term, since all the source terms cancel during the derivation of the SBP scheme.

Given the metric and the foliation, the subsequent paper follows similar steps as outlined in~\cite{GauRedKum26}. The steps are as follows:
\begin{enumerate}
\item Rewrite the equations at coordinate singularities, the~$z$-axis and the origin in our case. For a singular center, we truncate our slices at an inner boundary. If there is a horizon, we rewrite these equations over there to make the entire system regular throughout the domain.
\item Introduce first-order reduction~(FOR) followed by rescaling. The~FOR constraint damping terms are also introduced in such a way that the underlying symmetric-hyperbolicity of the system remains preserved. This requirement forces these constraint damping terms to be added to the spatial part of the~FOR system as a spatial vector.
\item Cast the above system on the given slices, which we choose to be the standard Cauchy and hyperboloidal in our case, ref. sec.~\ref{sec:NLWE_Hyp_Slices}. Introduce rescaling to regularize the system at~$\mathscr{I}^+$, ref. sec. \ref{sec:Reg_at_scri} and \ref{sec:Reg_Cov_Div}.
\item Identify conserved currents, which yield conserved quantities such as total energy and fluxes at the boundaries, ref. sec.~\ref{sec:Cons_Energy_hyp_slices}.
\item Discretize the system in spatial coordinates while treating time as continuous to develop the SBP schemes. The temporal portion of the system is then augmented with artificially dissipative terms that vanish in the continuum limit at the desired order.
\item Conduct numerical experiments.
\end{enumerate}

All of our numerical tests yield promising results regarding numerical stability and convergence, as well as physical properties such as characteristic speeds and late-time behavior at~$\mathscr{I}^+$. We demonstrated the effects of pure curvature, $F = \lambda = 0$, mass~$F = 1$ and $\lambda = 0$, and nonlinearity, $F = 0$ and $\lambda = 1$, on the propagation and late-time properties of the solutions. The results are consistent with the predicted behaviors.

We again confined ourselves to second-order accurate finite-difference~(FD) methods, although higher-order accurate~FD schemes could also be used. The authors believed that this method can also be adapted for spectral methods, as most of the derivations remain independent of the specifics of spatial discretization. In all our derivations, we have treated time as continuous. Comprehensive investigations of various time integrators can be found in~\cite{Tad23, MarBoyBru14, MarBoyGle19, BoyMarSil22, MarBraZen23, BoyMar23, CorCerIba12}.

Our upcoming work will focus on deriving Summation By Parts (SBP) schemes on more general backgrounds, extending beyond the current case of spherical symmetry and static conditions, as well as exploring more general nonlinearities, with the ultimate aim of performing nonlinear evolutions governed by the Einstein field equations (EFEs) in general relativity.

\section{Acknowledgements}\label{sec:Acknowledgements}

The authors thank Shing-Tung Yau, Prayush Kumar and Akash Maurya for their helpful discussions. They also thank  Alex Va{\~n}{\'o}-Vi{\~n}uales for their critical feedback on the manuscript. SG's research was partially supported by the Beijing National Science Foundation~(BJNSF) under the International Scientist Project~(ISP), Grant No.: IS25026. Computations were performed on the ARA and Draco Clusters at the Friedrich Schiller University. The ARA cluster is funded in part by DFG grants INST 275/334-1 FUGG and INST 275/363-1 FUGG, and ERC Starting Grant, grant agreement no. BinGraSp-714626.

\normalem
\bibliographystyle{apsrev4-2}
\bibliography{SBP_Sph_Symm.bbl}

\end{document}